\documentclass[prl,twocolumn,aps,amssymb,amsmath,superscriptaddress,showpacs]{revtex4-2}

\usepackage{bm}
\usepackage{graphicx}
\usepackage{color}
\usepackage{amsfonts}
\usepackage{amsmath}
\usepackage{amssymb}
\usepackage{booktabs}
\usepackage{microtype}
\usepackage{float}
\usepackage{tikz}
\usetikzlibrary{calc,positioning}
\usepackage[colorlinks=true,linkcolor=blue,citecolor=blue]{hyperref}

\newcommand{\bk}{{\mathbf k}}
\newcommand{\bq}{{\mathbf q}}
\newcommand{\bpi}{{\bm \pi}}
\newcommand{\ket}[1]{\left|#1\right>}
\newcommand{\bra}[1]{\left<#1\right|}
\newcommand{\G}{\mathcal{G}_0}
\newcommand{\en}{\varepsilon}

\newcommand{\new}[1]{{\color{blue}#1}}

\newcommand{\Gs}{\mathcal{G}_s}
\newcommand{\Gd}{\mathcal{G}_d}
\newcommand{\bQ}{{\bm Q}}
\newcommand{\bp}{\bar\phi}
\newcommand{\low}{{\raisebox{-0.4ex}{$\scriptstyle \rm free$}}}
\newcommand{\Hz}{H_0}
\newcommand{\Td}{T^\dagger}
\newcommand{\br}{{\bm r}}
\newcommand{\kk}{\mathbf{k}}
\newcommand{\qq}{\mathbf{q}}
\newcommand{\rr}{\mathbf{r}}
\newcommand{\up}{\uparrow}
\newcommand{\dn}{\downarrow}
\newcommand{\braket}[2]{\langle #1|#2\rangle}

\begin{document}
\title{Unifying pseudogap physics and intertwined orders with tractable coupled-cluster states}

\author{Serge Florens}
\affiliation{Univ. Grenoble Alpes, CNRS, Grenoble INP, Institut Néel, 38000 Grenoble, France}
\author{Izak Snyman}
\affiliation{Mandelstam Institute for Theoretical Physics, School of Physics, University of the Witwatersrand,
Johannesburg, South Africa}

\begin{abstract}
What is the microscopic nature of the pseudogap in high-T$_{\rm c}$ superconductors, and why is 
it unstable to intertwined orders? We show that both phenomera arise from the same many-body structure: 
spin-singlet quartets, encoded in coupled-cluster wave functions.
These states are exactly tractable in infinite dimensions by a cavity construction, yet retain
the momentum dependence missed by single-site dynamical mean-field theory. The simplest ansatz
describes preformed pairs with SO(6) symmetry, whose breaking to SU(2)$_{\rm spin}\times$U(1)$_{\rm charge}$
triggers competing antiferromagnetism, unconventional pairing and orbital currents,
without bosonic glue. In the normal state, transferring pairs across the Fermi surface opens
a pseudogap, strongest at the antinodes, with spectral weight moved to a high-energy shadow 
continuum of broken quartets. 
Our approach unifies in a controlled setting important aspects of cuprates, and opens
perspectives for the modeling of quantum materials.
\end{abstract}

\maketitle

\emph{Introduction.}
Various quantum materials -- cuprates~\cite{Keimer2015}, iron pnictides~\cite{Paglione2010}, 
nickelates~\cite{Li2019}, 2D organic charge transfer salts~\cite{Powell2006}, Moiré 
systems~\cite{Balents2020} -- commonly share proximity to antiferromagnetism and unconventional 
superconductivity (either with extended s-wave~\cite{Christianson2008} or d-wave~\cite{Tsuei1994} 
pairing symmetry), and can also display tendency to charge order~\cite{Julien2015} or 
spontaneous orbital currents~\cite{Kaminski2002,Bourges2021}.
In many cases, these intertwined phases~\cite{Fradkin2015} emerge from an intermediate pseudogap 
state~\cite{Timusk1999,NormanPinesKallin2005,Fischer2007,ProustTaillefer2019},
with a depression of excitations below a scale $T^*$, that is strongest at the antinodes 
on the Fermi surface~\cite{Norman1998,Kanigel2006}.
Several theories have been proposed for the pseudogap: Emery and Kivelson describe this state 
by phase-incoherent preformed pairs~\cite{Emery1995,Eckl2002}, while Anderson rather draws
a RVB picture of doped Mott 
insulators~\cite{Anderson1987,ZhangGrosRiceShiba1988,Paramekanti2001,LeeNagaosaWen2006,YRZ2006}.
In contrast, spin-fermion ``glue'' models put the emphasis on magnetic 
fluctuations~\cite{Schmalian1998,Sadovskii2001,AbanovChubukovSchmalian2003,Kyung2006,MetlitskiSachdev2010},
whereas hidden order 
theories~\cite{Varma1997,Chakravarty2001,KivelsonFradkinEmery1998,EfetovMeierPepin2013}
try to rationalize the origin of intertwined phases.
Cluster-DMFT has also put forth the idea of momentum-selection to explain nodal-antinodal
dichotomy~\cite{Ferrero2009,Sordi2012,GullParcolletMillis2013}.
These competing theories each explain some selected features of high-T$_{\rm c}$ 
superconductors. In this letter we provide a tractable wave function that unifies the rich phenomenology.

\emph{Tractable coupled-cluster states.}
We have shown recently~\cite{CCLargeD} that a family of coupled-cluster states~\cite{CCreview} 
admit exact evaluation of expectation values by a cavity construction~\cite{Georges1996}, 
giving a precise meaning to the term ``tractable". We investigate here 
the general physical properties of these states in the strongly correlated regime far
from the free Fermi sea.
We find that non-perturbative coupled-cluster states can engineer pseudogap states, 
and lead to instabilities towards antiferromagnetism, unconventional superconductivity, 
charge density wave (CDW), and orbital currents.
This is demonstrated by exact calculations of the structure factors in the thermodynamic limit, which 
is the main technical development of this Letter. Besides intertwined orders, coupled-cluster states 
also unify other aspects of correlated materials, such as pre-existing pairs in the normal state, 
itinerant vs localized magnetism, and momentum-selective spectral-weight transfer.

\emph{Single-envelope parametrization.}
The simplest tractable coupled-cluster states build on ``quartet'' fermionic excitations
that are placed on the underlying lattice:
\begin{equation}
\left|\Psi\right> = e^{-T^\dagger} \left|F\right> = \exp\Bigg(-\sum_j 
\psi_{j\uparrow+}^\dagger\psi_{j\downarrow+}^\dagger
\psi_{j\downarrow-}^\dagger\psi_{j\uparrow-}^\dagger
\Bigg)\left|F\right>.\label{eq:state}
\end{equation}
The fermionic operators carry site $j$, spin $\sigma=\uparrow/\downarrow$ and
particle/hole $\rho=\pm$ indices, and are defined as:
\begin{equation}
\psi_{j\sigma\rho}^\dagger=
\frac{1}{\sqrt N}\sum_{\bk}\theta(\rho\en_\bk)F(\en_\bk)\,e^{-i\rho\bk\cdot\bm r_j}c^{(\rho)}_{\bk\sigma},
\label{eq:psiitolocal}
\end{equation}
with $c^{(+)}_{\bk\sigma}$ (resp. $c^{(-)}_{\bk\sigma}$) understood as creation (resp. destruction) operators.
It guarantees that the conjugate operators $\psi_{j\sigma\rho}$ annihilate the half-filled Fermi sea
$|F\rangle=\prod_{\en_\bq<0} c^\dagger_{\bq\uparrow} c^\dagger_{\bq\downarrow}|0\rangle$, 
built from eigenstates of the bare electronic dispersion 
$\varepsilon_{\bm k}=-(2t^*/\sqrt d)\sum_{a}\cos k_a$, with $a=1\ldots d$. 
Despite the form~(\ref{eq:state}) seemingly involving only raising operators (more convenient for
coupled-cluster calculations), the exponential operator does conserve the number of physical fermions.
The $\theta(\rho\en_\bk)$ function in~(\ref{eq:psiitolocal}) selects the particle/hole character of the operator, and
we have introduced an \emph{envelope function} $ F(\en_\bk)$, the only input of our theory. 
Such an Ansatz leads to drastic simplifications both in 1d~\cite{1dCoupledCluster} 
and infinite $d$~\cite{CCLargeD}.
While the terms in the sum over lattice sites $j$ in (\ref{eq:state}) are
non-local in the original lattice fermions, their locality in
envelope fermions $\psi^\dagger_{j\sigma\rho}$ makes 
$\left|\Psi\right>$ tractable.

Interestingly, the coupled-cluster state connects to preformed
pair ideas~\cite{Emery1995,Eckl2002}, 
via an exact Hubbard-Stratonovich transformation:
\begin{equation}
\nonumber
|\Psi\rangle = \!\!\int\! \prod_j\! \frac{d^2\varphi_j}{\pi}\, e^{-\sum_j |\varphi_j|^2} 
e^{\sum_j [\varphi_j \psi_{j\uparrow+}^\dagger \psi_{j\downarrow+}^\dagger
- \bar\varphi_j \psi_{j\downarrow-}^\dagger \psi_{j\uparrow-}^\dagger]}|F\rangle.
\end{equation}
The decoupling can also be done in two other channels, and is free of Fierz
ambiguity~\cite{Ayral2017}, due to the exact treatment of the coupled cluster quartets. 
The coupled cluster state thus equally describes superposition of fluctuating pairs, magnetic 
moments, or currents, pointing already at the possibility of competing orders. 

In Ref.~\cite{CCLargeD}, we have established that the momentum distribution 
function $n_\bk=n(\en_\bk)$ of the many-body wavefunction~(\ref{eq:state}) 
can be exactly computed by the cavity method~\cite{Georges1996}, and put into one-to-one 
correspondence with the envelope function $ F(\en_\bk)$:
\begin{equation}
n(\en_\bk)=\frac{1}{1+\big[\mathcal{G}_0^{3} F(\en_\bk)^2\big]^{-\mathrm{sgn}(\en_\bk)}}.
\label{eq:envelope}
\end{equation}
$\mathcal{G}_0$, a static analog to the DMFT Weiss field~\cite{Georges1996}, obeys
the self-consistency condition~\cite{CCLargeD}:
\begin{equation}
\int_0^\infty d\en\,\rho(\en)\,n(\en) = \G^4/(1+\G^4),
\label{eq:selfcon}
\end{equation}
with free density of states $\rho(\varepsilon)=\exp[-\varepsilon^2/4t^{*2}]/(2\sqrt\pi\,t^*)$ on the infinite dimensional hypercubic lattice.
From Eq.~(\ref{eq:envelope}), 
the jump in the momentum distribution at the Fermi level is
$Z_{\rm jump}=(1-\G^3 F(0)^2)/(1+\G^3 F(0)^2)$.
In what follows, we 
consider a simple exponential envelope
$ F(\en_\bk)=\mathcal{G}_0^{-3/2}e^{-|\en_\bk|/(2T^*)}$, so that 
$Z_{\rm jump}=0$ and the momentum distribution 
is ``pseudo-thermal'' with effective temperature $T^*$:
\begin{equation}
n(\en_\bk)=\frac{1}{1+e^{\en_\bk/T^*}}.
\label{eq:pseudo}
\end{equation}
The notation $T^*$ for the width of the momentum distribution is not accidental, 
as we will see that this effective temperature actually corresponds to the pseudogap scale.
Adding a prefactor in $ F(\en_\bk)$ engineers a finite $Z_{\rm jump}$.

\emph{Parent Hamiltonian and excitations.}
Setting $b_{\bk\sigma}=c_{\bk\sigma}$ for $\en_\bk>0$ and $b_{\bk\sigma}=c^\dagger_{\bk\sigma}$ for $\en_\bk<0$, one
has $b_{\bk\sigma}|F\rangle=0$ for all $\bk$, so that a parent Hamiltonian of the coupled-cluster state 
$|\Psi\rangle=e^{-T^\dagger}|F\rangle$ is $H_p=\sum_{\bk\sigma}|\en_\bk|\,a^\dagger_{\bk\sigma}a_{\bk\sigma}$ with
$a_{\bk\sigma}=e^{-T^\dagger}b_{\bk\sigma}e^{T^\dagger}=b_{\bk\sigma}+[b_{\bk\sigma},T^\dagger]$.
$|\Psi\rangle$ is the unique zero-energy ground state of $H_p$. 
Following~\cite{Laughlin2002,Kollar2003,CCLargeD}, we consider the trial excitation $|\chi_\bk\rangle=c^\dagger_{\bk\sigma}|\Psi\rangle$, 
with $\en_\bk>0$ (the hole side follows by particle--hole symmetry), and ask how far 
it is from an eigenstate of $H_p$. In Sec.~\ref{S-sec:parent} of \cite{SM}, we obtain the 
mean energy $E_\bk=\langle\chi_\bk |H_p|\chi_\bk\rangle/ \langle\chi_\bk |\chi_\bk\rangle$ 
for the excitation: 
\begin{eqnarray}
\label{eq:dispersion}
E_\bk &=&\frac{\en_{\bm k}}{1-n(\en_{\bm k})}.
\end{eqnarray}
We have checked by an independent DMFT construction (Sec.~\ref{S-sec:dmft} of \cite{SM}) that these excitations
are coherent for $E_\bk\ll T^*$, while a variance calculation (Sec.~\ref{S-sec:parent} of \cite{SM}) shows 
that they are also exact eigenstates of $H_p$ for $E_\bk\gg T^*$.
For any smooth particle-hole symmetric momentum distribution,
$n(0)=1/2$, and we get the result $E_\bk/\varepsilon_\bk \to 2$ at the Fermi level, so 
that the dispersion of the excitations $|\chi_\bk\rangle$ is faster than bare modes.

\begin{figure}[t]
\hspace*{-0.5cm}%
\includegraphics[width=0.4\textwidth]{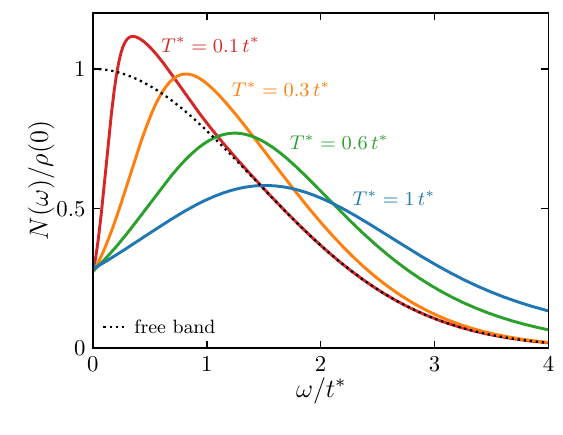}
\caption{Local density of states $N(\omega)$ of the single-envelope coupled-cluster state, 
for pseudo-thermal distributions~(\ref{eq:pseudo}) at various effective temperatures $T^*$.
This identifies $T^*$ as a pseudogap scale. The spectral weight redistributed for 
$\omega>T^*$ above the free band curve is due to the shadow continuum.}
\label{fig:dos}
\end{figure}
\emph{Pseudogap density of states.}
Since the excitations $c^\dagger_{\bm k}|\Psi\rangle$ are approximate eigenstates of $H_p$ 
with an addition weight $1-n(\varepsilon_{\bm k})$, we estimate the local density of states (LDOS) as:
\begin{eqnarray}
\label{eq:localDOS}
N(\omega) &=& \int_0^\infty d\varepsilon\,\rho(\varepsilon)\,
\big[1-n(\varepsilon)\big]\,\delta\big(\omega-E(\varepsilon)\big)\\
&=&\frac{\rho(\varepsilon)\,[1-n(\varepsilon)]}{E'(\varepsilon)}\Big|_{\omega=E(\varepsilon)}
\!\!\! =
\frac{\rho(\varepsilon)\,[1-n(\varepsilon)]^3}{1-n(\varepsilon)+\varepsilon\,n'(\varepsilon)}\bigg|_{\omega=E(\varepsilon)}
\nonumber
\end{eqnarray}
For a distribution with finite jump $Z_{\rm jump}$, this gives the suppression 
of the local electronic density of states, a pseudogap:
\begin{equation}
\label{eq:pseudogap}
\qquad N(0)=\rho(0)\,\frac{(1+Z_{\rm jump})^2}{4}.
\end{equation}
Integrating expression~(\ref{eq:localDOS}) misses a spectral weight exactly given by Eq.~(\ref{eq:selfcon}),
and we find that it is redistributed into a shadow continuum of frequencies $T^*\lesssim \omega \lesssim 10T^*$, 
formed by breaking quartets into a three-particle continuum at energies opposite to the
coherent peak $E_\bk$, see Sec.~\ref{S-sec:LDOSmoments} of \cite{SM}.
The resulting LDOS is given in Fig.~\ref{fig:dos},
showing that $T^*$ is in fact the pseudogap scale (true momentum selection will require
the two-envelope extension below, see also Fig.~\ref{fig:selection}).
The pseudogap is a property of the parent Hamiltonian $H_p$, in contrast to the instabilities
studied below, which are inherent to the coupled cluster state.
The linear in $|\omega|$ behavior:
\begin{equation}
N(\omega)=\rho(0)\,\big[1-n(0^+)\big]^2\Big[1-3\,n'(0^+)\,|\omega|+O(\omega^2)\Big],
\label{eq:Nlinear}
\end{equation}
and the absence of BCS-like coherence peaks match the V-shape or U-shape (here if $n'(0)=0$) 
without sharp BCS edges inferred in many experiments above the superconducting 
$T_c$~\cite{Renner1998,Piriou2011,Tallon2022}.
All our results are corroborated by a direct DMFT solution of the parent Hamiltonian,
that is fully controlled in the limit $T^*\ll t^*$, see Sec.~\ref{S-sec:dmft} of \cite{SM}.
We stress that the zero-temperature violation~(\ref{eq:pseudogap}) of the DMFT Friedel sum rule $N(0)=\rho(0)$ 
implies necessarily a strongly momentum-dependent dynamical self-energy, contrasting with 
the strict locality of standard single-site DMFT~\cite{Georges1996}.
We also emphasize that having coherent excitations and a vanishing momentum jump 
$Z_{\rm jump}=0$ is not contradictory: the shadow continuum is discontinuous at the Fermi level
due to the theta-functions in~(\ref{eq:psiitolocal}), with an opposite jump in $n(\bk)$ that acts
against the residue of the coherent excitations.
This minor artifact is only a limitation of the simplistic single envelope ansatz, that can be cured
by refining the coupled cluster expansion~\cite{GutzwillerCC}. We also stress that the emergence 
of heavy Fermi-liquid quasiparticles lies beyond the Ansatz, which is only meant to describe 
the physics at the pseudogap scale, and not below the lower Fermi-liquid coherence scale $T_{\rm coh}$.

\begin{figure}[ht]
\centering\includegraphics[width=0.4\textwidth]{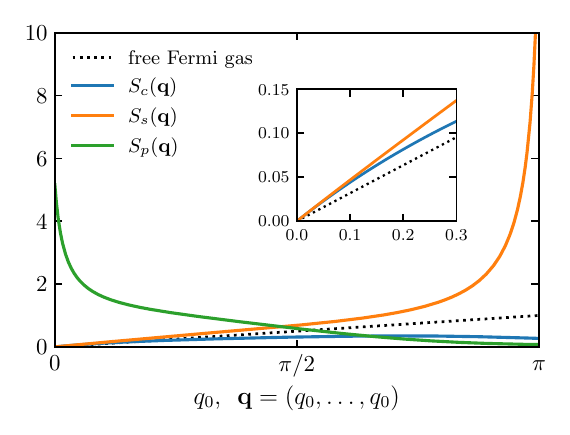}
\caption{Exact structure factor along vector $\bq=(q_0,\ldots,q_0)$ 
for charge/spin/s$_\pm$-pairing of the single-envelope ``negative'' 
coupled-cluster state parametrized by the pseudo-thermal distribution~(\ref{eq:pseudo})
taken at effective temperature $T^*=t^*$. 
The inset near $\bq\sim \bm0$ shows weak renormalization from the free value.
Strong antiferromagnetic (resp. pairing) correlations are seen for $\bq\sim\bm\pi$ (resp. $\bq\sim\bm0$).} 
\label{fig:Sfactor}
\end{figure}

\emph{Structure factors.}
We now analyze the possible orderings for the coupled-cluster state,
by computing the charge, spin, and pairing correlation functions in the
normal state:
\begin{eqnarray}
S_c(\bq) &=& \frac1N\big\langle\delta n_\bq\delta n_{-\bq}\big\rangle,\quad
S_s(\bq) = \frac1N\big\langle s_\bq s_{-\bq}\big\rangle,\\
S_p(\bq) &=& \frac1N\big\langle \Delta^{p\dagger}_\bq\Delta^p_\bq\big\rangle,
\end{eqnarray}
with $\delta n_\bq\!=\!\sum_{\bk\sigma}c^\dagger_{\bk+\bq\sigma}c_{\bk\sigma}$, 
$s_\bq\!=\!\sum_\bk(c^\dagger_{\bk+\bq\uparrow}c_{\bk\uparrow}-c^\dagger_{\bk+\bq\downarrow}c_{\bk\downarrow})$,
and $\Delta^{p\dagger}_{\bq}=\sum_{\bk}p(\en_{\bk})\, c^\dagger_{\bk\uparrow} c^\dagger_{\bq-\bk\downarrow}$.
For the pairing field, we allow a general BCS envelope $p(\en_\bk)$ in order to explore various pairing channels. 
Here s-wave corresponds to $p(\en_\bk)=1$, while s$_\pm$-wave would be $p(\en_\bk)=\en_\bk$ (which changes 
sign across the Fermi surface).
Our main technical result is that all the structure factors in the cavity method are
explicit functionals of the momentum distribution $n(\en_\bk)$ alone (see Sec.~\ref{S-sec:structurefactors} of \cite{SM}).
The wavevector enters only through the normalized dispersion
$r_\bq=\frac1d\sum_a\cos q_a$, with $r_{\bm 0}=1$ (uniform) and $r_{\bpi}=-1$ at the antiferromagnetic 
point $\bpi=(\pi,\ldots,\pi)$. 
 The charge, spin and pairing structure factors are shown in Fig.~\ref{fig:Sfactor} 
for the state~(\ref{eq:state}) with the negative sign in the exponential, 
denoted ``negative CC'', and associated with suppressed double occupancy.
A positive sign ``positive CC" is associated with enhanced double occupancy and different orders.
\begin{itemize}
\item \textbf{Negative CC: Néel/s$_\pm$-wave/charge-current.} Fig.~\ref{fig:Sfactor} shows that
the charge structure factor $S_c(\bq)$ stays small for all $\bq$,
while the spin structure factor $S_s(\bq)$ has strong antiferromagnetic fluctuations
at wavevector $\bq\sim \bpi$,
$S_s(\bq)\simeq 1/[\xi^{-1}+a|\bq-\bpi|\,]$, with correlation length $\xi\propto 1/(T^*-T^*_c)$
diverging at two critical values, $T_c^*\simeq 0.639t^*$ (itinerant character) and 
$T_c^*\simeq5.645t^*$ (pre-formed local moments).
Thus, for the single envelope coupled cluster state, the pseudogap phase is only stable at
$0.639t^* < T^* < 5.645t^*$.
The exponents $\eta=\nu=\gamma=1$ are consistent with the preformed pair description of Sec.~\ref{S-sec:su4pairs}
in \cite{SM}, leading to a classical SO(6) model with long-range interactions decaying as
$1/|{\bf r}|^{d+1}$. 
In the pairing sector, $S_p(\bq)$ is enhanced at wavevector $\bq\sim \bm0$,
in the channels $p(\en_\bk)$ that are odd in energy about the Fermi level, corresponding 
to s$_\pm$-wave pairing. The s-wave charge-current structure factor $S_{jc}(\bq)$ is also singular 
at $\bq=\bpi$ (not shown in the plot, see Sec.~\ref{S-sec:mainresults} of \cite{SM}).
\item\textbf{Positive CC: CDW/s-wave/spin-current.}$\phantom{X}$ 
Flipping the sign in the exponential of Eq.~(\ref{eq:state}) now selects three different
orders: charge density wave (CDW) at wavevector $\bq\sim\bpi$, regular s-wave pairing at $\bq\sim{\bm0}$, 
and s-wave spin-current at $\bq=\bpi$. 
``Positive CC'' thus corresponds to attractive pairing in the s-channel.
\end{itemize}
The reason why three types of orderings are concomitant is that there are three different 
ways to pair up the fermion quartet in Eq.~(\ref{eq:state}), leading to an intrinsic
SO(6) symmetry of single-envelope CC states, see Sec.~\ref{S-sec:su4pairs} of \cite{SM}.
While this is reminiscent of Zhang's SO(5) theory~\cite{Zhang1997}
and SO(6) extensions~\cite{Markiewicz1998,Guidry2001,Hayward2014}, our approach relies on a correlated
fermionic parent Hamiltonian beyond mean-field. We will discuss in the next section 
the important consequences of breaking SO(6) down to SU(2)$\times$U(1).
The cavity construction also provides a closed form expression that governs the onset of 
the critical instability at $T^*_c$ (see Sec.~\ref{S-sec:mainresults} of \cite{SM}), 
in terms of the density of nested particle–hole pairs:
\begin{equation}
\int_0^\infty d\en\,\rho(\en)\,n(\en)^2 =
\frac{\G^6\,(1+\G^2)}{(1+\G^4)\,(1+\G^2+\G^4)},
\label{eq:onset}
\end{equation}
that is solely controlled by the distribution $n(\en_\bk)$, due to the
self-consistency~(\ref{eq:selfcon}). The exact expression for the double occupancy
$D\equiv \langle c_{i\uparrow}^\dagger c_{i\uparrow} c_{i\downarrow}^\dagger c_{i\downarrow}\rangle$
can also be obtained~\cite{CCLargeD}, and it is depressed from the free value 0.25 at small
$T^*/t^*$ down to 0.14 when $T^*\gtrsim t^*$. Since $\langle (n_\uparrow - n_\downarrow)^2\rangle = 1-2D$,
this shows sizeable local moment formation built in the ansatz, but no close proximity 
to a Mott state, which can nevertheless be incorporated by further refinements of the
ansatz~\cite{GutzwillerCC}.
We unveil another interesting aspect of the coupled-cluster state: Sec.~\ref{S-sec:mf} of \cite{SM} shows that the 
two-body interactions in the parent Hamiltonian $H_p$ always produce mean-field ordering via Cooper 
instability, but the three-body terms in $H_p$ cancel out the logarithms. It means that it is the 
fundamentally correlated nature of the pseudogap state that leads to long-range order.

\emph{Two-envelope ansatz.}
The single-envelope state Eq.~(\ref{eq:state}) presents several limitations. First, charge/magnetism,
superconductivity, and orbital currents are tied together by the SO(6) symmetry, and a selection 
mechanism to lift the degeneracy is missing.
Second, the narrow pseudogap regime $T^*\ll t^*$ lies actually in the ordered domain of the
model, below $T_c^* = 0.639t^*$.
Third, the d-wave symmetry is 
a priori excluded from the single-envelope ansatz, because the required order
parameter $\eta_\bk \propto (\cos k_x - \cos k_y)$ is not a function of the dispersion
$\en_\bk = - 2t (\cos k_x + \cos k_y)$. This motivates the introduction of a second envelope with
an explicit dependence in $\eta_\bk$.
For this purpose we devise a tractable large coordination analogue of d-wave paring via
$\eta_\bk = (1/\sqrt{d})\sum_a s_a \cos k_a$, with $a=1\ldots d$, and $s_a=\pm1$ such that 
$\sum_a s_a=0$. 
In Sec.~\ref{S-sec:dwaveCC} of \cite{SM}, we show that d-wave pairing is generated by adding
to the coupled-cluster state~(\ref{eq:state}) an amplitude $\sum_j T_{j,d}^\dagger$ 
mixing s$_\pm$-wave and d-wave fields:
\begin{equation}
T_{j,d}^\dagger\!\!=\!\!\big(\psi^\dagger_{j\uparrow s+}\psi^\dagger_{j\downarrow d+}\!\!
+\psi^\dagger_{j\uparrow d+}\psi^\dagger_{j\downarrow s+}\big)
\!\big(\psi^\dagger_{j\downarrow d-}\psi^\dagger_{j\uparrow s-}\!\!
+\psi^\dagger_{j\downarrow s-}\psi^\dagger_{j\uparrow d-}\big)
\label{eq:dwaveCC}
\end{equation}
$\psi^\dagger_{j\sigma s\rho}$ given by Eq.~(\ref{eq:psiitolocal}) with s-wave envelope $F_s(\en_\bk)$,
and $\psi^\dagger_{j\sigma d\rho}$ with d-wave envelope $F_d(\en_\bk,\eta_\bk)\propto\eta_\bk f_d(\en_\bk)$. 
The previous cluster operator~(\ref{eq:state})
is kept in the ansatz, and expressed via the $\psi^\dagger_{j\sigma s\rho}$ fermions only. Rescaled envelopes
$f_s(\en_\bk)=r_s e^{-|\en_\bk|/(2T_s^*)}$ and $f_d(\en_\bk)=r_d e^{-|\en_\bk|/(2T_d^*)}$ are parametrized with 
respective effective temperatures $T_s^*$ and $T_d^*$, and amplitudes $r_s$ and $r_d$. We also
allow signs $g_s=\pm$ and $g_d=\pm$ for the respective cluster operators.
While this two-envelope ansatz breaks SO(6) down to SO(4)$\simeq$SU(2)$\times$SU(2),
the two symmetries are spin rotations in the particle and hole sectors, not spin and pseudospin
rotations expected for a Hubbard model. 
We obtain the correct symmetry by adding a counter-term 
to Eq.~(\ref{eq:dwaveCC}), 
whose form can be found in Sec.~\ref{S-sec:dwaveCC} of \cite{SM}.
The large-$d$ cavity can be constructed along the lines of Ref.~\cite{CCLargeD}, leading to a
solvable coupled-cluster theory (see Sec.~\ref{S-sec:te-cavity} of \cite{SM}), and analytical determination of the leading
instabilities at wavevectors $\bm0$ and $\bm\pi$, see Sec.~\ref{S-sec:te-response} of \cite{SM}.
\begin{figure}[t]
\centering\includegraphics[width=0.48\textwidth]{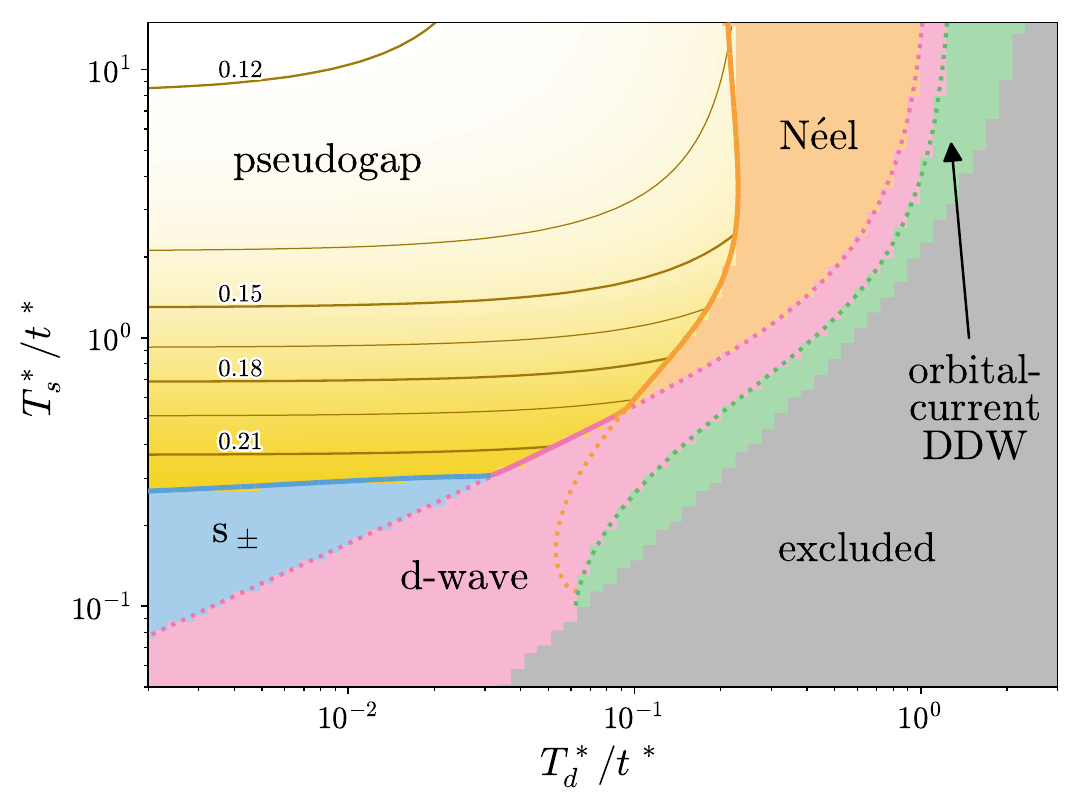}
\caption{Phase diagram for the two-envelope coupled-cluster state 
at $\delta=0.03$ doping, parametrized by effective temperatures $T_s^*$ and $T_d^*$, with
fixed amplitudes $r_s=0.5$ and $r_d=1$. Three ordered phases arise (s$_\pm$-wave, d-wave, Néel),
and also a subleading instability towards orbital-current DDW.
Overlapping regions, separated by dashed lines, may exhibit coexistence of multiple orders. 
The normal state is stable for $T_d^*\ll t^*$ and $T_s^*\gtrsim t^*$, corresponding to local
moment formation (double occupancy shows as contour lines), and displays a sharp LDOS pseudogap 
at the smallest scale $T_d^*$, with momentum-selection (see Fig.~\ref{fig:selection}).
The excluded zone corresponds to $(T_d^*,T_s^*)$ combinations that the family of states under consideration cannot realize.
}
\label{fig:phase}
\end{figure}
In order to lift all degeneracies, we include a small doping $\delta$ in the ansatz,
breaking the remaining SO(4) symmetry down to SU(2)$_{\rm spin}\times$U(1)$_{\rm charge}$.
For a coupled cluster state with signs $g_s=+$ and $g_d=-$, this leads to the remarkably rich phase
diagram of the two-envelope coupled-cluster state in Fig.~\ref{fig:phase}, with direct transitions
from a stable pseudogap towards either Néel, s$_\pm$-wave or d-wave pairing. General trends are
weakly dependent on the chosen amplitudes 
$r_s$ and $r_d$, with increasing $r_d/r_s$ favoring d-wave over s$_\pm$-wave.
We find a potential secondary instability for a ``hidden order'' orbital-current d-density-wave 
(DDW)~\cite{Chakravarty2001}, allowed by the cluster operator~(\ref{eq:dwaveCC}).
Establishing whether coexistence is possible in the overlapping regions would require a broken-symmetry
cavity construction, that is beyond the scope of the present study.
The intertwining of Néel, d-wave pairing and orbital currents~\cite{Chakravarty2001}
is in striking similarity to high-T$_{\rm c}$ superconductors.
Reversing both signs of the coupled cluster operators to $g_s=-$ and $g_=+$, the instabilities lines remain unchanged, 
but the phases are modified, for instance Néel and spin currents are exchanged, while s$_\pm$-wave becomes s-wave,
more typical of attractive systems, see Sec.~\ref{S-sec:te-response} of~\cite{SM}.
Breaking the intrinsic SO(6) symmetry of single-envelope CC states thus provides
a purely fermionic mechanism for intertwined orders~\cite{Fradkin2015}.
In the stable pseudogap region of Fig.~\ref{fig:phase}, where local moments are favored (as shown 
by contour lines of double occupancy), our mechanism of pseudogap opening implies a sharp 
LDOS dip at the small scale $T_d^*$, on a flat background set by the large $T_s^*$, as indeed seen 
in Fig.~\ref{fig:selection} (see also Sec.~\ref{S-sec:te-ldos} of~\cite{SM}). 
Due to the finite envelope $F_d(\en_\bk,\eta_\bk)$ at $\eta_\bk\neq0$, transfer of spectral weight
is found to be more favorable at the antinodal direction, a key feature of cuprates.
\begin{figure}[t]
\hspace*{-0.5cm}%
\includegraphics[width=0.4\textwidth]{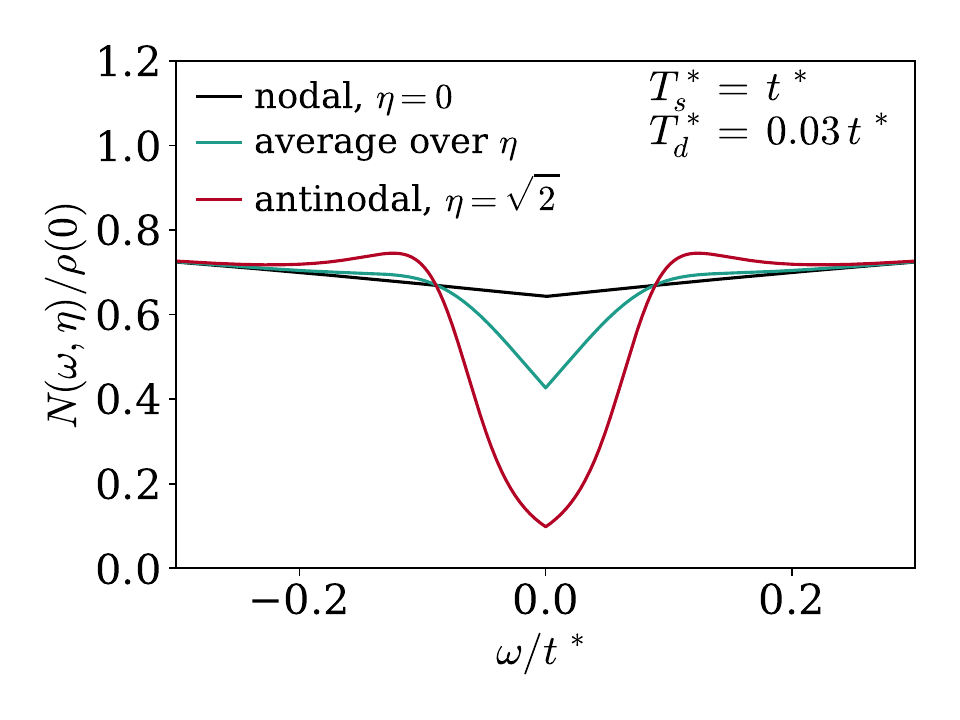}
\caption{Partial density of states $N(\omega,\eta)$ at fixed d-wave form factor $\eta_\bk=\eta$,
comparing the nodal and antinodal directions, for parameters in the stable pseudogap region 
of Fig.~\ref{fig:phase}.}
\label{fig:selection}
\end{figure}

\emph{Summary and perspectives.} 
We have demonstrated that coupled-cluster states can describe the idea of preformed pairs by an
exactly solvable cavity construction. This simple ansatz contains in a minimal setting several key
features seen in high-temperature superconductors, such as a pseudogap state with momentum
selection, and a large variety of instability channels, providing a conceptual framework for
intertwined orders. The present work thus raises the prospect of harnessing tractable coupled-cluster
states as a predictive tool for quantum materials. The possibility of using the s-wave sector
of the theory for modeling the pseudogap found in disordered conventional superconductors~\cite{Sacepe2020}
is another tantalizing perspective. An apparent limitation of this approach is the inherent
difficulties for coupled cluster states to reach the Mott limit, a crucial ingredient for the
microscopic description of high-T$_{\rm c}$ superconductivity by Hubbard models~\cite{LeBlanc2015,Schaefer2021}.
However, a forthcoming companion paper~\cite{GutzwillerCC} will demonstrate how full Mott localization
can be achieved with coupled-cluster states without sacrificing tractability.

\emph{Acknowledgments.}
The main manuscript only made use of AI tools for assistance in producing figures 
and for minor corrections on the text. Some sections of the Supplemental Materials relied 
heavily on Anthropic’s Claude Opus 5.5 for the most technical computations, especially the 
formal Grassmann integrals, and numerical calculations also benefited from these tools.
The authors derived or checked the physical soundness of the results, and take full 
responsibility for the content.

%

\clearpage
\onecolumngrid
\setcounter{equation}{0}\setcounter{figure}{0}\setcounter{table}{0}\setcounter{section}{0}
\renewcommand{\theequation}{S\arabic{equation}}
\renewcommand{\thefigure}{S\arabic{figure}}
\renewcommand{\thetable}{S\arabic{table}}
\renewcommand{\theHequation}{S\arabic{equation}}
\renewcommand{\theHfigure}{S\arabic{figure}}
\renewcommand{\theHtable}{S\arabic{table}}
\setcounter{secnumdepth}{2}
\renewcommand{\thesection}{\arabic{section}}
\renewcommand{\thesubsection}{\thesection.\arabic{subsection}}
\renewcommand{\theHsection}{S\arabic{section}}
\renewcommand{\theHsubsection}{S\arabic{section}.\arabic{subsection}}
\makeatletter
\renewcommand{\p@subsection}{}
\renewcommand{\p@subsubsection}{}
\makeatother
\renewcommand{\bq}{{\bm q}}
\renewcommand{\bk}{{\bm k}}
\renewcommand{\ket}[1]{|#1\rangle}
\renewcommand{\bra}[1]{\langle #1|}
\renewcommand{\new}[1]{\textcolor{red}{#1}}

\begin{center}
{\large\bfseries Supplemental Material for ``Unifying pseudogap physics and intertwined orders with
tractable coupled-cluster states''}\\[6pt]
Serge Florens and Izak Snyman
\end{center}
\begin{quote}\small
These detailed notes present the general formalism and further investigations of tractable coupled
cluster states, in the context of pseudogap and competing orders. Sec.~\ref{S-sec:analysis}
presents general features of the parent Hamiltonian, such as its SO(6) symmetry, the failure 
of mean-field theory, the pseudogap density of states, and a controlled DMFT solution in 
the limit $T^*\to0$.
Sec.~\ref{S-sec:structurefactors} presents very detailed and exact computations of structure factors
(in the charge/spin/pairing/current sectors) for the single envelope ansatz, using the cavity
method. Sec.~\ref{S-sec:twoenv} extends the approach to two-envelope states with a d-wave channel,
leading to very rich phase diagrams for intertwined orders. Sec.~\ref{S-sec:te-ldos} computes the
local density of states for the two-envelope case, and shows that the stable pseudogap phase
has momentum selectivity, with pronounced depletion at the antinodal directions.
Sec.~\ref{S-sec:preformed} presents the preformed pair picture, demonstrating the necessary
presence of other instability channels, and discusses how pair coherence can lead to long-range 
superconducting order.
\end{quote}

\section{Analysis of the coupled cluster parent Hamiltonian}
\label{S-sec:analysis}
We summarize here the general analysis of the parent Hamiltonian that we will do in 
this first major part of the Appendix. We will borrow some results of the cavity construction 
of Ref.~\cite{CCLargeD}, and the full many-body solution of the coupled cluster problem
will be the topic of Sec.~\ref{S-sec:structurefactors}. 
The single-envelope coupled cluster state $|\Psi\rangle=e^{-T^\dagger}|F\rangle$ is the exact zero-energy ground state 
of a positive semi-definite parent Hamiltonian $H_p$, which is comprised of several terms: the original kinetic
term $\Hz$, a two-body interaction $W$ that favors N\'eel order and s$_\pm$-wave pairing, and a positive six-fermion term $V_6$
which tends to counterbalance ordering tendencies and favors the pseudogap formation. Indeed, we find that $\Hz+W$ alone is unstable 
at mean-field level towards N\'eel and extended s-wave order, for any cluster amplitude, via a Cooper-type logarithm. 
Adding $V_6$ exactly cancels out this effect, and no ordering instability is possible at mean-field
level. This illustrates the fundamental many-body nature of the coupled cluster state description of
the pseudogap, and the key role of vertex corrections in determining the long-range ordered phases
(see Sec.~\ref{S-sec:structurefactors}). We find an intrinsic SU(4)$\simeq$SO(6) symmetry of the particle-hole 
symmetric single envelope parent Hamiltonian, which is physically elucidated in
Sec.~\ref{S-sec:preformed} in terms of the statistical physics of pre-formed pairs.
A second envelope in the d-wave channel breaks the SO(6) group, and we construct the d-wave cluster
operator so that the remaining symmetry is the expected SO(4) symmetry of the half-filled Hubbard model,
generated by spin and pseudospin rotations (see Sec.~\ref{S-sec:twoenv}).
We also derive the mean energy and the energy variance of single-particle excitations on top of 
the coupled cluster state: their relative energy spread vanishes at high energy, where they become asymptotic 
eigenstates, while at low energy both the energy and the spread vanish linearly. This analysis
allows us to obtain the energy-dependent local density of states, revealing the pseudogap nature of
coupled cluster states, but also the presence of a ``shadow band", which contains the missing spectral weight 
from the pseudogap. We finally present a controlled DMFT solution of the parent Hamiltonian, which
quantitatively confirms our results for the local density of states.

\subsection{Operatorial content of $H_p$}\label{S-sec:split}
At half filling with a particle-hole symmetric envelope, let $b_{\bk\sigma}=c_{\bk\sigma}$ for
$\en_{\bk}>0$ and $b_{\bk\sigma}=c^\dagger_{\bk\sigma}$ for $\en_{\bk}<0$, so that $|F\rangle$ is
the vacuum of the $b_{\bk\sigma}$ operators, and $\Hz=\sum_{\bk\sigma}|\en_{\bk}|\,b^\dagger_{\bk\sigma}b_{\bk\sigma}$ 
is the kinetic energy measured from $|F\rangle$. The envelope function and the cluster operator are
\begin{equation}
\label{S-eq:start}
\psi^\dagger_{j\sigma\rho}=\frac{1}{\sqrt N}\sum_{\bk} \theta(\rho\en_\bk) F(\en_{\bk})\,e^{-i\rho\bk\cdot\bm r_j}\,b^\dagger_{\bk\sigma},\qquad
T^\dagger=\sum_jT_j^\dagger,\qquad T_j^\dagger=\psi^\dagger_{j\uparrow+}\psi^\dagger_{j\downarrow+}\psi^\dagger_{j\downarrow-}\psi^\dagger_{j\uparrow-},
\end{equation}
where $\rho=\pm$ labels particle/hole excitations across the Fermi level. The phase $e^{-i\rho\bk\cdot\bm r_j}$ 
centres modes on site $j$, and the local physical fermion operator is 
$c_{j\sigma}=\psi_{j\sigma0+}+\psi^\dagger_{j\sigma0-}$, where the index $0$ denotes the same construction with the flat envelope $F=1$
(flavor index $0$ of Sec.~\ref{S-sec:lines}).
Since $T^\dagger$ contains only creation operators (in the particle-hole basis relative to the Fermi sea), 
the transformed annihilators terminate at first order:
\begin{equation}
a_{\bk}=e^{-T^\dagger}b_{\bk}\,e^{T^\dagger}=b_{\bk}+R_{\bk},\qquad R_{\bk}=[b_{\bk},T^\dagger],
\label{S-eq:annihilator}
\end{equation}
because $R_{\bk}$ is itself a pure creation operator with three $b^\dagger$ operators, and commutes with $T^\dagger$. 
Thus we get $a_{\bk}|\Psi\rangle=e^{-T^\dagger}b_{\bk}|F\rangle=0$ and then $|\Psi\rangle=e^{-T^\dagger}|F\rangle$ 
is the exact zero-energy ground state of $H_p$.
Using $[b^\dagger_{\bk},T^\dagger]=0$,
\begin{equation}
H_p=\Hz+W+V_6,\qquad W=[\Hz,T^\dagger]+{\rm h.c.},\qquad V_6=\sum_{\bk}|\en_{\bk}|\,R_{\bk}^\dagger R_{\bk}\ \ge0 .
\label{S-eq:split}
\end{equation}
The two-body interaction reads in local form:
\begin{equation}
W=\sum_j\sum_{\sigma\rho}\tilde\psi^\dagger_{j\sigma\rho}\tau^\dagger_{j\sigma\rho}+{\rm h.c.},\qquad
{\rm with\;\;} \tilde \psi^\dagger_{j\sigma\rho}=\frac{1}{\sqrt N}
\sum_{\bk}\theta(\rho\en_\bk)|\en_\bk| F(\en_{\bk})\,e^{-i\rho\bk\cdot\bm r_j}\,b^\dagger_{\bk\sigma},
\end{equation}
and $\tau^\dagger_{j\sigma\rho}$ the three-fermion operator obtained by removing $\psi^\dagger_{j\sigma\rho}$ from $T_j^\dagger$, with the sign fixed by
$T_j^\dagger=\psi^\dagger_{j\sigma\rho}\tau^\dagger_{j\sigma\rho}$ (no sum). Equivalently,
$R_{\bk\sigma}=N^{-1/2}\sum_\rho\theta(\rho\en_\bk) F(\en_\bk)\sum_je^{-i\rho\bk\cdot\bm r_j}\tau^\dagger_{j\sigma\rho}$.
The six-fermion term reads:
\begin{equation}
V_6=\sum_{\sigma\rho}\sum_{jj'}\mathcal V_\rho(\bm r_j-\bm r_{j'})\,\tau_{j\sigma\rho}\tau^\dagger_{j'\sigma\rho},\qquad
\mathcal V_\rho(\bm r)=\frac1N\sum_{\bk}|\en_{\bk}|\theta(\rho\en_\bk) F(\en_{\bk})^2e^{i\bk\cdot\bm r},
\label{S-eq:kernelV}
\end{equation}
which is a hopping of three-fermion composites with kernel $\mathcal V_\rho(\bm r)$ (even in $\bm r$), dominated at large $d$ by its on-site
part $\mathcal V_\rho(\bm 0)=\mathcal V_0=\int_0^\infty d\en\,\rho(\en)\,\en\,F(\en)^2$.

\subsection{N\'eel and pairing channels in $W$}\label{S-sec:channels}
We write explicitly the two-body interaction in momentum space:
\begin{equation}
W = \frac1N\,\sum_{\bk_1\bk_2\bk_3\bk_4} \theta(\en_{\bk_1})\,\theta(\en_{\bk_2})\,\theta(-\en_{\bk_3})\,\theta(-\en_{\bk_4})
\mathcal W(\bk_1,\bk_2,\bk_3,\bk_4)\;c^\dagger_{\bk_1\uparrow}c^\dagger_{\bk_2\downarrow}c_{\bk_3\downarrow}c_{\bk_4\uparrow}+{\rm h.c.},
\end{equation}
\begin{equation}
\mathcal W(\bk_1,\bk_2,\bk_3,\bk_4)=
\big(|\en_{\bk_1}|+|\en_{\bk_2}|+|\en_{\bk_3}|+|\en_{\bk_4}|\big)
F(\en_{\bk_1}) F(\en_{\bk_2}) F(\en_{\bk_3}) F(\en_{\bk_4})\;\delta_{\bk_1+\bk_2,\bk_3+\bk_4} .
\end{equation}
$W$ only creates or annihilates two particle-hole pairs at once: it has no Hartree--Fock part with
respect to $|F\rangle$ and no scattering within a shell, so at mean-field level it acts only in
anomalous channels (magnetic or superconducting order).
The particle-hole reading of the interaction is emphasized by reordering:
$c^\dagger_{\bk_1\uparrow}c^\dagger_{\bk_2\downarrow}c_{\bk_3\downarrow}c_{\bk_4\uparrow}
= (c^\dagger_{\bk_1\uparrow} c_{\bk_4\uparrow})(c^\dagger_{\bk_2\downarrow}c_{\bk_3\downarrow})$, an exact identity since the operators of opposite spin
anticommute. Ignoring envelopes and Fermi functions, and since $\mathcal W>0$, this is a density-density repulsion between opposite spins, which
reduces double occupancy: with $\rho_\uparrow\rho_\downarrow=\frac14(\rho^2-\sigma_z^2)$ the charge channel is repulsive and the spin channel attractive.
At momentum transfer $\bm\pi=(\pi,\ldots,\pi)$ the kinematics closes by nesting, $\en_{\bk+\bpi}=-\en_{\bk}$, and momentum conservation
gives the coupling between an $\uparrow$ pair on the shells $\pm\en_\bk$ and a $\downarrow$ pair on the shells $\pm\en_{\bk'}$:
\begin{equation}
\Lambda(\en_\bk,\en_{\bk'})=2\big(|\en_\bk|+|\en_{\bk'}|\big) F(\en_\bk)^2 F(\en_{\bk'})^2 .
\end{equation}
Now the particle-particle reading of the interaction comes from considering 
total momentum zero, so that $\bk_2=-\bk_1$ and $\bk_3=-\bk_4$, and the interaction
is made of terms of the form
$\Lambda(\en_{\bk},\en_{\bk'})\,P^\dagger_{\bk}P_{\bk'}$ ($\bk$ above, $\bk'$ below the Fermi level), with $P^\dagger_{\bk}=c^\dagger_{\bk\uparrow}c^\dagger_{-\bk\downarrow}$:
a ``repulsive'' transfer of pairs from below to above the Fermi energy, with the same kernel $\Lambda(\en_\bk,\en_{\bk'})$ as
the magnetic term. Its expectation value is lowered only if the pair amplitude changes sign across the Fermi surface,
leading to s$_\pm$-wave pairing, while conventional (even) s-wave pairing is disfavoured.
N\'eel order and s$_\pm$ pairing are thus two sides of the same coin. This reflects an exact SU(4)$\simeq$SO(6) symmetry of $H_p$, which contains
Zhang's SO(5) group: $T_j^\dagger$ is the product of the four local modes $(\psi^\dagger_{j\uparrow+},\psi^\dagger_{j\downarrow+},(-1)^j\psi^\dagger_{j\uparrow-},(-1)^j\psi^\dagger_{j\downarrow-})$,
hence invariant under any SU(4) transformation of them, which also leaves $\Hz$ and $|F\rangle$ invariant (at half filling, for a
particle-hole and inversion symmetric dispersion and a single envelope depending on $|\en_\bk|$
only). N\'eel order and s$_\pm$ pairing with gap function
${\rm sgn}(\en_\bk)$ thus belong to the same multiplet, together with a charge current (Sec.~\ref{S-sec:mainresults}). N\'eel order is disfavoured without nesting (e.g.\ by doping).
We will see in Sec.~\ref{S-sec:twoenv} that a second, d-wave envelope breaks SU(4) down to the symmetry
SU(2)$_{\rm spin}\times$SU(2)$_{\rm pseudo}\simeq$ SO(4) of the half-filled Hubbard model, with $\mathbf J$ the pseudospin
(see Sec.~\ref{S-sec:dwaveCC} for the proof). This lifts the N\'eel/s$_\pm$ degeneracy, since N\'eel order is a spin triplet, 
while s$_\pm$ pairing belongs to a pseudospin triplet, and leads to a richer phase diagram, including d-wave pairing
and d-density waves.

\subsection{Mean field around the Fermi sea}\label{S-sec:mf}
We test the stability of the Fermi sea $|F\rangle$ with quasi-free (Slater/BCS-type) trial states carrying a N\'eel order parameter,
\begin{equation}
|\Phi\rangle=\prod_{\bk\in H,\sigma}\big(\cos\theta_\bk\,c^\dagger_{\bk\sigma}+\sigma\sin\theta_\bk\,c^\dagger_{\bk+\bQ,\sigma}\big)|0\rangle ,
\end{equation}
where $H$ is the set of momenta with $\en_\bk<0$, $\bQ\equiv\bpi$, and $\sigma=\pm1$ for spin $\uparrow,\downarrow$.
For a charge density wave, we can simply replace $\sigma \to 1$ inside the product.
In order to compute the variational energy per site $E_2=\big[\langle\Phi|H_p|\Phi\rangle/\langle\Phi|\Phi\rangle-\langle F|H_p|F\rangle\big]/N$, 
we just need Wick's theorem and the one-particle contractions, which read:
\begin{equation}
\langle c^\dagger_{\bk\sigma}c_{\bk\sigma}\rangle=\cos^2\theta_\bk,\qquad \langle c^\dagger_{\bk+\bQ,\sigma}c_{\bk+\bQ,\sigma}\rangle=\sin^2\theta_\bk,\qquad
\langle c^\dagger_{\bk\sigma}c_{\bk+\bQ,\sigma}\rangle=\langle c^\dagger_{\bk+\bQ,\sigma}c_{\bk\sigma}\rangle=\sigma\,\kappa_\bk ,
\label{S-eq:avg}
\end{equation}
with $\kappa_\bk=\sin\theta_\bk\cos\theta_\bk$, that depends only on $|\en_\bk|$ ($\kappa_{\bk+\bQ}=\kappa_\bk$) and that we write $\kappa(|\en_\bk|)$.
By expanding to second order in the order parameter $\kappa$ (enough to investigate stability), the energy per site, 
measured from $\langle F|H_p|F\rangle$, reads:
\begin{equation}
E_2=\underbrace{4\!\int_0^\infty\!d\en\, \rho(\en) \,\en\,\kappa(\en)^2}_{\Hz}\
\underbrace{-\,8M\tilde M}_{W}\ \underbrace{+\,4c_6M^2
-4\!\int_0^\infty\!d\en\, \rho(\en)\,w(\en)\,\kappa(\en)^2}_{V_6},
\label{S-eq:E2}
\end{equation}
with the terms
$M=\int_0^\infty\!d\en\,\rho(\en)\, F(\en)^2\kappa(\en),$ 
$\tilde M=\int_0^\infty\!d\en\,\rho(\en)\,\en\, F(\en)^2\kappa(\en)$,
$c_6=\int_0^\infty\!d\en\rho(\en)\,\en F(\en)^4$, $ w(\en_\bk)=3\mathcal V_0g_0^2\, F(\en_\bk)^2$,
$g_0=\int_0^\infty d\en\rho(\en) F(\en)^2$ and $\mathcal V_0=\int_0^\infty d\en \rho(\en)\,\en F(\en)^2$ (for
a charge density wave, the $W$ term changes sign).
The s$_\pm$ pairing channel gives the same expression by SU(4) symmetry and is not considered separately.

Let us show that with $\Hz+W$ alone, we get a Cooper-type instability.
Without $V_6$, stationarity of $E_2$ gives the order parameter
$\kappa(|\en_\bk|)= F(\en_\bk)^2(M+\tilde M/|\en_\bk|)$, so the gap equation can be closed both
on $M$ and $\tilde M$. By linearization, we get:
\begin{equation}
\begin{pmatrix}M\\ \tilde M\end{pmatrix}=\,V
\begin{pmatrix}M\\ \tilde M\end{pmatrix},\qquad
V=\begin{pmatrix}a_0&L\\ a_1&a_0\end{pmatrix},
\end{equation}
with
\begin{equation}
a_0=\int_0^\infty\!d\en\,\rho(\en)\, F(\en)^4,
\; a_1=\int_0^\infty\!d\en\,\rho(\en)\,\en F(\en)^4,\;
L=\int_\omega^\infty\!d\en\,\rho(\en)\,\frac{F(\en)^4}{\en}\simeq\rho(0) F(0)^4\ln\frac1\omega .
\end{equation}
The eigenvalues of $V$ are $a_0\pm\sqrt{a_1L}$. The N\'eel channel is thus unstable as soon as 
$a_0+\sqrt{a_1L}>1$; since $L$ diverges logarithmically as the infrared cutoff $\omega\to0$, 
this happens for any cluster amplitude, with an exponentially small scale when the amplitude is small. 
For the CDW, we find the criterion $-a_0+\sqrt{a_1L}>1$, which also diverges, but is pre-empted by
the Néel instability. Thus the truncated parent Hamiltonian without $V_6$ has always a ground state
with long-range order. Let us prove that the $V_6$ term eliminates this instability.

Now bringing back $V_6$, stationarity of the full Eq.~(\ref{S-eq:E2}) without Pauli term gives, using $c_6=a_1$,
$\kappa(|\en_\bk|)=F(\en_\bk)^2\big[(1-a_1/|\en_\bk|)M+\tilde M/|\en_\bk|\big]$, and the linearization gives:
\begin{equation}
\begin{pmatrix}M\\ \tilde M\end{pmatrix}=V'\begin{pmatrix}M\\ \tilde M\end{pmatrix},\qquad
V'=\begin{pmatrix}a_0-a_1L&L\\ a_1(1-a_0)&a_0\end{pmatrix}.
\end{equation}
In contrast with the case without the $V_6$ contribution, the two eigenvalues of the matrix $V'$, which read
$\lambda_\pm=a_0-a_1L/2\pm\sqrt{a_1L(a_1L/4+1-a_0)}$, satisfy $\lambda_\pm<1$ for all $L$.
Thus no logarithmic instability occurs at mean-field level for the full parent Hamiltonian $H_p=\Hz+W+V_6$.

We have checked numerically that for any value of the effective temperature $T^*$ parametrizing the
envelope, no instability to long-range order is possible within mean-field theory.
Since $H_p\ge0$ and $H_p|\Psi\rangle=0$, $|\Psi\rangle$ is an exact ground state of $H_p$, and whether it
carries long-range order is actually decided by the leading eigenvalue $\lambda$ in the structure factor of $|\Psi\rangle$,
as shown in Sec.~\ref{S-sec:structurefactors}. The actual transition for long range order,
found at the value $T^*_c=0.639\,t^*$ for the pseudo-thermal family in the main text, is in fact controlled by the local two-particle vertices of
Sec.~\ref{S-sec:structurefactors}, which encode the non-Gaussian correlations of the exact state: they lie beyond a static mean field or a
perturbative expansion around $|F\rangle$, but are captured exactly at $d=\infty$ by the local (DMFT-like) treatment.

\subsection{Single-particle excitations of the parent Hamiltonian}\label{S-sec:parent}
\begin{figure}[h]
\centering\includegraphics[width=0.5\textwidth]{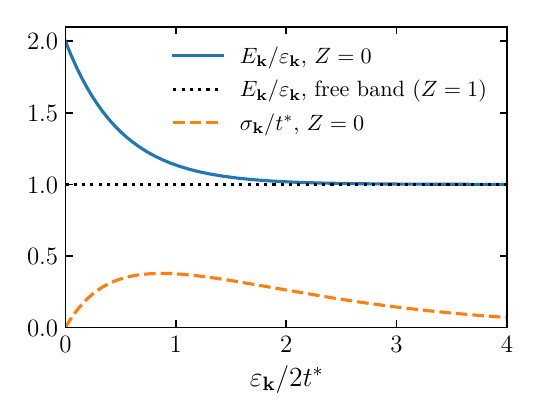}
\caption{Mean energy $E_\bk$ (solid) and energy width $\sigma_\bk/t^*$ (dashed)
of the single-particle excitation $c^\dagger_{\bk\sigma}|\Psi\rangle$ built on top of
the coupled cluster ground state $|\Psi\rangle$ defined by the pseudo-thermal momentum
distribution function with effective temperature $T^*=t^*$.
The vanishing of $\sigma_\bk$ shows that the excitation is an asymptotic eigenstate of $H_p$
at high energy, and a good description near the Fermi level.}
\label{S-fig:excitation}
\end{figure}

We consider the single particle excitation 
$|\chi_\bk\rangle=c^\dagger_{\bk\sigma}|\Psi\rangle$ with $\en_\bk>0$, and characterize how far it is from 
an eigenstate of $H_p$ by its mean energy and its energy variance,
\begin{align}
E_\bk&=\frac{\langle\chi_\bk|H_p|\chi_\bk\rangle}{\langle\chi_\bk|\chi_\bk\rangle},\nonumber\\
\sigma_\bk^2&=\frac{\langle\chi_\bk|\big(H_p-E_\bk\big)^2|\chi_\bk\rangle}{\langle\chi_\bk|\chi_\bk\rangle}
=\frac{\big\|H_p|\chi_\bk\rangle\big\|^2}{\langle\chi_\bk|\chi_\bk\rangle}-E_\bk^2 .
\label{S-eq:Esigdef}
\end{align}
The key property is that $c^\dagger_{\bk\sigma}$ has a simple anticommutator with all the $a_{\bq\sigma'}$
defined in Eq.~(\ref{S-eq:annihilator}):
\begin{equation}
\{a_{\bq\sigma'},c^\dagger_{\bk\sigma}\}=\delta_{\bq\bk}\delta_{\sigma\sigma'}\qquad(\en_\bk>0).
\label{S-eq:anticom}
\end{equation}
Indeed $\{b_{\bq\sigma'},c^\dagger_{\bk\sigma}\}=\delta_{\bq\bk}\delta_{\sigma\sigma'}$, while $[b_{\bq\sigma'},T^\dagger]$ is a sum of products of particle creation
operators $c^\dagger_{\bk'}$ ($\en_{\bk'}>0$) and hole creation operators $c_{\bk'}$ ($\en_{\bk'}<0$), all of which anticommute with
$c^\dagger_{\bk\sigma}$. Using $a_{\bq\sigma'}|\Psi\rangle=0$,
\begin{equation}
H_p|\chi_\bk\rangle=\sum_{\bq\sigma'}|\en_\bq|\,a^\dagger_{\bq\sigma'}\{a_{\bq\sigma'},c^\dagger_{\bk\sigma}\}|\Psi\rangle
=\en_\bk\,a^\dagger_{\bk\sigma}|\Psi\rangle .
\label{S-eq:Hpchi}
\end{equation}
From Eq.~(\ref{S-eq:Hpchi}),
\begin{equation}
\langle\chi_\bk|H_p|\chi_\bk\rangle=\en_\bk\langle\Psi|c_{\bk\sigma}a^\dagger_{\bk\sigma}|\Psi\rangle
=\en_\bk\langle\Psi|\{a_{\bk\sigma},c^\dagger_{\bk\sigma}\}|\Psi\rangle^*=\en_\bk\langle\Psi|\Psi\rangle,
\label{S-eq:excitationsandwich}
\end{equation}
while
$\langle\chi_\bk|\chi_\bk\rangle=\langle\Psi|c_{\bk\sigma}c^\dagger_{\bk\sigma}|\Psi\rangle=[1-n(\en_\bk)]\langle\Psi|\Psi\rangle$. 
Hence the mean energy of the excitation is
\begin{equation}
E_\bk=\frac{\en_\bk}{1-n(\en_\bk)}=\en_\bk\big[1+f(\en_\bk)^2\big],
\label{S-eq:Ek}
\end{equation}
where, anticipating Sec.~\ref{S-sec:structurefactors}, $F(\en_\bk)=\G^{-3/2}f(\en_\bk)$ with $\G$ the Weiss field of the local problem and
$n(\en_\bk)=f(\en_\bk)^2/[1+f(\en_\bk)^2]$ the momentum distribution for $\en_\bk>0$, see Eq.~(\ref{S-eq:Fn}). Now considering the variance, from Eq.~(\ref{S-eq:Hpchi}), 
we have $\|H_p|\chi_\bk\rangle\|^2=\en_\bk^2\langle\Psi|a_{\bk\sigma}a^\dagger_{\bk\sigma}|\Psi\rangle$. Writing
$a_{\bk\sigma}=c_{\bk\sigma}+R_{\bk\sigma}$ with $R_{\bk\sigma}=[c_{\bk\sigma},T^\dagger]$, and using $a_{\bk\sigma}|\Psi\rangle=0$ and
$\{R_{\bk\sigma},c^\dagger_{\bk\sigma}\}=0$,
\begin{align}
\frac{\langle\Psi|a_{\bk\sigma}a^\dagger_{\bk\sigma}|\Psi\rangle}{\langle\Psi|\Psi\rangle}
=\frac{\langle\Psi|\{a_{\bk\sigma},a^\dagger_{\bk\sigma}\}|\Psi\rangle}{\langle\Psi|\Psi\rangle}
=1+\frac{\langle\Psi|\{R_{\bk\sigma},R^\dagger_{\bk\sigma}\}|\Psi\rangle}{\langle\Psi|\Psi\rangle}.
\label{S-eq:aadag}
\end{align}
With $T^\dagger=\sum_j\psi^\dagger_{j\uparrow+}\psi^\dagger_{j\downarrow+}\psi^\dagger_{j\downarrow-}\psi^\dagger_{j\uparrow-}$ and
$\{c_{\bk\sigma},\psi^\dagger_{j\sigma+}\}=N^{-1/2}F(\en_\bk)e^{-i\bk\cdot\bm r_j}$, the commutator
removes the field $\psi^\dagger_{j\sigma+}$ from each cluster term; for $\sigma={\uparrow}$,
\begin{equation}
R_{\bk\uparrow}=\frac{F(\en_\bk)}{\sqrt N}\sum_je^{-i\bk\cdot\bm r_j}\,Q_j^\dagger,\qquad
Q_j^\dagger=\tau^\dagger_{j\uparrow+}=\psi^\dagger_{j\downarrow+}\psi^\dagger_{j\downarrow-}\psi^\dagger_{j\uparrow-},
\label{S-eq:Rk}
\end{equation}
and similarly for $\sigma={\downarrow}$. Hence
$\langle\{R_{\bk\sigma},R^\dagger_{\bk\sigma}\}\rangle=F(\en_\bk)^2N^{-1}\sum_{jl}e^{-i\bk\cdot(\bm r_j-\bm r_l)}
\langle\{Q_j^\dagger,Q_l\}\rangle$. For $j\neq l$, the
anticommutator requires at least one propagator between $j$ and $l$, and since the disconnected parts vanish (the averages of $\psi^\dagger\psi^\dagger$
at one site are zero), every term of the lattice sum carries at least $d^{-3|\bm r_j-\bm r_l|/2}$; the sum over $l$
then vanishes at $d=\infty$, and only $j=l$ survives:
\begin{align}
\label{S-eq:finalexpect}
\frac{\langle\Psi|a_{\bk\sigma}a^\dagger_{\bk\sigma}|\Psi\rangle}{\langle\Psi|\Psi\rangle}&=1+F(\en_\bk)^2\,\Omega,\\
\Omega&=\frac{\langle\Psi|\{Q^\dagger_o,Q_o\}|\Psi\rangle}{\langle\Psi|\Psi\rangle},
\label{S-eq:Wdef}
\end{align}
a local quantity, independent of $\bk$, that we will evaluate at the cavity site $o$. 
Inserting Eqs.~(\ref{S-eq:Ek}) and (\ref{S-eq:Wdef}) in Eq.~(\ref{S-eq:Esigdef}), we get the squared
energy variance:
\begin{equation}
\sigma_\bk^2=\frac{\en_\bk^2\big(1+F(\en_\bk)^2\Omega\big)}{1-n(\en_\bk)}-E_\bk^2
=E_\bk^2\Big[\big(1+F(\en_\bk)^2\Omega\big)\big(1-n(\en_\bk)\big)-1\Big].
\label{S-eq:sigma}
\end{equation}
With the normalized coupled cluster amplitude $F(\en_\bk)^2=\G^{-3}f(\en_\bk)^2$ 
and the momentum distribution $n(\en_\bk)=1-1/(1+f(\en_\bk)^2)$, Eq.~(\ref{S-eq:sigma}) simplifies to
\begin{align}
E_\bk&=\frac{\en_\bk}{1-n(\en_\bk)},\qquad
\sigma_\bk= E_\bk \Big[n(\en_\bk)\Big(\frac{\Omega}{\G^3}-1\Big)\Big]^{1/2}.
\label{S-eq:result_parent}
\end{align}
These results are shown in Fig.~\ref{S-fig:excitation}

We finally compute the local quantity $\Omega$. 
The three modes in $Q_o$ are distinct local modes of the cluster operator, that we label
by index $r=(\downarrow+, \downarrow-,\uparrow-)$. 
They obey $\{\psi_r,\psi_{r'}^\dagger\}=g_0 \delta_{rr'}$, where:
\begin{equation}
g_0=\int_0^\infty d\en\,\rho(\en)F(\en)^2=\G^{-3}\int_0^\infty d\en\,\rho(\en)f(\en)^2
\end{equation}
(note that both particle/hole indices give the same value, due to particle--hole symmetry). 
Expressing
$Q_o Q_o^\dagger =\prod_r\psi_r\psi_r^\dagger$ and 
$Q_o^\dagger Q_o=\prod_r\psi_r^\dagger\psi_r=\prod_r(g_0-\psi_r\psi_r^\dagger)$, both written with
anti-normal-ordered factors, whose Grassmann numbers are obtained 
by $\psi_r\to\phi_r$, $\psi^\dagger_r\to\bar\phi_r$. 
Let us define S by a given subset of the ensemble $(\downarrow+, \downarrow-,\uparrow-)$ taken by
index $r$. From Ref.~\cite{CCLargeD}, in the local problem, a product of $\phi_r\bar\phi_r$ over a
non-empty subset $S$ only receives the Gaussian contribution, because the term $T_o\bar T_o$ contains
every $\phi_r\bar\phi_r$ once and is killed by nilpotency. Thus:
\begin{equation}
\Big\langle\prod_{r\in S}\phi_r\bar\phi_r\Big\rangle_{\rm loc}=\frac{\G^{|S|}}{1+\G^4},
\end{equation}
with $|S|$ the size of set $S$ (an integer between 1 and 3).
For $|S|=1$, this is just the local propagator $G^{\rm loc}_{11}=\G/(1+\G^4)$ of 
Sec.~\ref{S-sec:structurefactors}, which by the self-consistency must coincide with the lattice value
$\langle\psi_r\psi_r^\dagger\rangle=\int_0^\infty d\en\,\rho(\en)\,F(\en)^2(1-n(\en))$. 
From~(\ref{S-eq:Wdef}), $\Omega = \langle Q_o Q_o^\dagger\rangle + \langle Q_o^\dagger Q_o\rangle = 
\langle\prod_r\psi_r\psi_r^\dagger\rangle + \langle\prod_r(g_0-\psi_r\psi_r^\dagger)\rangle$ and summing over the
appearing subsets Grassmann pairs:
\begin{equation}
\Omega= \frac{\G^3}{1+\G^4} + g_0^3 - 3g_0^2 \frac{\G}{1+\G^4} + 3g_0 \frac{\G^2}{1+\G^4} - \frac{\G^3}{1+\G^4}
= \frac{\G^3+g_0^3\G^4+(g_0-\G)^3}{1+\G^4}.
\label{S-eq:W}
\end{equation}

\subsection{Density of states and pseudogap}
\label{S-sec:LDOSmoments}
The single-particle addition spectrum of the parent Hamiltonian at momentum $\bk$ is given by
Lehmann formula:
$A^+(\bk,\omega)=\sum_m|\langle m|c^\dagger_{\bk\sigma}|\Psi\rangle|^2\,\delta(\omega-E_m)/\langle\Psi|\Psi\rangle$,
with $|m\rangle$ and $E_m$ the normalized many-body eigenstates and eigenvalues of the parent Hamiltonian:
$H_p|m\rangle=E_m|m\rangle$. 
Since $H_p\geq0$ and $H_p|\Psi\rangle=0$, $A^+(\bk,\omega)$ has support only on $\omega\geq0$.
Inserting the closure relation $\sum_m|m\rangle\langle m|=1$ and integrating in frequency
gives the formal expression of the moments for integer $n\geq0$:
\begin{equation}
\int d\omega\,\omega^n A^+(\bk,\omega)
=\frac{\langle\Psi|c_{\bk\sigma}(H_p)^{\,n}\,c^\dagger_{\bk\sigma}|\Psi\rangle}{\langle\Psi|\Psi\rangle}.
\label{S-eq:moments_def}
\end{equation}
These are static expectation values in the coupled cluster state, which can be evaluated
with the same technology as the correlation functions of Sec.~\ref{S-sec:structurefactors}.
The first moments $n=0,1,2$ are actually easily obtained from the results of Sec.~\ref{S-sec:parent} as we now show.
Here we will use heavily $H_\text{p}=\sum_{\bk\sigma}|\en_\bk|\,a^\dagger_{\bk\sigma}a_{\bk\sigma}$ with
$a_{\bk\sigma}=e^{-T^\dagger}b_{\bk\sigma}e^{T^\dagger}=b_{\bk\sigma}+[b_{\bk\sigma},T^\dagger]$.

\paragraph{Exact moments for the coherent branch.}
We focus first on the positive energy branch $\en_\bk>0$.
For the zeroth moment, Eq.~(\ref{S-eq:moments_def}) is exactly:
\begin{equation}
\int d\omega\, A^+(\bk,\omega) = 
\langle c_{\bk\sigma}c^\dagger_{\bk\sigma}\rangle=1-n(\en_\bk).
\label{S-eq:zeromoment}
\end{equation}
This holds for all $\en_\bk$ by definition of the momentum distribution function,
which is the defining property of the coupled cluster state.
For the first moment, we use Eq.~(\ref{S-eq:excitationsandwich}), and find exactly:
\begin{equation}
\int d\omega\,\omega A^+(\bk,\omega) = \en_\bk \quad (\en_\bk>0),
\label{S-eq:firstmoment}
\end{equation}
giving back the mean energy~(\ref{S-eq:result_parent}) of the coherent branch in the local density of states:
\begin{equation}
E_\bk = \frac{\int d\omega\,\omega A^+(\bk,\omega)}{\int d\omega\, A^+(\bk,\omega)} 
= \frac{\en_\bk}{1-n(\en_\bk)} \quad (\en_\bk>0).
\label{S-eq:meanEk}
\end{equation}
Finally, for the second moment, we note that
$\langle\Psi|c_{\bk\sigma}(H_p)^2c^\dagger_{\bk\sigma}|\Psi\rangle=\|H_p|\chi_\bk\rangle\|^2
=\en_\bk^2\langle\Psi|a_{\bk\sigma}a^\dagger_{\bk\sigma}|\Psi\rangle$ from Eq.~(\ref{S-eq:Hpchi}).
Since by construction $a^\dagger_{\bk\sigma}|\Psi\rangle=0$, we get
$\langle\Psi|c_{\bk\sigma}(H_p)^2c^\dagger_{\bk\sigma}|\Psi\rangle
=\en_\bk^2\langle\Psi|\{a_{\bk\sigma},a^\dagger_{\bk\sigma}\}|\Psi\rangle$.
With $a_{\bk\sigma}=c_{\bk\sigma}+R_{\bk\sigma}$, the cross terms vanish,
$\{c_{\bk\sigma},R^\dagger_{\bk\sigma}\}=\{R_{\bk\sigma},c^\dagger_{\bk\sigma}\}^\dagger=0$,
because $R_{\bk\sigma}$ is a sum over sites of products of three envelope operators $\psi^\dagger$,
each of which is either a linear combination of $c^\dagger_{\bk'\sigma'}$ with $\en_{\bk'}>0$, or
of $c_{\bk'\sigma'}$ with $\en_{\bk'}<0$. All of these anticommute with $c^\dagger_{\bk\sigma}$
for $\en_\bk>0$ (we consider here only the positive energy branch).
Combining with Eq.~(\ref{S-eq:firstmoment}), we get the exact second moment:
\begin{equation}
\int d\omega\,\omega^2A^+(\bk,\omega)=\en_\bk^2\Big[1+\frac{\langle\Psi|\{R_{\bk\sigma},R^\dagger_{\bk\sigma}\}|\Psi\rangle}{\langle\Psi|\Psi\rangle}\Big]
=\en_\bk^2\big[1+F(\en_\bk)^2\,\Omega\big] \quad (\en_\bk>0),
\end{equation}
where the last step uses Eq.~(\ref{S-eq:aadag}) and Eq.~(\ref{S-eq:finalexpect}).

\paragraph{Exact moments for the shadow branch.}
The zeroth moment~(\ref{S-eq:zeromoment}) is general, and holds for both signs of $\en_\bk$, but the first and second moments
derived above hold only for $\en_\bk>0$. 
Clearly the first moment~(\ref{S-eq:firstmoment}) cannot be equal to $\en_\bk<0$, since $A^+(\bk,\omega)$ has support on $\omega\geq0$.
The difference stems from the anticommutator $\{a_{\bq\sigma'},c^\dagger_{\bk\sigma}\}$, which is no longer a c-number
for $\en_\bk<0$.
This branch, in which an electron is added in the partially empty states below the Fermi level, exists only because of the smearing of
the momentum distribution; by particle--hole symmetry it is equivalent to the removal of an electron above the Fermi level.
Since $a_{\bk\sigma}|\Psi\rangle=0$, we have $b_{\bk\sigma}|\Psi\rangle=-R_{\bk\sigma}|\Psi\rangle$ and, 
using $a_{\bq\sigma'}|\Psi\rangle=0$ again:
\begin{align}
H_p\,b_{\bk\sigma}|\Psi\rangle&=\sum_{\bq\sigma'}|\en_\bq|\,a^\dagger_{\bq\sigma'}\{a_{\bq\sigma'},b_{\bk\sigma}\}|\Psi\rangle
=\sum_{\bq\sigma'}|\en_\bq|\,a^\dagger_{\bq\sigma'}D_{\bq\sigma'}|\Psi\rangle,\nonumber\\
D_{\bq\sigma'}&=\{R_{\bq\sigma'},b_{\bk\sigma}\},
\label{S-eq:Hpb}
\end{align}
since $\{b_{\bq\sigma'},b_{\bk\sigma}\}=0$.
For the first moment, $\langle\Psi|b^\dagger_{\bk\sigma}H_pb_{\bk\sigma}|\Psi\rangle
=\sum_{\bq\sigma'}|\en_\bq|\,\langle D^\dagger_{\bq\sigma'}D_{\bq\sigma'}\rangle$ by
anticommuting $a^\dagger_{\bq\sigma'}$ through $b^\dagger_{\bk\sigma}$.
As before, the sum over $\bq$ produces the kernel $\mathcal V_\rho(\bm r)$ of Eq.~(\ref{S-eq:kernelV}) between 
the spatial sites of $D^\dagger$ and $D$, and pairs of envelope operators on different
sites are correlated only through two lines, so that at $d=\infty$ only the on-site terms survive. 
Each of them involves a local average of two distinct modes, 
$\langle\phi_a\bar\phi_a\phi_b\bar\phi_b\rangle_{\rm loc}=\G^2/(1+\G^4)$, 
and one finds, with the on-site kernel 
$\mathcal V_0=\int_0^\infty d\en\,\rho(\en)\,\en F(\en)^2$ of Sec.~\ref{S-sec:split},
\begin{equation}
\int d\omega\,\omega A^+(\bk,\omega)=3F(\en_\bk)^2\mathcal V_0\,\frac{\G^2}{1+\G^4}\qquad(\en_\bk<0).
\label{S-eq:firstmoment_sh}
\end{equation}
For $\en_\bk<0$, the addition spectrum is the shadow branch. 
Its weight is still given by the zeroth moment 
$\int d\omega\,A^+(\bk,\omega)=\langle c_{\bk\sigma}c^\dagger_{\bk\sigma}\rangle=1-n(\en_\bk)$,
where $1-n(\en_\bk)=f_\bk^2/(1+f_\bk^2)$ is the probability that the electron is missing below the Fermi level, 
and its first moment is Eq.~(\ref{S-eq:firstmoment_sh}).
With the amplitude $f_\bk^2=|\Sigma|F(\en_\bk)^2=\G^3F(\en_\bk)^2$ from the large-$d$ self-consistency, the shadow
band is centered around the energy:
\begin{equation}
E^{\rm shadow}_\bk=\frac{3F(\en_\bk)^2\mathcal V_0}{1-n(\en_\bk)}\frac{\G^2}{1+\G^4}=\frac{3\mathcal V_0}{\G+\G^5}\,\big(1+f_\bk^2\big),
\label{S-eq:Eshadow}
\end{equation}
which disperses at most by a factor 2 since $0\leq f_\bk\leq1$.
The negative energy branch thus adds weight in the density of states at positive
energies near (\ref{S-eq:Eshadow}).
For the second moment, we use again 
$\langle\Psi|b^\dagger_{\bk\sigma}H_p^2b_{\bk\sigma}|\Psi\rangle=\|H_pb_{\bk\sigma}|\Psi\rangle\|^2$, 
and Eq.~(\ref{S-eq:Hpb}) together with
$a_{\bq\sigma'}a^\dagger_{\bq'\sigma''}=\{a_{\bq\sigma'},a^\dagger_{\bq'\sigma''}\}-a^\dagger_{\bq'\sigma''}a_{\bq\sigma'}$
and $a_{\bq\sigma'}D_{\bq'\sigma''}|\Psi\rangle=[a_{\bq\sigma'},D_{\bq'\sigma''}]|\Psi\rangle$,
which gives the exact decomposition:
\begin{align}
\label{S-eq:T123}
\int d\omega\,\omega^2A^+(\bk,\omega)&=T_1+T_2-T_3,\\
T_1&=\sum_{\bq}\en_\bq^2\,\langle D^\dagger_\bq D_\bq\rangle,\nonumber\\
T_2&=\sum_{\bq\bq'}|\en_\bq||\en_{\bq'}|\,\langle D^\dagger_\bq\{R_\bq,R^\dagger_{\bq'}\}D_{\bq'}\rangle,\nonumber\\
T_3&=\sum_{\bq\bq'}|\en_\bq||\en_{\bq'}|\,\langle[a_{\bq'},D_\bq]^\dagger[a_\bq,D_{\bq'}]\rangle,\nonumber
\end{align}
where we used $\{a_\bq,a^\dagger_{\bq'}\}=\delta_{\bq\bq'}+\{R_\bq,R^\dagger_{\bq'}\}$ and $[a_\bq,D_{\bq'}]=[b_\bq,D_{\bq'}]$, 
the spin indices being implicit and
the averages normalized by $\langle\Psi|\Psi\rangle$. 
At $d=\infty$, $T_1$ is local and gives $3F(\en_\bk)^2\mathcal V_2\G^2/(1+\G^4)$, 
with $\mathcal V_2=\int_0^\infty d\en\,\rho(\en)\,\en^2F(\en)^2$. 
In $T_3$, $[b_\bq,D_{\bq'}]$ removes
one more field, leaving a single envelope operator, and the two kernels produced by the sums over $\bq$ and $\bq'$ make it local:
$T_3=-6F(\en_\bk)^2\mathcal V_0^2\,\G/(1+\G^4)$. In $T_2$, besides the local term, two non-local contributions survive: a one-line term, in which the
anticommutator $\{R_\bq,R^\dagger_{\bq'}\}$ between different sites contracts the leg of $b_{\bk\sigma}$, whose sum over sites with the phase of $\bk$
gives $F(\en_\bk)^2-g_0$; and a disconnected term, in which $D^\dagger$ and $D$ sit on one site and the anticommutator on another, whose sum gives
$a_2-\mathcal V_0^2$ with $a_2=\int_0^\infty d\en\,\rho(\en)\,\en^2F(\en)^4$ (continuing the moments $a_0$, $a_1$ of Sec.~\ref{S-sec:mf}). 
The second moment for $\en_\bk<0$ reads:
\begin{equation}
\int d\omega\,\omega^2A^+(\bk,\omega)=B F(\en_\bk)^2+C\,F(\en_\bk)^4\quad (\en_\bk<0),
\label{S-eq:secondmoment_sh}
\end{equation}
with $C=\frac{9\mathcal V_0^2\G^4}{(1+\G^4)^2}$ and
\begin{equation}
B=\frac{3\G}{1+\G^4}\bigg[\mathcal V_2\G+2\mathcal V_0^2+\frac{\mathcal V_0^2\,\G^2g_0(g_0-2\G)(4+\G^4)
+a_2\,\G g_0\big[(1+\G^4)g_0^2-3\G g_0+3\G^2\big]}{1+\G^4}\bigg].
\end{equation}

\paragraph{Local density of states.}
For $\en>0$, we denote by $A_{n\rho}(\en)=\int d\omega\,\omega^nA^+(\bk,\omega)$ the moments of the addition spectrum at 
momentum $\bk$ with energy $\en_\bk=\rho\en$, with $\rho=+$ for the particle branch and $\rho=-$ for
the shadow branch. From the derivation above, we have:
\begin{alignat}{3}
A_{0+}(\en)&=1-n(\en),&\qquad A_{1+}(\en)&=\en,&\qquad A_{2+}(\en)&=\en^2\big[1+F(\en)^2\Omega\big],\\
A_{0-}(\en)&=1-n(-\en),&\qquad A_{1-}(\en)&=3F(\en)^2\mathcal V_0\,\frac{\G^2}{1+\G^4},&\qquad A_{2-}(\en)&=B\,F(\en)^2+C\,F(\en)^4.
\end{alignat}
The local density of states reads at particle-hole symmetry
$N(\omega)=N^{-1}\sum_\bk A^+(\bk,|\omega|)$, and is approximated by replacing each branch by the positive 
distribution on $\omega\geq0$ with the same exact zeroth, first and second moments, which gives:
\begin{eqnarray}
N(\omega)&=&\sum_{\rho=\pm}\int_0^\infty d\en\,\rho(\en)\,A_{0\rho}(\en)\,
\frac{|\omega|^{\kappa_\rho(\en)-1}\,e^{-|\omega|/\theta_\rho(\en)}}
{\Gamma[\kappa_\rho(\en)]\,[\theta_\rho(\en)]^{\kappa_\rho(\en)}},\\
\kappa_\rho(\en)&=&\frac{A_{1\rho}(\en)^2}{A_{0\rho}A_{2\rho}(\en)-A_{1\rho}^2(\en)},\qquad
\theta_\rho(\en)=\frac{A_{0\rho}(\en)A_{2\rho}(\en)-A_{1\rho}^2(\en)}{A_{0\rho}(\en)A_{1\rho}(\en)},
\label{S-eq:Nmoments}
\end{eqnarray}
with $\Gamma[\kappa_\rho(\en)]$ Euler's Gamma function. For every energy shell and both branches, this reproduces the weight
$A_{0\rho}(\en)$, the centroid $A_{1\rho}(\en)/A_{0\rho}(\en)$ 
and the variance $A_{2\rho}(\en)/A_{0\rho}(\en)-(A_{1\rho}(\en)/A_{0\rho}(\en))^2$; 
it has support on $\omega\geq0$, reduces to 
$A_{0\rho}(\en)\,\delta(\omega-A_{1\rho}(\en)/A_{0\rho}(\en))$ when the width vanishes, and integrates 
to $\int_0^\infty d\en\,\rho(\en)=\frac12$, the free value. 

\subsection{DMFT solution of the parent coupled-cluster Hamiltonian}\label{S-sec:dmft}
We provide here an alternative derivation of the local density of states via an explicit solution
of the parent Hamiltonian via the DMFT mapping. It makes explicit that the dynamical lattice
self-energy acquires a continuous momentum dependence via the envelope functions of the coupled-cluster 
ansatz (already for a single envelope). This is totally beyond the capacities of the standard
DMFT approach to the Hubbard model, which can only deliver local self-energies at the single-site level.
We find that the local density of states is exactly pinned
to the value $N(0)/\rho(0) = 1/4$ in the limit $T^*\to 0$.

\paragraph{Single-particle dynamical propagators.}
The parent Hamiltonian $H_p=\sum_{\bk\sigma}|\en_\bk|\,a^\dagger_{\bk\sigma}a_{\bk\sigma}$ is written with the dressed fermionic operators
$a_{\bk\sigma}=e^{-\Td}b_{\bk\sigma}e^{\Td}=b_{\bk\sigma}+[b_{\bk\sigma},\Td]$, where the expansion stops at the first commutator since the latter contains only
creation operators and commutes with $\Td$. We define the three-fermion term $\tau^\dagger_{j\sigma\rho}=\partial T^\dagger_j/\partial\psi^\dagger_{j\sigma\rho}$. The operator
$b_{\bk\sigma}$ anticommutes with all local fields except $\psi^\dagger_{j\sigma\rho}$ with
$\rho={\rm sgn}\,\en_\bk$, which gives
$\{b_{\bk\sigma},\psi^\dagger_{j\sigma\rho}\}=N^{-1/2}F(\en_\bk)\,e^{-i\rho\bk\cdot\br_j}$; since $T^\dagger_j$ is even, we readily get from the previous commutator
\begin{equation}
a_{\bk\sigma}=b_{\bk\sigma}+F(\en_\bk)\,\sum_\rho\theta(\rho\en_\bk)\,\tau^\dagger_{\bk\sigma\rho},\qquad
\tau^\dagger_{\bk\sigma\rho}=\frac{1}{\sqrt N}\sum_je^{-i\rho\bk\cdot\br_j}\,\tau^\dagger_{j\sigma\rho}.
\label{S-eq:abk}
\end{equation}
In the coherent-state path integral formulation of the parent Hamiltonian, we get the full action:
\begin{equation}
S=\sum_{\bk\sigma}\int d\tau\Big[\bar b_{\bk\sigma}\partial_\tau b_{\bk\sigma}+|\en_\bk|\,\bar a_{\bk\sigma}a_{\bk\sigma}\Big],
\end{equation}
and each term $|\en_\bk|\,\bar a_{\bk\sigma}a_{\bk\sigma}$ is decoupled with an auxiliary fermion $\zeta_{\bk\sigma}$, using the Grassmann
identity $e^{-|\en|\bar aa}\propto\int d\bar\zeta d\zeta\,\exp[\bar\zeta\zeta/|\en|-\bar\zeta a-\bar a\zeta]$, obtained by completing the square.
Since $H_p$ is not normal-ordered (it contains $|\en_\bk|R^\dagger_{\bk\sigma}R_{\bk\sigma}$,
Eq.~(\ref{S-eq:split})), this representation is unambiguous only up to equal-time contractions. These
arise solely from the instantaneous part of the $\zeta$ propagator, Eq.~(\ref{S-eq:G0zz}) below, and
are fixed by normal ordering. The action becomes
$S=S_0+S_{\rm int}$ with
\begin{eqnarray}
\label{S-eq:fullAction0}
S_0&=&\sum_{\bk\sigma}\int d\tau\Big[\bar b_{\bk\sigma}\partial_\tau
b_{\bk\sigma}-\frac{\bar\zeta_{\bk\sigma}\zeta_{\bk\sigma}}{|\en_\bk|}+\bar\zeta_{\bk\sigma}b_{\bk\sigma}+\bar
b_{\bk\sigma}\zeta_{\bk\sigma}\Big],\\
S_{\rm int}&=&\sum_{j\sigma\rho}\int d\tau\,\big(\bar\zeta_{j\sigma\rho}\bar\tau_{j\sigma\rho}+\tau_{j\sigma\rho}\zeta_{j\sigma\rho}\big),
\label{S-eq:fullAction1}
\end{eqnarray}
where $\zeta_{j\sigma\rho}=N^{-1/2}\sum_{\bk:\,\rho\en_\bk>0}F(\en_\bk)\,e^{i\rho\bk\cdot\br_j}\,\zeta_{\bk\sigma}$
is the local field of the auxiliary fermion $\zeta_{\bk\sigma}$ (the imaginary time $\tau$ should not be confused with the composites $\tau_{j\sigma\rho}$, which always carry indices).
It has the same envelope $F(\en_\bk)$ as $\psi_{j\sigma\rho}$,
since $a_{\bk\sigma}$ contains $\tau^\dagger_{\bk\sigma\rho}$ with the factor $F(\en_\bk)$.
We have therefore put the non-linear piece of the coupled cluster into $S_{\rm int}$, a local quartic interaction that couples one auxiliary fermion to three envelope fermions.
From $S_0$, we read the inverse bare propagator of $(b_{\bk\sigma},\zeta_{\bk\sigma})$:
\begin{equation}
\hat G^{(0)}(\bk,i\omega)=
\begin{pmatrix}
i\omega&-1\\-1&1/|\en_\bk|
\end{pmatrix}^{-1}=
\frac{1}{i\omega-|\en_\bk|}
\begin{pmatrix}1&|\en_\bk|\\|\en_\bk|&i\omega|\en_\bk|
\end{pmatrix},
\end{equation}
so that the bare propagator of the physical fermion is $G^{(0)}_{bb}(\bk,i\omega)=1/(i\omega-|\en_\bk|)$, as expected, while
\begin{equation}
G^{(0)}_{\zeta\zeta}(\bk,i\omega)=|\en_\bk|+\frac{\en_\bk^2}{i\omega-|\en_\bk|}
\label{S-eq:G0zz}
\end{equation}
contains the instantaneous term $|\en_\bk|$.
The interaction is local in the spinor field
$\chi_{j\sigma\rho}=(\psi_{j\sigma\rho},\zeta_{j\sigma\rho})$, so that at $d=\infty$,
the self-energy is exactly a local $2\times2$ matrix $\hat\Sigma(i\omega)$ in the $(\psi,\zeta)$ basis,
and is independent of $(\sigma,\rho)$ by spin and particle-hole symmetry. Since both
$\psi_{j\sigma\rho}$ and $\zeta_{j\sigma\rho}$ include the same envelope $F(\en_\bk)$, we get the
exact Dyson equation on the lattice for the full propagator:
\begin{equation}
\hat G(\bk,i\omega)^{-1} = \hat G^{(0)}(\bk,i\omega)^{-1}-F(\en_\bk)^2\,\hat \Sigma(i\omega)
=\begin{pmatrix}i\omega-F(\en_\bk)^2\Sigma_{\psi\psi}&-1-F(\en_\bk)^2\Sigma_{\psi\zeta}\\
-1-F(\en_\bk)^2\Sigma_{\zeta\psi}&1/|\en_\bk|-F(\en_\bk)^2\Sigma_{\zeta\zeta}\end{pmatrix}.
\label{S-eq:Dyson2}
\end{equation}
This illustrates a key aspect of working with the parent Hamiltonian: the dynamical lattice self-energy
receives directly a momentum dependence via the envelope factor $F(\en_\bk)^2$, in contrast to the
strict locality found in the single-site DMFT approach.

\paragraph{Zero temperature dynamical solution.} 
The theory is thus expressed in terms of a quadratic action~(\ref{S-eq:fullAction0}), plus a
local quartic term in the envelope field and auxiliary fermion~(\ref{S-eq:fullAction1}). 
For large connectivity, we obtain an exact solution in terms of an impurity problem, that can be 
expressed in terms of the local spinor 
$\chi_{\sigma\rho}=(\psi_{\sigma\rho},\zeta_{\sigma\rho})$, and we introduce a spin independent
$2\times2$ dynamical Weiss field $\hat{\mathcal G}(i\omega)$ (not to be confused with the static Weiss field
$\G$ used for the cavity construction of the coupled cluster wave function), so that the total local
action reads:
\begin{equation}
S_{\rm imp}=-\sum_{\sigma\rho}\iint d\tau\,d\tau'\,\bar\chi_{\sigma\rho}(\tau)\,\hat{\mathcal G}^{-1}(\tau-\tau')\,\chi_{\sigma\rho}(\tau')+\sum_{\sigma\rho}\int d\tau\,\big(\bar\zeta_{\sigma\rho}\bar\tau_{\sigma\rho}+\tau_{\sigma\rho}\zeta_{\sigma\rho}\big).
\label{S-eq:Simp}
\end{equation}
Its self-energy $\hat\Sigma=\hat{\mathcal G}^{-1}-\hat G_{\rm imp}^{-1}$ closes the loop through the
lattice Dyson equation~(\ref{S-eq:Dyson2}) and the self-consistency condition
\begin{equation}
\hat G_{\rm loc}(i\omega)=\int_0^\infty d\en\,\rho(\en)\,F(\en)^2\,\hat G(\en,i\omega),\qquad 
\hat G_{\rm loc}^{-1}(i\omega)= \hat{\mathcal G}^{-1}(i\omega) - \hat\Sigma(i\omega).
\label{S-eq:selfconsDMFT}
\end{equation}
Note that the self-energies are not independent, and one can show from equations of
motion that $\Sigma_{\psi\psi}(i\omega)=-i\omega\,\Sigma_{\psi\zeta}(i\omega)$.

For the pseudo-thermal envelope of the main text, the reduced envelope is $f(\en)^2=a^2e^{-|\en|/T^*}$, and the
momentum distribution jump is $Z_{\rm jump}=(1-a^2)/(1+a^2)$. Eq.~(\ref{S-eq:selfcons}) gives $\G^4\simeq\rho(0)\,T^*\ln(1+a^2)\to0$
for $T^*\ll t^*$. The local spectral functions $A_{\psi\psi}$, 
$A_{\psi\zeta}$ and $A_{\zeta\zeta}$ then carry weights of order $\G$, $\G T^*$ and $\G T^{*2}$, spread over energies
of order $T^*$. A self-energy diagram with two more vertices of Eq.~(\ref{S-eq:Simp}) has four more lines and two more time integrals; since each
vertex contains one $\zeta$, the factors of $T^*$ cancel, and the diagram is smaller by a factor of order $\G^4$. The impurity self-energy is therefore the
second-order (sunrise) diagram, up to relative corrections of order $\G^4$, which at $Z_{\rm jump}=0$ is $\simeq0.20\,T^*/t^*$.
This is the dynamical counterpart of the exact static result $G^{\rm loc}_{11}=\G/(1+\G^4)$, Eq.~(\ref{S-eq:identities}), in which the local
interaction contributes at relative order $\G^4$. For the same reason $\hat\Sigma\hat G_{\rm loc}=O(\G^4)$, so that the Weiss field and the local propagator
coincide at this order. An impurity solver at second-order is therefore controlled for $T^*\ll t^*$,
for any $Z_{\rm jump}$, which we now present.

We solve the impurity problem at lowest non-trivial order in the vertex of Eq.~(\ref{S-eq:Simp}), i.e.\ with the second-order (sunrise) diagram evaluated
with the Weiss field, as in the iterated perturbation theory (IPT) of the Hubbard model. In real frequency, we get:
\begin{equation}
{\rm Im}\,\hat\Sigma(\nu)=-\pi\int d\omega_1d\omega_2d\omega_3\,\hat\Xi(\omega_1,\omega_2,\omega_3)\,w_T(\omega_1,\omega_2,\omega_3)\,\delta(\nu+\omega_1+\omega_2+\omega_3),
\label{S-eq:SXY}
\end{equation}
with $w_T(\omega_1,\omega_2,\omega_3)=f_1f_2f_3+(1-f_1)(1-f_2)(1-f_3)$ and $f_i=f(\omega_i)$ the Fermi function.
At $T=0$, $w_T(\omega_1,\omega_2,\omega_3)=\theta(-\omega_1)\theta(-\omega_2)\theta(-\omega_3)+\theta(\omega_1)\theta(\omega_2)\theta(\omega_3)$. 
$\hat\Xi(\omega_1,\omega_2,\omega_3)$ contains products of three Weiss spectral functions, 
$\hat A(\omega)=-{\rm Im}\, \hat{\mathcal G}(\omega+i0)/\pi$:
$\Xi_{\zeta\zeta}=A_{\psi\psi}A_{\psi\psi}A_{\psi\psi}$, $\Xi_{\psi\zeta}=\Xi_{\zeta\psi}=3A_{\psi\zeta}A_{\psi\psi}A_{\psi\psi}$, $\Xi_{\psi\psi}=3A_{\zeta\zeta}A_{\psi\psi}A_{\psi\psi}+6A_{\psi\zeta}A_{\zeta\psi}A_{\psi\psi}$. 
The real parts follow by Kramers--Kronig. 
\begin{figure}[ht]
\centering\includegraphics[width=0.5\textwidth]{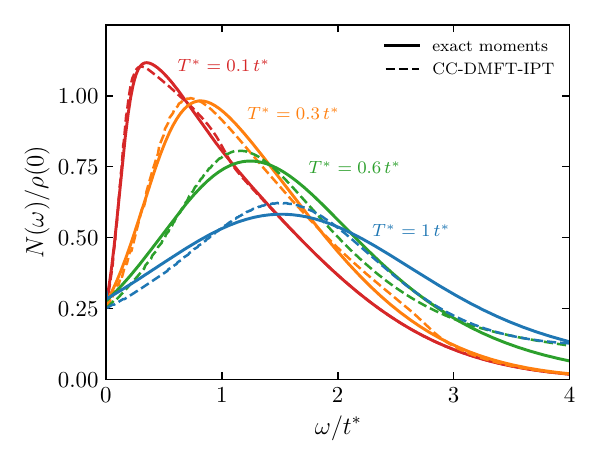}
\caption{Local density of states for the pseudo-thermal envelope: $T=0$ CC-DMFT with an IPT
impurity solver (solid) and exact-moment construction of the main text (dashed), for $T^*/t^*=0.1,0.3,0.6,1$.}
\label{S-fig:dosdmft}
\end{figure}

At particle-hole symmetry, the local density of states is extracted from the spectral function as:
\begin{equation}
N(\omega)=\int_0^\infty d\en\,\rho(\en)\,\big[A_{bb}(\en,\omega)+A_{bb}(\en,-\omega)\big].
\end{equation}
Fig.~\ref{S-fig:dosdmft} compares the $T=0$ DMFT local density of states with that of the main text,
obtained from the exact moments of the two spectral branches, for $T^*/t^*=0.1$, $0.3$, $0.6$ and
$1$, where $\G^4=0.020$, $0.059$, $0.109$ and $0.159$.
In the controlled limit $T^*\ll t^*$, Figure~\ref{S-fig:dosdmft} shows that the estimated low-energy 
coherent dispersion $E_\bk=\en_\bk/(1-n_\bk)$ is accurate to better that $1\%$.
The pinning condition $N(0)=\rho(0)(1+Z_{\rm jump})^2/4$ is found to be exact at $T^*\ll t^*$ from
the DMFT construction. The spectral weight eliminated in the pseudogap is also confirmed to be
redistributed at a high energy scale of the order of $10T^*$, with small difference of a few $\%$
between the moment approach of Sec.~\ref{S-sec:LDOSmoments} and the DMFT solution.
For $T^*\gtrsim t^*$, the second-order IPT solver is no longer controlled.
At finite temperature, we find that the pseudogap fills in by thermal excitations.
Finally, the DMFT solution described here is the symmetric one. For the pseudo-thermal distribution, 
the symmetric state is unstable to ordering for $T^*<T^*_c\simeq0.639\,t^*$, Eq.~(\ref{S-eq:onset}), 
so that the small-$T^*$ results above describe the symmetric solution of the coupled-cluster theory 
in that regime.

\section{Structure factors of single-envelope tractable coupled-cluster states}
\label{S-sec:structurefactors}
\subsection{Main result}
\label{S-sec:mainresults}
We now consider non-perturbatively the particle-hole symmetric single-envelope coupled-cluster doubles state 
$|\Psi\rangle=e^{-T^\dagger}|F\rangle$ on the hypercubic lattice in $d\to\infty$, and compute exactly
its static (equal-time) charge, spin, and pairing structure factors, together with those of the charge and spin currents:
\begin{eqnarray}
\label{S-eq:Scdef}
S_c(\bq)&=&\frac1N\sum_{mn}e^{i\bq\cdot(\bm r_m-\bm r_n)}\langle\delta n_m\,\delta n_n\rangle,\qquad
S_s(\bq)=\frac1N\sum_{mn}e^{i\bq\cdot(\bm r_m-\bm r_n)}\langle s_m\,s_n\rangle,\\
\label{S-eq:Spdef}
S_p(\bq)&=&\frac1N\sum_{mn}e^{i\bq\cdot(\bm r_m-\bm r_n)}\,\langle \Delta^{p\dagger}_m\,\Delta^{p}_n\rangle,\\
\label{S-eq:Sjdef}
S_{jc}(\bq)&=&\frac1N\sum_{mn}e^{i\bq\cdot(\bm r_m-\bm r_n)}\,\langle j^{c}_m\,j^{c}_n\rangle,\qquad
S_{js}(\bq)=\frac1N\sum_{mn}e^{i\bq\cdot(\bm r_m-\bm r_n)}\,\langle j^{s}_m\,j^{s}_n\rangle,
\end{eqnarray}
with the local charge $\delta n_m=c^\dagger_{m\uparrow}c_{m\uparrow}+c^\dagger_{m\downarrow}c_{m\downarrow}-1$, 
local spin $s_m=c^\dagger_{m\uparrow}c_{m\uparrow}-c^\dagger_{m\downarrow}c_{m\downarrow}$, 
local pairing field $\Delta^{p}_m=c_{m\downarrow}\,c^{p}_{m\uparrow}$, and local charge/spin currents:
\begin{equation}
j^{c}_m=\frac{i}{2}\sum_\sigma\big(c^{p\dagger}_{m\sigma}c_{m\sigma}-c^\dagger_{m\sigma}c^{p}_{m\sigma}\big),\qquad
j^{s}_m=\frac{i}{2}\sum_\sigma\sigma\big(c^{p\dagger}_{m\sigma}c_{m\sigma}-c^\dagger_{m\sigma}c^{p}_{m\sigma}\big).
\label{S-eq:jdef}
\end{equation}
For the pairing field and the charge/spin currents, we allowed the possibility of an arbitrary energy-dependent form
factor $p(\en_\bk)$ (gap function, in the case of pairing), inserted into the fermionic operator
$c^{p}_{m\sigma}=\frac{1}{\sqrt N}\sum_{\bk}p(\en_{\bk})\,e^{i\bk\cdot\bm r_m}\,c_{\bk\sigma}$,
so that $\Delta^p_{\bq}=\sum_{\bk}p(\en_{\bk})\,c_{\bq-\bk\downarrow}c_{\bk\uparrow}$.
Since $p(\en_{\bk})$ depends on $\bk$ only through $\en_{\bk}$, it is invariant under all lattice symmetries, 
and thus all these pairing fields are fully symmetric.
A constant gap function, $p(\en_\bk)=1$, describes conventional on-site s-wave pairing, while an odd gap function, 
$p(-\en_\bk)=-p(\en_\bk)$, changes the sign of the pairing amplitude between the empty and the occupied sides of the Fermi surface, 
as in (extended) s$_\pm$-wave states. 
For the charge and spin currents, we take an odd form factor $p(\en_\bk)$. We have
$j^{c}_{\bq}=\frac{i}{2}\sum_{\bk\sigma}\big[p(\en_\bk)-p(\en_{\bk+\bq})\big]c^\dagger_{\bk\sigma}c_{\bk+\bq\sigma}$, 
and $j^s_\bq$ likewise with the factor $\sigma$.
These Hermitian fields are odd under time reversal: $j^{c}$ is a charge (orbital) current and $j^{s}$ is a spin current. 
Since the envelope $F(\en_\bk)$ of the coupled-cluster state is real, $|\Psi\rangle$ is invariant under time reversal,
and the average currents vanish.
All these fields are labelled by their channel, charge ($\mathcal C$), spin ($\mathcal S$) or pairing ($\mathcal P$), 
and by the parity $P=p(\en_\bk)/p(-\en_\bk)$ of their form factor under $\en_\bk\to-\en_\bk$, 
with $P=+1$ for the densities and the even gap functions, and $P=-1$ for the currents and the odd gap
functions (Table~\ref{S-tab:se-channels}).
\begin{table}[h]
\centering\small
\begin{tabular}{lll}
\hline
channel & $P=+1$ & $P=-1$\\
\hline
charge ($\mathcal C$) & CDW & charge current\\
spin ($\mathcal S$) & N\'eel & spin current\\
pairing ($\mathcal P$) & s-wave & s$_\pm$-wave\\
\hline
\end{tabular}
\caption{The fields of the single-envelope state, classified by their channel and by the parity
$P=p(\en_\bk)/p(-\en_\bk)$ of their form factor under $\en_\bk\to-\en_\bk$.
By the symmetries of the vertices~(\ref{S-eq:Gammacs}), CDW, spin current and s-wave pairing share one vertex, and N\'eel order, charge current and
s$_\pm$ pairing another: these are the two SU(4) multiplets.}
\label{S-tab:se-channels}
\end{table}

The dispersion is $\en_{\bk}=-(2t^*/\sqrt d)\sum_a\cos k_a$, 
with free density of states $\rho(\en)=e^{-\en^2/4t^{*2}}/(2\sqrt\pi\,t^*)$. 
The coupled cluster state is parametrized only through the envelope function $F(\en_\bk)$, Eq.~(\ref{S-eq:start}), 
or equivalently by its momentum distribution $n(\en_\bk)$, 
which obeys $n(-\en_\bk)=1-n(\en_\bk)$ by particle-hole symmetry. 
A crucial quantity in the $d=\infty$ coupled cluster theory is
the scalar Weiss field $\G$ of the cavity construction, which is fixed by the self-consistency condition
\begin{equation}
\int_0^\infty d\en\,\rho(\en)\,n(\en)=\frac{\G^4}{1+\G^4},
\label{S-eq:selfcons}
\end{equation}
whose left-hand side is the density of excited particles per spin. This quantity is smaller than 1/2
at half-filling, hence $\G<1$.

Our main result in the large~$d$ limit is that all the structure factors are
explicit functionals of the momentum distribution alone:
\begin{eqnarray}
\label{S-eq:Scfinal}
S_{c}(\bq)&=&S^0(\bq)\;
+\;\frac{4\Gamma_{\mathcal N}K^{++}(\bq)^2}{\G^6+\Gamma_{\mathcal N}A^{++}(\bq)}\;+\;\frac{4\Gamma_{\mathcal C}K^{+-}(\bq)^2}{\G^6-\Gamma_{\mathcal C}A^{+-}(\bq)},\\
\label{S-eq:Ssfinal}
S_{s}(\bq)&=&S^0(\bq)\;
+\;\frac{4\Gamma_{\mathcal N}K^{++}(\bq)^2}{\G^6+\Gamma_{\mathcal N}A^{++}(\bq)}\;+\;\frac{4\Gamma_{\mathcal S}K^{+-}(\bq)^2}{\G^6-\Gamma_{\mathcal S}A^{+-}(\bq)},\\
\label{S-eq:Spfinal}
S_p(\bq)&=&S^0_p(\bq)\;
+\;\frac{2\Gamma_{\mathcal N} K_p^{+-}(\bq)^2}{\G^6+\Gamma_{\mathcal N}A^{+-}(\bq)}\;+\;\frac{2\Gamma_{\mathcal P}K_p^{++}(\bq)^2}{\G^6-\Gamma_{\mathcal P}A^{++}(\bq)},
\end{eqnarray}
with the charge, spin and pairing vertices (Secs.~\ref{S-sec:local} and \ref{S-sec:ladders})
\begin{equation}
\Gamma_{\mathcal C}=\Gamma_{\mathcal P}=-\frac{(1+\G^4)(P+\G^6)}{1-\G^4},\qquad \Gamma_{\mathcal S}=\frac{(1+\G^4)(P-\G^6)}{1-\G^4},
\label{S-eq:Gammacs}
\end{equation}
where $P$ is the parity of the form factor (Table~\ref{S-tab:se-channels}). 
The next term after $S^0(\bq)$ in Eqs.~(\ref{S-eq:Scfinal})--(\ref{S-eq:Spfinal}) involves the
number vertex $\Gamma_{\mathcal N}$. It does not define a channel of its own: for either value of
the parity $P$, it is fixed by $\Gamma_{\mathcal C}$ and $\Gamma_{\mathcal S}$ through
\begin{equation}
\Gamma_{\mathcal N}=-\G^2(1+\G^4),\qquad
\frac{2}{1+g\,\Gamma_{\mathcal N}}=\frac{1}{1-g\,\Gamma_{\mathcal C}}+\frac{1}{1-g\,\Gamma_{\mathcal S}},\qquad g=\frac{\G^2}{(1+\G^4)^2},
\label{S-eq:GammaN}
\end{equation}
which expresses the local sum rule $S_c+S_s=1$ (see Sec.~\ref{S-sec:ladders}). The charge and spin currents are given by
Eqs.~(\ref{S-eq:Scfinal}) and (\ref{S-eq:Ssfinal}) at $P=-1$, with $K^{+-}$ replaced by $K_p^{+-}$, $S^0$ by $S^0_j$, and without the number term
(see below).
The last term of each structure factor, the only one that can become critical (see below), involves the vertex of its channel,
$\Gamma_{\mathcal C}$, $\Gamma_{\mathcal S}$ or $\Gamma_{\mathcal P}$. The identity $\Gamma_{\mathcal P}=\Gamma_{\mathcal C}$ expresses the pseudospin symmetry
between charge and pairing, as for two envelopes (Sec.~\ref{S-sec:twoenv}), while the fact that $\Gamma_{\mathcal S}$ follows from $\Gamma_{\mathcal C}$ by
changing $P$ into $-P$ is specific to the SU(4)$\simeq$SO(6) symmetry of Sec.~\ref{S-sec:channels}, and is lost with two envelopes.

In Eqs.~(\ref{S-eq:Scfinal})--(\ref{S-eq:Spfinal}), we have the integrals, labelled by the particle/hole
indices $\rho,\rho'=\pm$:
\begin{eqnarray}
A^{\rho\rho'}(\bq)&=&\iint d\en\,d\en'\,\varrho_{\bq}(\en,\en')\,\theta(\rho\en)\,\theta(\rho'\en')\,n(\rho\en)\,n(\rho'\en'),\nonumber\\
K^{\rho\rho'}(\bq)&=&\iint d\en\,d\en'\,\varrho_{\bq}(\en,\en')\,\theta(\rho\en)\,\theta(\rho'\en')\,\mu(\en)\,\mu(\en'),\nonumber\\
K_p^{\rho\rho'}(\bq)&=&\iint d\en\,d\en'\,\varrho_{\bq}(\en,\en')\,\theta(\rho\en)\,\theta(\rho'\en')\,\mu(\en)\,p(\en')\,\mu(\en'),
\label{S-eq:ingredients}
\end{eqnarray}
where we defined the pairing distribution
$\mu(\en_\bk)=\sqrt{n(\en_\bk)\,[1-n(\en_\bk)]}$
and introduced the joint free density of states for two energies:
\begin{equation}
\varrho_{\bq}(\en,\en')=\frac1N\sum_{\bk}\delta(\en-\en_{\bk})\,\delta(\en'-\en_{\bk+\bq}).
\label{S-eq:joint}
\end{equation}
As a consequence of particle-hole symmetry,
$\varrho_{\bq}(-\en,-\en')=\varrho_{\bq}(\en,\en')$, they obey
$A^{\bar\rho\bar\rho'}(\bq)=A^{\rho\rho'}(\bq)$, $K^{\bar\rho\bar\rho'}(\bq)=K^{\rho\rho'}(\bq)$ and $K_p^{\bar\rho\bar\rho'}(\bq)=P\,K_p^{\rho\rho'}(\bq)$,
with $\bar\rho\equiv-\rho$, so that only the integrals with $\rho=+$ appear in Eqs.~(\ref{S-eq:Scfinal})--(\ref{S-eq:Spfinal}). The currents carry the
form factor on both legs, through $[p(\en)-p(\en')]/2$; exchanging $\en$ and $\en'$ in the term with $p(\en)$, which leaves $\varrho_\bq(\en,\en')$
invariant, their mixed integrals are $\frac12\big(K_p^{\rho'\rho}-K_p^{\rho\rho'}\big)$. These vanish for $\rho=\rho'$, so that the number term is absent,
and equal $-K_p^{+-}$ for $\rho\rho'=+-$, the sign being irrelevant in the structure factors.
The terms $S^0(\bq)$, $S^0_p(\bq)$ and $S^0_j(\bq)$ are the disconnected parts of the structure factors, computed
at the end of Sec.~\ref{S-sec:free} for the densities and pairing (likewise for the currents, with the factor $[p(\en)-p(\en')]/2$
of $j^{c,s}_\bq$ at both ends of the bubble), and read:
\begin{align}
S^0(\bq)&=2\iint d\en\,d\en'\,\varrho_{\bq}(\en,\en')\,n(\en')\,[1-n(\en)],\qquad
S^0_p(\bq)=\iint d\en\,d\en'\,\varrho_{\bq}(\en,\en')p(\en)^2\,n(\en')\,n(\en),\nonumber\\
S^0_j(\bq)&=2\iint d\en\,d\en'\,\varrho_{\bq}(\en,\en')\Big[\frac{p(\en)-p(\en')}{2}\Big]^2n(\en')\,[1-n(\en)].
\label{S-eq:Sdisc}
\end{align}

We deduce from this that the dominant instabilities are N\'eel order, charge current and s$_\pm$ pairing,
because only the terms $1/[\G^6 - \Gamma A(\bq)]$ with the positive vertex $\Gamma=(1+\G^4)(1-\G^6)/(1-\G^4)$ can be divergent. This can be
proven from $\Gamma_{\mathcal N}<0$, from $\Gamma_{\mathcal C}=\Gamma_{\mathcal P}<0<\Gamma_{\mathcal S}$ for $P=+1$ and
$\Gamma_{\mathcal S}<0<\Gamma_{\mathcal C}=\Gamma_{\mathcal P}$ for $P=-1$, due to $\G<1$,
and from the positivity of all $A(\bq)$ terms. While the terms $1/[\G^6 + \Gamma_{\mathcal N} A(\bq)]$ 
could potentially be singular due to $\Gamma_{\mathcal N}<0$, their denominators are always strictly positive. Indeed, 
using Eq.~(\ref{S-eq:selfcons}) and $\int d\en'\,\varrho_{\bq}(\en,\en')=\rho(\en)$, we can rewrite
the denominator as:
\begin{equation}
\G^6+\Gamma_{\mathcal N}A^{++}(\bq)=\G^2(1+\G^4)\iint d\en\,d\en'\,\varrho_{\bq}(\en,\en')\,\theta(\en)\,n(\en)\,\big[1-\theta(\en')\,n(\en')\big]>0,
\end{equation}
and similarly for $A^{+-}(\bq)$, with $\theta(\en')\,n(\en')$ replaced by $\theta(-\en')\,n(-\en')$.
At the antiferromagnetic wavevector $\bpi=(\pi,\ldots,\pi)$, Eq.~(\ref{S-eq:Ssfinal}) shows that
the spin channel becomes critical when the following eigenvalue reaches unity:
\begin{equation}
\lambda_{AF}=\frac{\Gamma_{\mathcal S}}{\G^6}\int_0^\infty d\en\,\rho(\en)\,n(\en)^2 \to 1,
\label{S-eq:lambdaAF}
\end{equation}
with $\Gamma_{\mathcal S}$ at $P=+1$, which can be obtained from~(\ref{S-eq:Ssfinal}), and the fact that 
$\varrho_{\bpi}(\en,\en') = \rho(\en)\delta(\en+\en')$ due to $\en_{\bk+\bpi} = - \en_{\bk}$.
In the pairing sector, the last term of Eq.~(\ref{S-eq:Spfinal}) diverges at $\bq=\bm 0$, for any odd
gap function $p(\en_\bk)$, when
$\Gamma_{\mathcal P}A^{++}(\bm0)/\G^6\to1$. Since $\Gamma_{\mathcal P}$ at $P=-1$ equals $\Gamma_{\mathcal S}$ at $P=+1$, and
$A^{++}(\bm0)=\int_0^\infty d\en\,\rho(\en)\,n(\en)^2=A^{+-}(\bpi)$, this is the same condition as
Eq.~(\ref{S-eq:lambdaAF}): the N\'eel and odd-pairing instabilities occur simultaneously at
particle-hole symmetry. So does the charge current: for $p={\rm sgn}$ at $\bq=\bpi$, one has
$K_p^{+-}(\bpi)=-K^{+-}(\bpi)$ and $S^0_j(\bpi)=S^0(\bpi)$, while $\Gamma_{\mathcal C}$ at $P=-1$
equals $\Gamma_{\mathcal S}$ at $P=+1$, so that $S_{jc}(\bpi)=S_s(\bpi)$
exactly, with $j^c_{\bpi}=i\sum_{\bk\sigma}{\rm sgn}(\en_\bk)\,c^\dagger_{\bk\sigma}c_{\bk+\bpi\sigma}$. 
These three instabilities are the components of the six-component vector of the SU(4)$\simeq$SO(6) symmetry discussed in
Sec.~\ref{S-sec:channels}. The spin current shares the vertex of the CDW and s-wave pairing, and, like
them, is never critical for the considered coupled cluster. They become however the only
instabilities if the global sign in front of the cluster operator is reversed, as discussed in the
main text. We can already envision that a generalization of the coupled cluster is necessary to
break this intrinsic SO(6) symmetry down to the physical symmetry SU(2)$\times$U(1) of Hubbard-like
models, and this will require adding new envelopes, which will be done in Sec.~\ref{S-sec:twoenv}.
In the following subsections, we will provide the derivation of the structure factors expressions 
Eqs.~(\ref{S-eq:Scfinal})--(\ref{S-eq:Spfinal}) for the single envelope state, inspired by an analogy to DMFT. 

\subsection{Free and disconnected structure factors}\label{S-sec:free}
We first evaluate the charge/spin/pairing structure factors in a free (non-interacting) state obeying 
Wick's theorem with a spin-independent zero-temperature Fermi distribution, $\theta(-\en_{\bk})$.
For a local fermion bilinear $O_m$, we define $O_{\bq}=\sum_m e^{-i\bq\cdot\bm r_m}O_m$, so
that the free structure factor reads in Fourier space:
\begin{equation}
S^{\rm free}_O(\bq)=\frac1N\sum_{mn}e^{i\bq\cdot(\bm r_m-\bm r_n)}\langle O_m^\dagger O_n\rangle_\low=
\frac1N\langle O_{\bq}^\dagger O_{\bq}\rangle_\low.
\end{equation}
With the local fermions $c_{m\sigma}=N^{-1/2}\sum_{\bk}e^{i\bk\cdot\bm r_m}c_{\bk\sigma}$, we get
the charge and spin density operators for $\bq\neq0$:
\begin{equation}
\delta n_{\bq}=\sum_{\bk\sigma}c^\dagger_{\bk\sigma}c_{\bk+\bq\,\sigma},\qquad
s_{\bq}=\sum_{\bk\sigma}\sigma\,c^\dagger_{\bk\sigma}c_{\bk+\bq\,\sigma},
\end{equation}
and, for the pairing field $\Delta^p_m=c_{m\downarrow}\,c^p_{m\uparrow}$,
\begin{equation}
\Delta^p_{\bq}=\sum_{\bk}p(\en_{\bk})\,c_{\bq-\bk\,\downarrow}\,c_{\bk\uparrow}.
\end{equation}
For $\bq\neq0$, the only non-zero contraction of 
$\langle c^\dagger_{\bk+\bq\sigma}c_{\bk\sigma}\,c^\dagger_{\bk'\sigma'}c_{\bk'+\bq\sigma'}\rangle_\low$
is given by Wick's theorem: $\langle c^\dagger_{\bk+\bq\sigma}c_{\bk'+\bq\sigma'}\rangle_\low
\langle c_{\bk\sigma}c^\dagger_{\bk'\sigma'}\rangle_\low
=\delta_{\bk\bk'}\delta_{\sigma\sigma'}\,\theta(-\en_{\bk+\bq})[1-\theta(-\en_{\bk})]$.
Since $\sigma^2=1$, the free charge and spin structure factors coincide:
\begin{equation}
S^{\rm free}_c(\bq)=S^{\rm free}_s(\bq)=\frac2N\sum_{\bk} \theta(-\en_{\bk+\bq})[1-\theta(-\en_{\bk})]
=2\iint d\en\,d\en'\,\varrho_{\bq}(\en,\en')\,\theta(-\en')\,[1-\theta(-\en)] .
\label{S-eq:free_cs}
\end{equation}
For pairing, 
$\langle c^\dagger_{\bk\uparrow}c^\dagger_{\bq-\bk\downarrow}c_{\bq-\bk'\downarrow}c_{\bk'\uparrow}\rangle_\low
=\delta_{\bk\bk'}\,\theta(-\en_{\bk})\,\theta(-\en_{\bq-\bk})$, and substituting $\bk\to-\bk$ with $\en_{-\bk}=\en_{\bk}$,
the free pairing structure factor is:
\begin{equation}
S^{\rm free}_p(\bq)=\frac1N\sum_{\bk}p(\en_{\bk})^2\,\theta(-\en_{\bk})\,\theta(-\en_{\bq-\bk})
=\iint d\en\,d\en'\,\varrho_{\bq}(\en,\en')\,p(\en)^2\,\theta(-\en)\,\theta(-\en') .
\label{S-eq:free_p}
\end{equation}

We now simplify the free structure factors in the large $d$ limit. Let us start with the joint
two-particle density of states~(\ref{S-eq:joint}), that we rewrite:
\[
\varrho_{\bq}(\en,\en')=\iint\frac{d\tau\,d\tau'}{(2\pi)^2}\,e^{i\tau\en+i\tau'\en'}\,
\frac1N\sum_{\bk}e^{-i\tau\en_{\bk}-i\tau'\en_{\bk+\bq}},
\]
then we use the usual Bessel trick to express each component $a=1\ldots d$ of the $\bk$-sum:
\[
\int_0^{2\pi}\frac{dk}{2\pi}\,e^{\,i\frac{2t^*}{\sqrt d}R_a\cos(k+\theta_a)}=J_0\!\Big(\frac{2t^*}{\sqrt d}R_a\Big)
=\exp\left(-\frac{t^{*2}}{d}R_a^2\right)+O(d^{-2}),
\]
with $\tau+\tau'e^{iq_a}=R_a\,e^{i\theta_a}$, so that $R_a^2=\tau^2+\tau'^2+2\tau\tau'\cos q_a$,
which gives:
\[
\frac1N\sum_{\bk}e^{-i\tau\en_{\bk}-i\tau'\en_{\bk+\bq}}
\;\to\;\exp\Big[-\frac{t^{*2}}{d}\sum_a R_a^2\Big]
=\exp\big[-t^{*2}\big(\tau^2+\tau'^2+2r_{\bq}\,\tau\tau'\big)\big],
\qquad r_{\bq}=\frac1d\sum_a\cos q_a .
\]
Fourier transforming back, we finally get at $d=\infty$ a Gaussian form for the two-particle free density
of states:
\begin{equation}
\varrho_{\bq}(\en,\en')=\frac{1}{4\pi t^{*2}\sqrt{1-r_{\bq}^2}}
\exp\!\Big[-\frac{\en^2+\en'^2-2r_{\bq}\en\en'}{4t^{*2}(1-r_{\bq}^2)}\Big].
\label{S-eq:finalphi}
\end{equation}
With the free Fermi distribution, Eqs.~(\ref{S-eq:free_cs}) and (\ref{S-eq:free_p}) become:
\begin{equation}
S^{\rm free}_c(\bq)=S^{\rm free}_s(\bq)=\frac{\arccos r_{\bq}}{\pi},\qquad S^{\rm free}_{p=1}(\bq)=\frac14+\frac{\arcsin r_{\bq}}{2\pi}.
\end{equation}
Three important cases appear: i) for $\bq\to\bm0$, $r_\bq=1$, hence $S^{\rm free}_{c,s}=0$ and $S^{\rm free}_{p=1}=\tfrac12$;
ii) for $\bq\to\bm\pi$, $r_\bq=-1$, hence $S^{\rm free}_{c,s}=1$ and $S^{\rm free}_{p=1}=0$; iii) for a generic
$\bq$, $r_\bq=0$, hence $S^{\rm free}_{c,s}=\tfrac12$ and $S^{\rm free}_{p=1}=\tfrac14$.

\paragraph{Disconnected structure factors (bubbles) of the coupled-cluster state.}
For the coupled-cluster state, Eqs.~(\ref{S-eq:free_cs}) and (\ref{S-eq:free_p}) evaluated with its non-trivial 
momentum distribution $n(\en_\bk)$, instead of the free distribution $\theta(-\en_\bk)$, are the disconnected parts written 
as $S^0(\bq)$ and $S_p^0(\bq)$ in Eqs.~(\ref{S-eq:Scfinal})--(\ref{S-eq:Spfinal}), and given indeed by the expressions of Eq.~(\ref{S-eq:Sdisc}).
This intuitive result corresponds to the vertex-free term of the ladder series of Sec.~\ref{S-sec:ladders}.
The missing contributions to the full structure factors $S(\bq)$, namely the corrections appearing 
after $S^0(\bq)$ in Eqs.~(\ref{S-eq:Scfinal})--(\ref{S-eq:Spfinal}), necessarily come from vertex corrections. 
At $\bq\to\bm0$, Eq.~(\ref{S-eq:joint}) gives $\varrho_{\bm0}(\en,\en') =
\rho(\en)\delta(\en-\en')$, thus $S^0(\bm0)=2\int d\en\,\rho(\en)\,n(\en)[1-n(\en)]$ is non-zero 
for a smeared $n(\en_\bk)$. Clearly, the exact value $S_c(\bm0)=0$, required by particle-number conservation,
must be restored by the vertex corrections, which we now discuss.

\subsection{Vertex corrections from the DMFT analogy}
\label{S-sec:strategy}
Section~\ref{S-sec:free} constructed the disconnected parts $S^0(\bq)$ and $S_p^0(\bq)$ of the
structure factors by treating the coupled-cluster state as if Wick's theorem held with its
non-trivial momentum distribution $n(\en_\bk)$. The state is not a Slater determinant, however, since the cluster 
operator $T^\dagger$ is built from correlated quartets, and these correlations add vertex corrections,
which correspond to the remaining terms of Eqs.~(\ref{S-eq:Scfinal})--(\ref{S-eq:Spfinal}). We compute these vertex corrections 
by borrowing a standard result of dynamical mean-field theory (DMFT), which we state now without proof.
In DMFT, the lattice two-particle correlation function $\chi_{\bq}$ is a matrix 
$\chi_\bq=\chi_{\omega\omega'} = \chi(i\omega,i\omega';i\nu,\bq)$ with respect to two fermionic Matsubara frequencies $(i\omega,i\omega')$, 
and one spectator ``external'' bosonic Matsubara frequency $i\nu$. This quantity is in fact the
full susceptibility summed over the fermionic momenta $\bk$ and $\bk'$, namely
$\chi(i\omega,i\omega';i\nu,\bq) = \sum_{\bk\bk'}\chi(i\omega,\bk;i\omega',\bk';i\nu,\bq)$.
In this matrix form, $\chi_\bq$ obeys the exact Bethe--Salpeter equation in large $d$:
\begin{equation}
\chi_{\bq}=\chi^0_{\bq}+\chi^0_{\bq}\,\Gamma\,\chi_{\bq},
\label{S-eq:BSdmft}
\end{equation}
where $\chi^0_{\bq}$ is the disconnected bubble made by convoluting two dressed lattice propagators $G(\bk,i\omega)$, which contain 
the local self-energy and no vertex, and is diagonal in $(\omega,\omega')$.
$\Gamma$ is the irreducible vertex in the relevant channel, with the same matrix structure as $\chi_\bq$.
In $d\to\infty$, this irreducible vertex is purely local~\cite{Zlatic1990,Georges1996,Jarrell1992},
hence it does not depend on the momentum $\bq$.
It is therefore the same as that of the impurity problem, which obeys the same Bethe--Salpeter
equation with local quantities, $\chi_{\rm loc}=\chi^0_{\rm loc}+\chi^0_{\rm loc}\Gamma\chi_{\rm loc}$, 
which also have a matrix structure w.r.t. two frequency indices (and one spectator external frequency).
Eliminating $\Gamma$, we get the irreducible vertex and the full lattice susceptibility:
\begin{eqnarray}
\Gamma&=&[\chi^0_{\rm loc}]^{-1}-\chi_{\rm loc}^{-1}\label{S-eq:vertices} \\
\Rightarrow\;\;
\chi_{\bq}^{-1}&=&\chi_{\rm loc}^{-1}+[\chi^0_{\bq}]^{-1}-[\chi^0_{\rm loc}]^{-1},
\label{S-eq:dmft}
\end{eqnarray}
which are understood as matrix operations with respect to the Matsubara frequencies $i\omega$ and $i\omega'$.
All the momentum dependence enters through the disconnected bubble $\chi^0_{\bq}$; vertex
corrections enter only through local quantities.
Equation~(\ref{S-eq:dmft}) is a two-particle analog of the usual one-particle Dyson equation with
local self-energy in DMFT.
The disconnected and full local two-particle correlators are related to the lattice ones by:
\begin{equation}
\chi^0_{\rm loc}=\frac1N\sum_{\bq}\chi^0_{\bq},\qquad
\chi_{\rm loc}=\frac1N\sum_{\bq}\chi_{\bq}.
\label{S-eq:chiloc}
\end{equation}
The sum rule $\chi_{\rm loc}=N^{-1}\sum_\bq\chi_\bq$ is not imposed in DMFT, whose self-consistency is only at the one-particle level. It holds
exactly at $d=\infty$, because the bubble $\chi^0_\bq$ depends on $\bq$ only through $r_\bq=d^{-1}\sum_a\cos q_a$, and $r_\bq=0$ for a generic wavevector.
Hence $\chi^0_\bq=\chi^0_{\rm loc}$ for generic $\bq$ (with the same local propagator as in the impurity problem), so that Eq.~(\ref{S-eq:dmft}) gives
$\chi_\bq=\chi_{\rm loc}$; the wavevectors with $r_\bq\neq0$ form a set of measure zero, and the sum rule follows. Nevertheless, the full
Bethe--Salpeter equation remains non-trivial for specific wavevectors such as $\bm0$ and $\bm\pi$.

The key point of the coupled cluster construction is that similar diagrammatic results hold for the Grassmann 
representation of the coupled-cluster state, and Eqs.~(\ref{S-eq:vertices})--(\ref{S-eq:dmft}) carry over 
to the static structure factors with the following dictionary:
\begin{itemize}
\item the dressed lattice propagators $G(\bk,i\omega)$, which contain the local dynamical self-energy
$\Sigma(\omega)$, become the equal-time dressed propagators $G_{\alpha\beta}(\en_\bk)$ of the Grassmann theory, which contain 
the exact local self-energy $\Sigma=-\G^3$ (Sec.~\ref{S-sec:lines}) for the single envelope coupled
cluster ``doubles'' ansatz.
Following the methodology proposed in Sec.~V.A of Ref.~\cite{CCLargeD}, the static propagators are matrices in the flavor
indices $(\alpha,\beta)$, because the physical operators and the cluster operator are built from different envelopes 
(spin is conserved and omitted, while the conserved particle/hole index is carried as an index of the real-space propagator,
Sec.~\ref{S-sec:bubbles});
\item the pairs of Matsubara frequencies in the DMFT two-particle correlation functions are replaced by the indices of a
\emph{pair} of fermions on one site, $P^{\rho\rho'}_{m\sigma\alpha}$ (Sec.~\ref{S-sec:lines}), with
matrix particle/hole indices $(\rho,\rho')$, and diagonal spin $\sigma$ and flavor $\alpha$. 
Spin is conserved on all quantities in non-magnetic phases, but flavor is not due to $G_{01}(\en_\bk)\neq0$; 
the pairs are nevertheless flavor-diagonal because the physical operators are built either from the flat envelope with 
flavor $\alpha=0$, or from the cluster operator with flavor $\alpha=1$. 
The exceptions are the pairing field and the currents, whose external pairs mix the flat flavor 
$\alpha=0$ with the form-factor flavor $\alpha=p$. 
There are no frequencies, since all quantities are equal-time;
\item the quantum impurity model of DMFT is replaced by a static local problem, the Grassmann integral over 
the eight cluster variables of a single site, with Weiss field $\G$ and local cluster terms $T_o$, $\bar T_o$ 
(Sec.~\ref{S-sec:local}). $\chi_{\rm loc}$ becomes the local two-particle correlator computed in it;
\item the lattice and local bubbles $\chi^0_{\bq}(i\omega,i\omega';i\nu)$ and
$\chi^0_{\rm loc}(i\omega,i\omega';i\nu)$ become respectively the static $\bq$-dependent bubble $\chi^0_{\bq}$
and the static local bubble $\chi^0_{\rm loc}$, both made of two dressed propagators (Sec.~\ref{S-sec:bubbles}); 
\item one feature has no DMFT counterpart: the coupled cluster ``interaction'' involves only the cluster flavor 
$\alpha=1$, while the physical operators are built from the flat flavor $\alpha=0$ (and also the flavor $\alpha=p$ for pairing). 
The Bethe--Salpeter ladder is therefore attached to the two external operators by \emph{mixed} bubbles 
$\chi^0_{\mathrm{mix},\bq}$, made of two mixed propagators from the external to the cluster flavor, while the two external operators joined directly 
by two flat propagators give the disconnected part, which we take in its exact form from Sec.~\ref{S-sec:free}.
\end{itemize}
The irreducible vertex of the coupled-cluster theory is then given formally by Eq.~(\ref{S-eq:vertices}), 
with matrix inverses taken in the space of pair indices.

\subsection{Propagators and fermion pairs}\label{S-sec:lines}
\paragraph{Envelope fermions.} As in Ref.~\cite{CCLargeD}, the theory is built from envelope fermions $\psi_{m\sigma\alpha\rho}$ on site
$m$, with spin $\sigma$, flavor $\alpha$, and $\rho=+$ for particles above the Fermi level, $\rho=-$ for holes below it. A flavor is
defined by its envelope $F_\alpha(\en_\bk)$:
\begin{itemize}
\item the cluster flavor $\alpha=1$, with envelope $F_1(\en_\bk)=F(\en_\bk)=\G^{-3/2}f(\en_\bk)$, is the only
one entering the cluster operator $T^\dagger$; 
the envelope is actually related to the momentum distribution by $n(\en_\bk)=f(\en_\bk)^2/[1+f(\en_\bk)^2]$ for $\en_\bk>0$, see Eq.~(\ref{S-eq:Fn}) below;
\item the flat flavor $\alpha=0$, with $F_0(\en_\bk)=1$, expresses the lattice fermions, $c_{m\sigma}=\psi_{m\sigma0+}+\psi^\dagger_{m\sigma0-}$;
\item the form-factor flavor $\alpha=p$, for the form factor $F_p(\en_\bk)=p(\en_\bk)$ (the gap function for pairing), expresses $c^p_{m\sigma}=\psi_{m\sigma p+}+\psi^\dagger_{m\sigma p-}$,
which enters the pairing field and the currents.
\end{itemize}
The Grassmann numbers associated with $\psi_{m\sigma\alpha\rho}$ and
$\psi^\dagger_{m\sigma\alpha\rho}$ are noted $\phi_{m\sigma\alpha\rho}$ and
$\bp_{m\sigma\alpha\rho}$.

\paragraph{Propagators.} The dressed propagator of Ref.~\cite{CCLargeD} connects field $\phi$ to
field $\bp$ with the same spin and particle/hole index.
Since the self-energy is local, the dressed propagator depends on momentum $\bk$ only through $\en_{\bk}$, whose sign selects the particle/hole index $\rho$, so that the static lattice propagator reads:
\begin{equation}
G_{\alpha\beta}(\en_\bk)=\frac{F_\alpha(\en_\bk)F_\beta(\en_\bk)}{1-F_1(\en_\bk)^2\Sigma},\qquad \Sigma=-\G^3 .
\label{S-eq:Gab}
\end{equation}
This is the flavor matrix in the integrand of the $2\times2$ local propagator $\hat G_{oo}$ of Sec.~V.A of Ref.~\cite{CCLargeD},
and it follows from a Dyson equation. At a given momentum $\bk$ with $\en_\bk>0$, all envelope fields are built from the same
electron operator $c_{\bk\sigma}$, with amplitudes $F_\alpha(\en_\bk)$, so that the bare (Fermi sea) propagator is the rank-one flavor
matrix $G^{(0)}_{\alpha\beta}(\en_\bk)=F_\alpha(\en_\bk)F_\beta(\en_\bk)$, i.e.\ $\hat G^{(0)}=uu^{\rm T}$ with $u$ the vector of the $F_\alpha(\en_\bk)$. The self-energy is
local and acts only on the cluster flavor $\alpha=1$, the only one entering $T^\dagger$; its value follows from the local problem of
Sec.~\ref{S-sec:local}, whose local propagator $G^{\rm loc}_{11}=\G/(1+\G^4)$, Eq.~(\ref{S-eq:identities}), obeys the local Dyson equation
$G^{\rm loc}_{11}=1/(\G^{-1}-\Sigma)$, hence $\Sigma=\G^{-1}-(1+\G^4)/\G=-\G^3$. The Dyson series $\hat G=\hat G^{(0)}+\hat G^{(0)}\Sigma\,\hat G$ is then geometric,
$\hat G=\sum_{n\geq0}uu^{\rm T}\big(F_1^2\Sigma\big)^n=uu^{\rm T}/(1-F_1^2\Sigma)$, which is Eq.~(\ref{S-eq:Gab}): the denominator involves $F_1(\en_\bk)$
whatever the flavors $\alpha,\beta$ at the two ends.

\paragraph{Envelope and momentum distribution.} For the flat flavor, $F_0=1$, and $G_{00}(\en_\bk)$ is the propagator of the physical
electron, $G_{00}(\en_\bk)=\langle c_{\bk\sigma}c^\dagger_{\bk\sigma}\rangle=1-n(\en_\bk)$ for $\en_\bk>0$. Eq.~(\ref{S-eq:Gab}) then gives
$1-n(\en_\bk)=1/[1+\G^3F(\en_\bk)^2]$, i.e.
\begin{equation}
\frac{n(\en_\bk)}{1-n(\en_\bk)}=\G^3F(\en_\bk)^2\equiv f(\en_\bk)^2,\qquad n(\en_\bk)=\frac{f(\en_\bk)^2}{1+f(\en_\bk)^2}\qquad(\en_\bk>0),
\label{S-eq:Fn}
\end{equation}
which defines the reduced envelope $f(\en_\bk)$; equivalently, $F(\en_\bk)^2=\G^{-3}n(\en_\bk)/[1-n(\en_\bk)]$. The momentum distribution is thus fixed by the envelope and by the Weiss field, the
latter being determined self-consistently below. For $\en_\bk<0$, $\psi_{m\sigma0-}$ is built from $c^\dagger_{\bk\sigma}$, and the same argument
with the even envelope gives $\langle c^\dagger_{\bk\sigma}c_{\bk\sigma}\rangle=1-n(|\en_\bk|)=n(\en_\bk)$, as required by particle-hole symmetry. The propagators
are thus (for an arbitrary sign of $\en_\bk$):
\begin{equation}
G_{00}(\en_\bk)=1-n(|\en_\bk|),\; G_{01}(\en_\bk)=\G^{-3/2}\mu(\en_\bk),\;
G_{p1}(\en_\bk)=p(\en_\bk)\,\G^{-3/2}\mu(\en_\bk),\; G_{11}(\en_\bk)=\G^{-3}n(|\en_\bk|),
\label{S-eq:lines}
\end{equation}
with $\mu(\en_\bk)=\sqrt{n(\en_\bk)\,[1-n(\en_\bk)]}$. While $G_{00}(\en_\bk)$ is the propagator of
the physical electron, $G_{11}(\en_\bk)$ measures the excitation amplitude of the cluster. The local propagator for the cluster field is given by momentum integration:
\begin{equation}
G^{\rm loc}_{11} = \frac1N\sum_\bk \theta(\en_\bk)\,G_{11}(\en_\bk) = \int_0^\infty d\en\,\rho(\en)\,G_{11}(\en)
=\G^{-3}\int_0^\infty d\en\,\rho(\en)\,n(\en).
\end{equation} The local impurity problem gives for the same quantity
$G^{\rm loc}_{11} = 1/(\G^{-1}-\Sigma)=\G/(1+\G^4)$. Equating the two expressions for $G^{\rm loc}_{11}$ 
gives the self-consistency condition~(\ref{S-eq:selfcons}),
which is the analog of the DMFT self-consistency condition.

\paragraph{Fermion pairs.}
We call a pair $P^{\rho\rho'}_{m\sigma\alpha}$ any fermion bilinear on a single site $m$. Inserting
the local fermion $c_{m\sigma}=\psi_{m\sigma0+}+\psi^\dagger_{m\sigma0-}$ in the density gives four
pair operators:
\begin{equation}
n_{m\sigma}=\underbrace{\psi^\dagger_{m\sigma0+}\psi_{m\sigma0+}}_{\to P^{++}_{m\sigma0}}+\underbrace{\psi^\dagger_{m\sigma0+}\psi^\dagger_{m\sigma0-}}_{\to P^{+-}_{m\sigma0}}
+\underbrace{\psi_{m\sigma0-}\psi_{m\sigma0+}}_{\to P^{-+}_{m\sigma0}}+\underbrace{\psi_{m\sigma0-}\psi^\dagger_{m\sigma0-}}_{\to P^{--}_{m\sigma0}} ,
\label{S-eq:phpairs}
\end{equation}
which can be generalized to an arbitrary flavor $\alpha$, and re-expressed
with Grassmann numbers (up to additive constants, which do not contribute to connected correlations) as:
\begin{equation}
P^{++}_{m\sigma\alpha}=\bp_{m\sigma\alpha+}\phi_{m\sigma\alpha+},\quad P^{+-}_{m\sigma\alpha}=\bp_{m\sigma\alpha+}\bp_{m\sigma\alpha-},\quad
P^{-+}_{m\sigma\alpha}=\phi_{m\sigma\alpha-}\phi_{m\sigma\alpha+},\quad P^{--}_{m\sigma\alpha}=\phi_{m\sigma\alpha-}\bp_{m\sigma\alpha-}.
\label{S-eq:Pab}
\end{equation}
For the ``flat'' flavor $\alpha=0$, these give access to the local densities~(\ref{S-eq:phpairs}), 
from which we can construct the physical charge and spin density operators appearing in 
the structure factors~(\ref{S-eq:Scdef}).
By analogy, the flavor $\alpha=1$ describes similar pair operators, now involving the cluster fields 
(those will be needed to resum the ladder series later on).
The upper indices of $P^{\rho\rho'}_{m\sigma\alpha}$, which we call \emph{particle/hole indices}, indicate whether each of the two legs is a
particle ($\rho=+$) or a hole ($\rho=-$).
For the pairing correlations, inserting $c_{m\downarrow}=\psi_{m\downarrow0+}+\psi^\dagger_{m\downarrow0-}$ and
$c^p_{m\uparrow}=\psi_{m\uparrow p+}+\psi^\dagger_{m\uparrow p-}$ in $\Delta^p_m=c_{m\downarrow}c^p_{m\uparrow}$ gives in the same way
\begin{equation}
\Delta^p_m=\underbrace{\psi_{m\downarrow0+}\psi_{m\uparrow p+}}_{\to\tilde P^{++}_{m,0p}}+\underbrace{\psi^\dagger_{m\downarrow0-}\psi^\dagger_{m\uparrow p-}}_{\to\tilde P^{--}_{m,0p}}
+\underbrace{\psi_{m\downarrow0+}\psi^\dagger_{m\uparrow p-}}_{\to\tilde P^{+-}_{m,0p}}+\underbrace{\psi^\dagger_{m\downarrow0-}\psi_{m\uparrow p+}}_{\to\tilde P^{-+}_{m,0p}} ,
\label{S-eq:pppairs}
\end{equation}
where $\tilde P^{\rho\rho'}_{m,\alpha\beta}$ carries flavor $\alpha$ for spin down and $\beta$ for
spin up, with $(\alpha,\beta)=(0,p)$ for the physical pairing field~(\ref{S-eq:pppairs}), 
and $(\alpha,\beta)=(1,1)$ for the pairing within the coupled cluster. Their Grassmann numbers, 
and those of their Hermitian conjugates, are
\begin{align}
\tilde P^{++}_{m,\alpha\beta}&=\phi_{m\downarrow\alpha+}\phi_{m\uparrow\beta+},&\tilde P^{++\dagger}_{m,\alpha\beta}&=\bp_{m\uparrow\beta+}\bp_{m\downarrow\alpha+},\nonumber\\
\tilde P^{--}_{m,\alpha\beta}&=\bp_{m\downarrow\alpha-}\bp_{m\uparrow\beta-},&\tilde P^{--\dagger}_{m,\alpha\beta}&=\phi_{m\uparrow\beta-}\phi_{m\downarrow\alpha-},\nonumber\\
\tilde P^{+-}_{m,\alpha\beta}&=\phi_{m\downarrow\alpha+}\bp_{m\uparrow\beta-},&\tilde P^{+-\dagger}_{m,\alpha\beta}&=\phi_{m\uparrow\beta-}\bp_{m\downarrow\alpha+},\nonumber\\
\tilde P^{-+}_{m,\alpha\beta}&=\bp_{m\downarrow\alpha-}\phi_{m\uparrow\beta+},&\tilde P^{-+\dagger}_{m,\alpha\beta}&=\bp_{m\uparrow\beta+}\phi_{m\downarrow\alpha-}.
\label{S-eq:pppairsG}
\end{align}
The pairs are always written with explicit indices: upper particle/hole indices
$\rho,\rho'=\pm$, and lower indices site/spin/flavors. The Fourier-space disconnected two-particle
correlators, constructed e.g. from contractions of the pairs $P^{\rho\rho'}_{m\sigma\alpha}$ and
$P^{\rho''\rho'''}_{n\sigma'\beta}$, thus carry the following indices
$[\chi_{\bq}^0]^{\rho\rho',\rho''\rho'''}_{\sigma\alpha,\sigma'\beta}$. They are evaluated
in the next section.

\subsection{Lattice bubbles}\label{S-sec:bubbles}
\paragraph{Real space.} By analogy with Feynman diagrammatics, a bubble between a pair of fermions 
on site $m$ and a pair of fermions on site $n$ is the sum of the ways of contracting their Grassmann 
fields with two dressed real-space propagators.
The real-space propagator carries the particle/hole index $\rho$ of the two
Grassmann fields it joins, which is conserved:
between a field of flavor $\alpha$ on site $m$ and a field of flavor $\beta$ on site $n$, with particle/hole index $\rho$,
\begin{equation}
G_{m\alpha\rho,n\beta\rho}\equiv\langle\phi_{m\alpha\rho}\bp_{n\beta\rho}\rangle
=\frac1N\sum_{\bk}e^{i\bk\cdot(\bm r_m-\bm r_n)}\,\theta(\rho\en_{\bk})\,G_{\alpha\beta}(\en_{\bk}).
\label{S-eq:Greal}
\end{equation}
The step function is not an additional projection: it only expresses, in momentum space, that the field $\phi_{m\alpha\rho}$ is built from
the states with $\rho\en_{\bk}>0$ (Sec.~\ref{S-sec:lines}), while $G_{\alpha\beta}(\en_\bk)$ is defined on the whole energy axis. The propagator
is diagonal in spin and independent of it (in absence of magnetic order). 
We denote by $\langle PP'\rangle_0$ the bubble between two pairs $P$ and $P'$, namely the contraction of
the Grassmann fields of $P$ with those of $P'$ by two dressed propagators. Note that the contractions within $P$ 
or within $P'$ (which would give $\langle P\rangle\langle P'\rangle$) are excluded. 
The bubble is thus the part of the full correlator $\langle PP'\rangle-\langle P\rangle\langle P'\rangle$ 
of the coupled-cluster state that contains no vertex, i.e.\ its disconnected part in the diagrammatic sense, 
as for $S^0(\bq)$ in Sec.~\ref{S-sec:free}; the vertex corrections will be the subject of the following sections.

The overall signs of the bubbles follow from the definitions in Eqs.~(\ref{S-eq:Pab}) and (\ref{S-eq:pppairsG})
and careful bookkeeping of the signs of the propagators when contracting together two Grassmann fields
to form the dressed propagators. We get the general result for the real-space bubbles (disconnected
two-particle correlators):
\begin{align}
\langle P^{\rho\rho'}_{m\sigma\alpha}P^{\rho''\rho'''}_{n\sigma'\beta}\rangle_0&
=-\rho\rho'\,\delta_{\sigma\sigma'}\,\delta_{\rho'\rho''}\,\delta_{\rho\rho'''}\;
G_{m\alpha\rho,n\beta\rho}\,G_{m\alpha\rho',n\beta\rho'},\label{S-eq:signrule}\\
\langle\tilde P^{\rho\rho'}_{m,\alpha\beta}\,\tilde P^{\rho''\rho'''\dagger}_{n,\alpha'\beta'}\rangle_0&
=+\rho\rho'\,\delta_{\rho\rho''}\,\delta_{\rho'\rho'''}\;
G_{m\alpha\rho,n\alpha'\rho}\,G_{m\beta\rho',n\beta'\rho'}.\label{S-eq:signrulepp}
\end{align}

\paragraph{Fourier transform.} The $\bq$-dependent static susceptibility is the Fourier transform of the bubbles:
\begin{equation}
[\chi^0_{\bq}]^{\rho\rho',\rho''\rho'''}_{\sigma\alpha,\sigma'\beta}=
\sum_n e^{i\bq\cdot(\bm r_m-\bm r_n)}\,\langle
P^{\rho\rho'}_{m\sigma\alpha}P^{\rho''\rho'''}_{n\sigma'\beta}\rangle_0,
\qquad
[\tilde\chi^0_{\bq}]^{\rho\rho',\rho''\rho'''}_{\alpha\beta,\alpha'\beta'}=
\sum_n e^{i\bq\cdot(\bm r_m-\bm r_n)}\,\langle\tilde P^{\rho\rho'}_{m,\alpha\beta}\tilde
P^{\rho''\rho'''\dagger}_{n,\alpha'\beta'}\rangle_0.
\label{S-eq:chi0q}
\end{equation}
A normal pair $P^{\rho\rho'}_{m\sigma\alpha}$ comes from a density $c^\dagger_{m\sigma}c_{m\sigma}$, 
so that both legs belong to the same field and the pair carries a single flavor $\alpha$ and a spin index $\sigma$.
An anomalous pair $\tilde P^{\rho\rho'}_{m,\alpha\beta}$ comes from a product
$c_{m\downarrow}c^p_{m\uparrow}$ of two different operators, thus carries two flavors $\alpha,\beta$
and no spin index.
The underscript $0$ in $\langle\ldots\rangle_0$ indicates the absence of vertex corrections, the propagators being dressed 
by the self-energy (they are not free). 
Inserting the Fourier transform Eq.~(\ref{S-eq:Greal}) into Eqs.~(\ref{S-eq:signrule}) and (\ref{S-eq:signrulepp}), the sum over $n$ turns
each product of two propagators into an average over the joint density $\varrho_{\bq}(\en,\en')$ of
Sec.~\ref{S-sec:free}, since $\en_{-\bk-\bq}=\en_{\bk+\bq}$. We thus obtain:
\begin{align}
[\chi^0_{\bq}]^{\rho\rho',\rho''\rho'''}_{\sigma\alpha,\sigma'\beta}&=-\rho\rho'\delta_{\sigma\sigma'} 
\delta_{\rho'\rho''}\,\delta_{\rho\rho'''}
\iint d\en\,d\en'\,\varrho_{\bq}(\en,\en')\,\theta(\rho\en)\,\theta(\rho'\en')\,
G_{\alpha\beta}(\en)\,G_{\alpha\beta}(\en')&&\text{(normal)},\nonumber\\
[\tilde\chi^0_{\bq}]^{\rho\rho',\rho''\rho'''}_{\alpha\beta,\alpha'\beta'}&=+\rho\rho' \delta_{\rho\rho''}\,\delta_{\rho'\rho'''}
\iint d\en\,d\en'\,\varrho_{\bq}(\en,\en')\,\theta(\rho\en)\,\theta(\rho'\en')\,
G_{\alpha\alpha'}(\en)\,G_{\beta\beta'}(\en')&&\text{(pairing)}.
\label{S-eq:FTbubble}
\end{align}
Using expression~(\ref{S-eq:lines}) for the lattice propagators in terms of the momentum distribution $n(\en_\bk)$,
we can directly express Eq.~(\ref{S-eq:FTbubble}) in terms of the integrals~(\ref{S-eq:ingredients}). The result is most transparent in matrix form.
A pair is labelled by its flavor, its spin, and its \emph{particle/hole index} $h=\rho\rho'$, which
lumps the indices of its two legs and takes the four values $h=++,--,+-,-+$ (the pairs whose two legs have the same particle/hole index come first by convention). The flavor takes two values: $0$ for the external pairs, built from
the physical fermions [flavors $(0,p)$ for pairing], and $1$ for the cluster pairs. We write $\hat\chi^0_\bq$ as a
$2\times2$ matrix in this flavor space, whose elements are matrices (with a hat) acting on indices $\sigma$ and
$h=\rho\rho'$,
\begin{equation}
\hat\chi^0_\bq=\begin{pmatrix}\hat\chi^0_{\mathrm{flat},\bq}&\hat\chi^0_{\mathrm{mix},\bq}\\[2pt]\hat\chi^{0\,{\rm T}}_{\mathrm{mix},\bq}&\hat\chi^0_{\mathrm{cluster},\bq}\end{pmatrix}_{\!\rm f},
\label{S-eq:chi0flavor}
\end{equation}
and the same with tildes. Here, the \emph{flat} bubble joins two external pairs, the \emph{mixed} bubble an external pair to a cluster pair, and the
\emph{cluster} bubble two cluster pairs. The lower left element is the transpose of the mixed bubble, since the propagators are symmetric in flavor
and $\varrho_\bq(\en,\en')=\varrho_\bq(\en',\en)$.

On the particle/hole index we use four $4\times4$ operators: the projectors $\hat\Pi^{\rm ph}_+$ and
$\hat\Pi^{\rm ph}_-$ on the pairs with respectively $\rho\rho'=+1$ (equal particle/hole indices of the two legs) and $\rho\rho'=-1$ (opposite particle/hole indices), the parity $\hat\rho^{\rm ph}$ of the form factor, 
and the exchange $\hat X^{\rm ph}$ of the two legs, $\hat X^{\rm ph}\,|\rho\rho'\rangle=|\rho'\rho\rangle$. 
In the basis $(++,--,+-,-+)$, they read:
\begin{gather}
\hat\Pi^{\rm ph}_+={\rm diag}(1,1,0,0),\qquad \hat\Pi^{\rm ph}_-={\rm diag}(0,0,1,1),\qquad \hat\rho^{\rm ph}={\rm diag}(1,P,1,P),\nonumber\\
\hat X^{\rm ph}=\begin{pmatrix}1&0&0&0\\0&1&0&0\\0&0&0&1\\0&0&1&0\end{pmatrix}.\qquad
\label{S-eq:projop}
\end{gather}
Here $P=\pm1$ is the parity of the form factor of the field under consideration; the calculations are done for one value of $P$, and
$\hat\rho^{\rm ph}$ is the identity for $P=+1$. With the propagators~(\ref{S-eq:lines}) and the symmetry of the integrals~(\ref{S-eq:ingredients}), we thus get:
\begin{align}
\hat\chi^0_{\mathrm{cluster},\bq}&=-\G^{-6}\,\hat{\mathbb{I}}^{\rm s}\otimes\big[A^{++}(\bq)\,\hat X^{\rm ph}\hat\Pi^{\rm ph}_+-A^{+-}(\bq)\,\hat X^{\rm ph}\hat\Pi^{\rm ph}_-\big],\nonumber\\
\hat\chi^0_{\mathrm{mix},\bq}&=-\G^{-3}\,\hat{\mathbb{I}}^{\rm s}\otimes\big[K^{++}(\bq)\,\hat X^{\rm ph}\hat\Pi^{\rm ph}_+-K^{+-}(\bq)\,\hat X^{\rm ph}\hat\Pi^{\rm ph}_-\big],\nonumber\\
\hat{\tilde\chi}^0_{\mathrm{cluster},\bq}&=+\G^{-6}\big[A^{++}(\bq)\hat\Pi^{\rm ph}_+-A^{+-}(\bq)\hat\Pi^{\rm ph}_-\big],\nonumber\\
\hat{\tilde\chi}^0_{\mathrm{mix},\bq}&=+\G^{-3}\big[K_p^{++}(\bq)\,\hat\rho^{\rm ph}\hat\Pi^{\rm ph}_+-K_p^{+-}(\bq)\,\hat\rho^{\rm ph}\hat\Pi^{\rm ph}_-\big],
\label{S-eq:bubblelist}
\end{align}
with $\hat{\mathbb{I}}^{\rm s}$ the $2\times2$ identity in spin.
The flat bubble, made of two flat propagators $G_{00}$, is not needed at this stage: since the ``interaction''
involves only the cluster flavor, it cannot enter the ladder, and only contributes as the vertex-free first term of Eq.~(\ref{S-eq:chiladder}).

\subsection{Two-particle correlators from the local problem}\label{S-sec:local}
We now compute the local bubbles $\hat\chi^0_{\rm loc}$ and, in the cavity, the local correlators
$\hat\chi_{\rm loc}$, and hence the irreducible vertex
$\hat\Gamma=[\hat\chi^0_{\rm loc}]^{-1}-\hat\chi_{\rm loc}^{-1}$, Eq.~(\ref{S-eq:vertices}). 
Since the vertex acts only on the cluster pairs, only the cluster flavor is needed, and the mixed bubbles do not enter.

\paragraph{Local bubbles.} By Eq.~(\ref{S-eq:chiloc}), the local bubble is the momentum average of the cluster bubble,
$\hat\chi^0_{\rm loc}=N^{-1}\sum_\bq\hat\chi^0_{\mathrm{cluster},\bq}$. Since $N^{-1}\sum_\bq\varrho_\bq(\en,\en')=\rho(\en)\rho(\en')$, the average
factorizes the integrals~(\ref{S-eq:ingredients}), and for all $\rho,\rho'$
\begin{equation}
\frac1N\sum_\bq A^{\rho\rho'}(\bq)=\Big[\int_0^\infty d\en\,\rho(\en)\,n(\en)\Big]^2=\frac{\G^8}{(1+\G^4)^2}
\end{equation}
by the self-consistency condition~(\ref{S-eq:selfcons}). In Eq.~(\ref{S-eq:bubblelist}), $\G^{-6}A^{\rho\rho'}(\bq)$ is replaced by
$\G^2/(1+\G^4)^2=\big(G^{\rm loc}_{11}\big)^2$, since $G^{\rm loc}_{11}=\G/(1+\G^4)$ is the local static propagator 
of Sec.~\ref{S-sec:lines}. We thus get:
\begin{equation}
\hat\chi^0_{\rm loc}=-\big(G^{\rm loc}_{11}\big)^2\,\hat{\mathbb I}^{\rm s}\otimes\big[\hat X^{\rm ph}\hat\Pi^{\rm ph}_+-\hat X^{\rm ph}\hat\Pi^{\rm ph}_-\big],\qquad
\hat{\tilde\chi}^0_{\rm loc}=\big(G^{\rm loc}_{11}\big)^2\big[\hat\Pi^{\rm ph}_+-\hat\Pi^{\rm ph}_-\big].
\label{S-eq:locbubbles}
\end{equation}
Each local bubble is the product of two on-site propagators $G^{\rm loc}_{11}$, with the signs and
Kronecker deltas in spin and particle/hole space of Eqs.~(\ref{S-eq:signrule}) and
(\ref{S-eq:signrulepp}) encoded by the matrices in Eq.~(\ref{S-eq:locbubbles}).

\paragraph{Local problem.} As for the double occupancy in Ref.~\cite{CCLargeD}, the local correlations follow from the effective theory of a single
site $o$ obtained by the cavity construction. For a single flavor, it involves only the eight Grassmann variables $\phi_{o\sigma1\rho}$ and $\bp_{o\sigma1\rho}$ of the cluster flavor
$\alpha=1$ on site $o$ (spin $\sigma$, particle/hole index $\rho$):
\begin{equation}
\langle O\rangle_{\rm loc}=\frac{\int\mathcal D[\bp_o,\phi_o]\,O\,e^{-T_o-\bar T_o-\G^{-1}\sum_{\sigma\rho}\bp_{o\sigma1\rho}\phi_{o\sigma1\rho}}}
{\int\mathcal D[\bp_o,\phi_o]\,e^{-T_o-\bar T_o-\G^{-1}\sum_{\sigma\rho}\bp_{o\sigma1\rho}\phi_{o\sigma1\rho}}},
\label{S-eq:locint}
\end{equation}
with
\begin{equation}
T_o=\phi_{o\uparrow1-}\phi_{o\downarrow1-}\phi_{o\downarrow1+}\phi_{o\uparrow1+},\qquad
\bar T_o=\bp_{o\uparrow1+}\bp_{o\downarrow1+}\bp_{o\downarrow1-}\bp_{o\uparrow1-}.
\label{S-eq:To}
\end{equation}
As in Ref.~\cite{CCLargeD}, $\bar T_o$ and $T_o$ denote the Grassmann representation of the cluster operator $T_o^\dagger$ and of its conjugate
$T_o$, the amplitude being absorbed in the envelope $F$.
Since $T_o$ and $\bar T_o$ are even and nilpotent, $e^{-T_o-\bar T_o}=1-T_o-\bar T_o+T_o\bar T_o$, with
$T_o\bar T_o=\prod_{\sigma\rho}\phi_{o\sigma1\rho}\bp_{o\sigma1\rho}$. Denoting by $\langle\cdot\rangle_{\G}$ the Gaussian average with
$\langle\phi_{o\sigma1\rho}\bp_{o\sigma'1\rho'}\rangle_{\G}=\G\,\delta_{\sigma\sigma'}\delta_{\rho\rho'}$, and using 
$\langle T_o\bar T_o\rangle_{\G}=\G^4$, we readily obtain:
\begin{equation}
\langle O\rangle_{\rm loc}=\frac{\langle O\rangle_{\G}-\langle O\,T_o\rangle_{\G}-\langle O\,\bar T_o\rangle_{\G}+\langle O\,T_o\bar T_o\rangle_{\G}}{1+\G^4}.
\label{S-eq:locavg}
\end{equation}
Two simple rules make the Grassmann evaluation immediate: a Gaussian average is non-zero only if each $\phi_{o\sigma1\rho}$ is paired with its own
$\bp_{o\sigma1\rho}$, while a product containing the same variable twice vanishes. For a pair, or a product of two pairs, the last term of
Eq.~(\ref{S-eq:locavg}) therefore always vanishes, since $T_o\bar T_o$ contains all eight variables.
The terms with a single $T_o$ or $\bar T_o$ survive only if $O$ is made of the four $\bp_{o\sigma1\rho}$ or of 
the four $\phi_{o\sigma1\rho}$, i.e.\ if $O$ reproduces $\bar T_o$ or $T_o$. For instance, the local propagator is
\begin{equation}
\langle\phi_{o\sigma1\rho}\bp_{o\sigma1\rho}\rangle_{\rm loc}=\frac{\G}{1+\G^4}=G^{\rm loc}_{11},
\label{S-eq:identities}
\end{equation}
which coincides with the lattice value of Sec.~\ref{S-sec:lines} by the self-consistency condition~(\ref{S-eq:selfcons}).
For the local pairs~(\ref{S-eq:Pab}) on site $o$ with flavor $1$, we thus get:
\begin{equation}
\langle P^{++}_{o\sigma1}\rangle_{\rm loc}=-\frac{\G}{1+\G^4},\qquad \langle P^{--}_{o\sigma1}\rangle_{\rm loc}=+\frac{\G}{1+\G^4},\qquad
\langle P^{+-}_{o\sigma1}\rangle_{\rm loc}=\langle P^{-+}_{o\sigma1}\rangle_{\rm loc}=0 .
\label{S-eq:pairavg}
\end{equation}

\paragraph{Local two-particle correlators.} The local correlators of the cavity are defined
similarly to the bubbles~(\ref{S-eq:chi0q}), but as full connected correlators of two pairs of flavor $1$ on the
same site $o$, $\langle AB\rangle_c=\langle AB\rangle_{\rm loc}-\langle A\rangle_{\rm loc}\langle B\rangle_{\rm loc}$,
with the pair averages given by Eq.~(\ref{S-eq:pairavg}) and the pair correlators:
\begin{equation}
[\chi_{\rm loc}]^{\rho\rho',\rho''\rho'''}_{\sigma1,\sigma'1}=
\langle P^{\rho\rho'}_{o\sigma1}P^{\rho''\rho'''}_{o\sigma'1}\rangle_c,
\qquad
[\tilde\chi_{\rm loc}]^{\rho\rho',\rho''\rho'''}_{11,11}=
\langle \tilde P^{\rho\rho'}_{o,11}\tilde
P^{\rho''\rho'''\dagger}_{o,11}\rangle_c,
\label{S-eq:chiconn}
\end{equation}
for the normal and anomalous components respectively.
These quantities are again written as matrices with respect to the spin index $\sigma$ and the particle/hole
index $h=\rho\rho'$. Straightforward Grassmann integration provides the following results:
\begin{align}
\hat\chi_{\rm loc}&=(1+\G^4)\,\hat\chi^0_{\rm loc}-\frac{\G^4}{1+\G^4}\,\hat\tau^{\rm s}_x\otimes\hat\Pi^{\rm ph}_-
+\frac{\G^6}{(1+\G^4)^2}\,(\hat{\mathbb I}^{\rm s}+\hat\tau^{\rm s}_x)\otimes(\hat{\mathbb I}^{\rm ph}-\hat F^{\rm ph})\hat\Pi^{\rm ph}_+,\label{S-eq:chilocN}\\
\hat{\tilde\chi}_{\rm loc}&=(1+\G^4)\,\hat{\tilde\chi}^0_{\rm loc}-\frac{\G^4}{1+\G^4}\,\hat F^{\rm ph}\hat\Pi^{\rm ph}_+,\label{S-eq:chilocP}
\end{align}
with the Pauli matrix $\hat\tau^{\rm s}_x$ for spin indices, 
$\hat\Pi^{\rm ph}_{\pm}$ the particle/hole projectors of Eq.~(\ref{S-eq:projop}), 
and the particle/hole flip operator
$\hat F^{\rm ph}$, defined by $\hat F^{\rm ph}\,|\rho\rho'\rangle=|\bar\rho\bar\rho'\rangle$, 
with $\bar\rho\equiv-\rho$, namely in matrix form:
\begin{equation}
\hat F^{\rm ph}=\begin{pmatrix}0&1&0&0\\1&0&0&0\\0&0&0&1\\0&0&1&0\end{pmatrix}.\label{S-eq:phops}
\end{equation}

\paragraph{Local vertex.} The local vertex in the cavity construction $\hat\Gamma=[\hat\chi^0_{\rm loc}]^{-1}-\hat\chi_{\rm loc}^{-1}$ 
is now directly obtained from Eqs.~(\ref{S-eq:locbubbles}), (\ref{S-eq:chilocN}) and~(\ref{S-eq:chilocP}). After lengthy but straightforward
algebraic manipulations, we find the irreducible vertices in the normal and anomalous channels:
\begin{align}
\hat\Gamma&=\Gamma_{\mathcal N}\Big[\hat{\mathbb I}^{\rm s}\otimes\hat\Pi^{\rm ph}_++\frac{(\hat{\mathbb I}^{\rm s}+\hat\tau^{\rm s}_x)
\otimes(\hat{\mathbb I}^{\rm ph}-\hat F^{\rm ph})\hat\Pi^{\rm ph}_+}{3\G^4-1}\Big]
-\frac{1+\G^4}{1-\G^4}\big(\G^6\,\hat{\mathbb I}^{\rm s}\otimes\hat F^{\rm ph}+\hat\tau^{\rm s}_x\otimes\hat{\mathbb I}^{\rm ph}\big)\hat\Pi^{\rm ph}_-,\nonumber\\
\hat{\tilde\Gamma}&=-\frac{1+\G^4}{1-\G^4}\big(\G^6\,\hat{\mathbb I}^{\rm ph}+\hat F^{\rm ph}\big)\hat\Pi^{\rm ph}_++\Gamma_{\mathcal N}\,\hat\Pi^{\rm ph}_-,
\label{S-eq:Gammaop}
\end{align}
with the scalar parameter (number vertex) $\Gamma_{\mathcal N}$ of Eq.~(\ref{S-eq:GammaN}).
The pole of the second term of $\hat\Gamma$ at $3\G^4=1$ reflects a zero of the local
correlator~(\ref{S-eq:chilocN}), but does not enter any of the structure factors after
appropriate projection into the physical space.

\subsection{The structure factors as a ladder series of bubbles}\label{S-sec:ladders}
The last step in the construction is to resum the $d=\infty$ ladder series for the static two-particle correlators
from the coupled-cluster version of the Bethe--Salpeter equation~(\ref{S-eq:BSdmft}), in the matrix form of Sec.~\ref{S-sec:bubbles}.
Since the ``interaction'' involves only the cluster flavor, the vertex acts only on the cluster pairs: 
it is $\hat\Pi^{\rm f}_{11}\otimes\hat\Gamma$, with
$\hat\Gamma=[\hat\chi^0_{\rm loc}]^{-1}-\hat\chi_{\rm loc}^{-1}$ 
the local vertex on the spin and particle/hole labels of the cluster pairs, given explicitly by
Eq.~(\ref{S-eq:Gammaop}).
We denote $\hat\Pi^{\rm f}_{11}={\rm diag}(0,1)$ 
and $\hat\Pi^{\rm f}_{00}={\rm diag}(1,0)$ 
the respective projectors on the cluster ($\alpha=1$) and physical ($\alpha=0$) flavors.
The Bethe--Salpeter equation for the correlator $\hat\chi_\bq$ of all the pairs thus reads in
the space of flavor/spin/particle-hole indices:
\begin{equation}
\hat\chi_\bq=\hat\chi^0_\bq+\hat\chi^0_\bq\,(\hat\Pi^{\rm f}_{11}\otimes\hat\Gamma)\,\hat\chi_\bq,\qquad
\mathrm{with}\;\;\hat\chi^0_\bq\,(\hat\Pi^{\rm f}_{11}\otimes\hat\Gamma)
=\begin{pmatrix}0&\hat\chi^0_{\mathrm{mix},\bq}\hat\Gamma\\[2pt]0&\hat\chi^0_{\mathrm{cluster},\bq}\hat\Gamma\end{pmatrix}_{\!\rm f},
\label{S-eq:BSfull}
\end{equation}
by Eq.~(\ref{S-eq:chi0flavor}). The structure factors only require the correlator $\hat\chi^{\rm ext}_\bq$ 
of two external (physical) pairs, from which the physical operators are built, i.e.\ the projection onto the
external elements, given by $\hat\Pi^{\rm f}_{00}\hat\chi_\bq\hat\Pi^{\rm f}_{00}$.
Solving for $\hat\chi_\bq$ and inverting, we obtain:
\begin{equation}
\hat\chi^{\rm ext}_{\bq}=\hat\chi^0_{\mathrm{flat},\bq}+\hat\chi^0_{\mathrm{mix},\bq}\,\hat\Gamma
\big(1-\hat\chi^0_{\mathrm{cluster},\bq}\hat\Gamma\big)^{-1}\hat\chi^{0\,{\rm T}}_{\mathrm{mix},\bq},
\label{S-eq:chiladder}
\end{equation}
where all matrices now act on $\sigma$ and $h=\rho\rho'$. Expanding $(1-\hat\chi^0_{\mathrm{cluster},\bq}\hat\Gamma)^{-1}$ in powers of the vertex gives the
ladder series, shown graphically:
\begin{center}
\begin{tikzpicture}[
  ext/.style={circle, draw, thick, fill=white, minimum size=7pt, inner sep=0pt},
  vtx/.style={rectangle, draw, thick, fill=gray!15, minimum size=15pt, inner sep=0pt},
  flat/.style={thick, dashed},
  mix/.style={thick, densely dotted},
  clu/.style={thick},
  lbl/.style={font=\small},
]
\node at (-0.2,0) {$\hat\chi^{\rm ext}_{\bq}=$};
\node[ext] (a) at (0.75,0) {};
\node[ext] (b) at (2.05,0) {};
\draw[flat] (a) to[bend left=40] (b);
\draw[flat] (a) to[bend right=40] (b);
\node at (2.55,0) {$+$};
\node[ext] (L) at (3.05,0) {};
\node[vtx] (g1) at (4.5,0) {$\hat\Gamma$};
\node[vtx] (g2) at (5.95,0) {$\hat\Gamma$};
\node at (6.8,0) {$\cdots$};
\node[vtx] (g3) at (7.65,0) {$\hat\Gamma$};
\node[ext] (R) at (8.95,0) {};
\draw[mix] (L) to[bend left=40] (g1);
\draw[mix] (L) to[bend right=40] (g1);
\draw[clu] (g1) to[bend left=40] (g2);
\draw[clu] (g1) to[bend right=40] (g2);
\draw[mix] (g3) to[bend left=40] (R);
\draw[mix] (g3) to[bend right=40] (R);
\node[lbl, below=13pt] at ($(a)!0.5!(b)$) {$\hat\chi^0_{\mathrm{flat},\bq}$};
\node[lbl, below=13pt] at ($(L)!0.5!(g1)$) {$\hat\chi^0_{\mathrm{mix},\bq}$};
\node[lbl, below=13pt] at ($(g1)!0.5!(g2)$) {$\hat\chi^0_{\mathrm{cluster},\bq}$};
\node[lbl, below=13pt] at ($(g3)!0.5!(R)$) {$\hat\chi^{0\,\rm T}_{\mathrm{mix},\bq}$};
\begin{scope}[shift={(2.35,-1.25)}]
  \draw[flat] (0,0) -- (0.5,0); \node[lbl, right] at (0.55,0) {$G_{00}$};
  \draw[mix]  (2.0,0) -- (2.5,0); \node[lbl, right] at (2.55,0) {$G_{01}$};
  \draw[clu]  (4.0,0) -- (4.5,0); \node[lbl, right] at (4.55,0) {$G_{11}$};
\end{scope}
\end{tikzpicture}
\end{center}
The interpretation is clear: the first contribution $\hat\chi^0_{\mathrm{flat},\bq}$ describes physical
fermions with the flat envelope (flavor index $\alpha=0$). Then the RPA ladder starts 
with $\hat\chi^0_{\mathrm{mix},\bq}\hat\Gamma \hat\chi^{0\,{\rm T}}_{\mathrm{mix},\bq}$ because one needs to
convert the physical fermions to cluster fermions via a first ``mixing'' bubble,
then the vertex $\hat\Gamma$ is inserted (it acts only in the cluster flavor $\alpha=1$), 
and one converts back the cluster fermions to the physical ones via the second ``mixing'' bubble. 
At the next order, one has 
$\hat\chi^0_{\mathrm{mix},\bq}\hat\Gamma \hat\chi^0_{\mathrm{cluster},\bq} \hat\Gamma \hat\chi^{0\,{\rm T}}_{\mathrm{mix},\bq}$
because the intermediate bubble only involves cluster fermions (and so on).
The same ladder series holds with tildes in the pairing sector. 
This formal derivation only uses that the vertex vanishes on the external pairs,
so that it carries over to several envelopes by extending the flavors of the cluster pairs (Sec.~\ref{S-sec:te-response}).

\paragraph{From correlators to the structure factor.} The structure factors~(\ref{S-eq:Scdef})--(\ref{S-eq:Spdef}) are correlations of the
physical operators, which are themselves sums of external pairs with flavor $0$ (also flavor $p$ on the
spin up leg for pairing). Up to constants, which drop out of connected correlations, Eqs.~(\ref{S-eq:phpairs}) and (\ref{S-eq:pppairs}) give
\begin{equation}
\delta n_m=\sum_{\sigma}\sum_{\rho\rho'}P^{\rho\rho'}_{m\sigma0},\qquad
s_m=\sum_{\sigma}\sum_{\rho\rho'}\sigma P^{\rho\rho'}_{m\sigma0},\qquad
\Delta^p_m=\sum_{\rho\rho'}\tilde P^{\rho\rho'}_{m,0p}.
\label{S-eq:extpairs}
\end{equation}
The three structure factors are thus expressed in terms of the two-particle connected correlators:
\begin{eqnarray}
\nonumber
S_c(\bq)&=&\sum_{\sigma\sigma'}\sum_{\rho\rho',\rho''\rho'''}
[\chi^{\rm ext}_{\bq}]^{\rho\rho',\rho''\rho'''}_{\sigma0,\sigma'0},\\
\nonumber
S_s(\bq)&=&\sum_{\sigma\sigma'}\sum_{\rho\rho',\rho''\rho'''}
\sigma\sigma' [\chi^{\rm ext}_{\bq}]^{\rho\rho',\rho''\rho'''}_{\sigma0,\sigma'0},\\
S_p(\bq)&=&\sum_{\rho\rho',\rho''\rho'''}
[\tilde\chi^{\rm ext}_{\bq}]^{\rho\rho',\rho''\rho'''}_{0p,0p}.
\label{S-eq:Sext}
\end{eqnarray}
In matrix representation, this simply reads as trace formulas:
\begin{eqnarray}
\nonumber
S_c(\bq)&=&{\rm Tr}\Big[\hat\chi^{\rm ext}_\bq\,(\hat{\mathbb{I}}^{\rm s}+\hat\tau^{\rm s}_x)
\otimes(\hat{\mathbb{I}}^{\rm ph}+\hat F^{\rm ph})\Big],\\
\nonumber
S_s(\bq)&=&{\rm Tr}\Big[\hat\chi^{\rm ext}_\bq\,(\hat{\mathbb{I}}^{\rm s}-\hat\tau^{\rm s}_x)
\otimes(\hat{\mathbb{I}}^{\rm ph}+\hat F^{\rm ph})\Big],\\
S_p(\bq)&=&{\rm Tr}\Big[\hat{\tilde\chi}^{\rm ext}_\bq\,(\hat{\mathbb{I}}^{\rm ph}+\hat F^{\rm ph})\Big],
\label{S-eq:Strace}
\end{eqnarray}
in which $(\hat{\mathbb{I}}^{\rm s}\pm\hat\tau^{\rm s}_x)$ is the matrix that projects into
charge/spin sectors, while the sums over the particle/hole indices can be replaced by
$(\hat{\mathbb{I}}^{\rm ph}+\hat F^{\rm ph})$.
In the case of negative parity $P=-1$ (see Table~\ref{S-tab:se-channels}), 
the charge current, spin current and s$_\pm$ pairing are respectively given by the same three expressions 
in Eq.~(\ref{S-eq:Strace}), but the associated structure factors involve an odd parity form factor $p(\en)=-p(-\en)$
and slightly different expressions for $\hat{\chi}^{\rm ext}_\bq$ which derive from the form
of the current operators~(\ref{S-eq:jdef}).
The explicit results already quoted in Eqs.~(\ref{S-eq:Scfinal})--(\ref{S-eq:Spfinal}) are finally
obtained through elementary algebra, by inserting the bubbles~(\ref{S-eq:bubblelist}) and the vertices~(\ref{S-eq:Gammaop})
into the susceptibilities~(\ref{S-eq:chiladder}), that provide the structure factors from Eq.~(\ref{S-eq:Strace}).

\paragraph{Onset of the N\'eel instability.} In the spin structure factor Eq.~(\ref{S-eq:Ssfinal}), 
the bubbles are averages over the joint density $\varrho_\bq(\en,\en')$ of $(\en_\bk,\en_{\bk+\bq})$, 
$A^{\rho\rho'}(\bq)=\iint d\en\,d\en'\,\varrho_\bq(\en,\en')\,\theta(\rho\en)\theta(\rho'\en')\,n(|\en|)\,n(|\en'|)$, 
built from the cluster propagator $G_{11}(\en)=\G^{-3}n(|\en|)$. For the spin density, $P=+1$ and $\Gamma_{\mathcal S}>0$, 
so that the last term of Eq.~(\ref{S-eq:Ssfinal}) can diverge if $\G^{-6}A^{+-}(\bq)\Gamma_{\mathcal S}=1$. 
The Cauchy--Schwarz inequality gives
$A^{+-}(\bq)\leq\int_0^\infty d\en\,\rho(\en)\,n(\en)^2$, with equality at the nesting vector, where
$\en_{\bk+\bpi}=-\en_\bk$ and $\varrho_{\bpi}(\en,\en')=\rho(\en)\delta(\en+\en')$; there the quantities 
$A^{++}(\bpi)$ and $K^{++}(\bpi)$ vanish. The instability therefore first
occurs at $\bq=\bpi$, when $\int_0^\infty d\en\,\rho\,n^2=\G^6/\Gamma_{\mathcal S}$. With
$\Gamma_{\mathcal S}=(1+\G^4)(1-\G^6)/(1-\G^4)$ and $(1-\G^4)/(1-\G^6)=(1+\G^2)/(1+\G^2+\G^4)$,
we obtain the instability criterion for N\'eel order:
\begin{equation} \int_0^\infty
d\en\,\rho(\en)\,n(\en)^2=\frac{\G^6\,(1+\G^2)}{(1+\G^4)\,(1+\G^2+\G^4)}, 
\label{S-eq:onset}
\end{equation} 
which is the equation quoted in the main text.
We can interpret the left-hand side as the density of nested particle-hole pairs. A particle at $\bk$
above the Fermi level is present with probability $n(\en_\bk)$, and the hole at its nested partner
$\bk+\bpi$ with probability $1-n(-\en_\bk)=n(\en_\bk)$, so that
$\int_0^\infty\rho\,n^2=N^{-1}\sum_{\en_\bk>0}\langle n_\bk\rangle\langle1-n_{\bk+\bpi}\rangle$
counts, per site, the particle-hole pairs of momentum $\bpi$ in the excited cloud, treated as
independent: these are the pairs coupled by the staggered magnetization. The right-hand side depends
only on the Weiss field, i.e.\ on the density of excited particles given by 
$\bar n=\int_0^\infty\rho\,n=\G^4/(1+\G^4)$. Equation~(\ref{S-eq:onset}) thus states that N\'eel order sets
in when the nested pair density, $\bar n\,\langle n\rangle$ with $\langle
n\rangle=\int_0^\infty\rho\,n^2/\bar n$ the mean occupation of the excited states, reaches a
threshold fixed by the number of excitations: at fixed $\bar n$, a more concentrated cloud favors
antiferromagnetism.

\paragraph{Checks.}

\emph{Generic wavevector.} The two sites decouple: $A^{++}(\bq)=A^{+-}(\bq)=[\G^4/(1+\G^4)]^2$, $K^{++}(\bq)=K^{+-}(\bq)=M^2$ with
$M=\int_0^\infty d\en\,\rho(\en)\,\mu(\en)$, and $S^0=\frac12$. The number term gives $-4M^4(1+\G^4)^2/\G^4$ and the electron-hole term
$\mp4M^4(1+\G^4)^2(1\mp\G^2+\G^4)/\G^6$, so that
\begin{equation}
S_{c,s}=\frac12\mp\frac{4M^4(1+\G^4)^3}{\G^6},
\end{equation}
that is $S_c=2D$ and $S_s=1-2D$ with $D=\frac14-2M^4(1+\G^4)^3/\G^6$, the double occupancy: the local variances, as required.

\emph{Uniform limit, $\bq\to0$.} Then $\varrho_{\bm0}(\en,\en')=\rho(\en)\delta(\en-\en')$, so that $A^{+-}(\bm0)=K^{+-}(\bm0)=0$ and
\begin{equation}
A^{++}(\bm0)=\int_0^\infty d\en\,\rho(\en)\,n(\en)^2,\qquad
K^{++}(\bm0)=\int_0^\infty d\en\,\rho(\en)\,n(\en)[1-n(\en)]=\frac{\G^4}{1+\G^4}-A^{++}(\bm0),
\end{equation}
and $S^0=2\int d\en\,\rho(\en)\,n(\en)[1-n(\en)]=4K^{++}(\bm0)$. 
This leads to $S_c=S_s=0$, expressing the conservation of particle number and of $S^z$. 

\emph{Nesting, $\bq=\bpi$.} In that case, $\en'=-\en$ and $1-n(-\en)=n(\en)$, so that 
$A^{++}(\bpi)=K^{++}(\bpi)=0$, $A^{+-}(\bpi)=\int_0^\infty d\en\,\rho(\en)\,n(\en)^2$, $K^{+-}(\bpi)=\int_0^\infty d\en\,\rho(\en)\,n(\en)[1-n(\en)]$.
Only the electron-hole term survives, and its geometric series has the ratio $\Gamma A^{+-}(\bpi)/\G^6$; for spin this is Eq.~(\ref{S-eq:lambdaAF}). In the pairing sector
the same number appears at $\bq=\bm0$, where $A^{++}(\bm0)=\int_0^\infty d\en\,\rho(\en)\,n(\en)^2$: the N\'eel and odd-pairing instabilities occur
simultaneously.

\emph{Free sea.} For $n(\en_\bk)=\theta(-\en_\bk)$, $\mu(\en_\bk)=0$ and $\G=0$, so that the vertex terms are of the form $0/0$ and must be taken as
a limit. For a distribution $n(\en_\bk)=\delta$ on a finite window above the Fermi level (and $1-\delta$ symmetrically below), $K\sim\delta$,
$\G^4\sim\delta$ and $A\sim\delta^2$, so that the number and electron-hole terms scale as $\delta$ and $\delta^{1/2}$ and vanish for $\delta\to0$.
Hence $S_c=S_s=S^0=\arccos(r_{\bq})/\pi$, as in Sec.~\ref{S-sec:free}.

\section{Two-envelope tractable coupled cluster with d-wave pairing}
\label{S-sec:twoenv}

\subsection{The d-wave envelope}
\label{S-sec:dwaveenv}
We split the $d$ spatial directions into two halves with signs $s_a=\pm1$, $\sum_a s_a=0$, and define
the d-wave form factor:
\begin{equation}
\eta_{\bk}=\frac{1}{\sqrt d}\sum_a s_a\cos k_a ,
\end{equation}
with $a=1\ldots d$, which generalizes the 2D d-wave order parameter $\cos k_x-\cos k_y$. This is a different functional
form than the dispersion $\en_{\bk}=-(2t^*/\sqrt d)\sum_a\cos k_a$ (which also encodes the s-wave
envelopes). All averages below are over the Brillouin zone, $N^{-1}\sum_\bk X_\bk$, in which the components $k_a$ are
independent and uniformly distributed. This leads to the two elementary averages that will be useful:
\begin{equation}
\frac1N\sum_\bk \cos k_a\cos k_b=\tfrac12\delta_{ab},\qquad \frac1N\sum_\bk \cos(q_a-k_a)\cos k_b=\tfrac12\delta_{ab}\cos q_a .
\label{S-eq:cosav}
\end{equation}
At a single momentum, inserting the definitions of $\eta_\bk$ and $\en_\bk$ and using $s_a^2=1$,
\begin{align}
\frac1N\sum_\bk \eta_\bk^2&=\frac1d\sum_{ab}s_as_b\,\frac1N\sum_\bk \cos k_a\cos k_b=\frac1{2d}\sum_as_a^2=\frac12,\nonumber\\
\frac1N\sum_\bk \en_\bk\eta_\bk&=-\frac{2t^*}{d}\sum_{ab}s_b\,\frac1N\sum_\bk \cos k_a\cos k_b=-\frac{t^*}{d}\sum_as_a=0,
\end{align}
while $N^{-1}\sum_\bk\en_\bk^2=(4t^*{}^2/d)\sum_a\frac12=2t^*{}^2$. Since $\en_\bk$ and $\eta_\bk$ are normalized sums of the same $d$ independent
variables $\cos k_a$, the multivariate central limit theorem makes them jointly Gaussian at $d=\infty$; being uncorrelated, they are
independent, with joint density $P(\en_\bk,\eta_\bk)=\rho_s(\en_\bk)\rho_d(\eta_\bk)$ (note the
same momentum $\bk$), where $\rho_s$ is the Gaussian of variance $2t^*{}^2$, i.e.\ the free density of states $\rho$ of Sec.~\ref{S-sec:structurefactors},
and $\rho_d$ the Gaussian of variance $\tfrac12$:
\begin{equation}
\rho_s(\en)=\frac{e^{-\en^2/4t^{*2}}}{2\sqrt\pi\,t^*},\qquad \rho_d(\eta)=\frac{e^{-\eta^2}}{\sqrt\pi}.
\label{S-eq:rhosd}
\end{equation} At two different momenta $\bk$ and $\bq-\bk$, the second average in
Eq.~(\ref{S-eq:cosav}) gives:
\begin{eqnarray}
\frac1N\sum_\bk \eta_{\bq-\bk}\en_{\bk}&=&-\frac{2t^*}{d}\sum_{ab}s_a\,\frac1N\sum_\bk \cos(q_a-k_a)\cos k_b
=-\frac{t^*}{d}\sum_as_a\cos q_a=-t^*r^s_{\bq},\\
r^s_{\bq}&=&\frac1d\sum_as_a\cos q_a ,
\end{eqnarray}
and similarly $N^{-1}\sum_\bk\en_{\bq-\bk}\en_\bk=2t^*{}^2r_\bq$ and 
$N^{-1}\sum_\bk\eta_{\bq-\bk}\eta_\bk=\frac12r_\bq$, with $r_\bq=d^{-1}\sum_a\cos q_a$.
These are exact lattice identities, valid at any $d$. We get vanishing cross correlation,
$N^{-1}\sum_\bk\eta_{\bq-\bk}\en_{\bk}=0$, along the whole diagonal $\bq=(q_0,\dots,q_0)$, which includes
$\bq=\bm0$ and $\bq=\bpi$, and it is of order $O(d^{-1/2})$ at a generic $\bq$, hence also vanishes in
large~$d$. Note however that $r^s_{\bq}$ remains of order one on the measure-zero set of ``nematic'' wavevectors 
that distinguish the two halves of the axes: for instance, $q_a=q_+$ for $s_a=+1$ and $q_a=q_-$ 
for $s_a=-1$ give $r^s_{\bq}=\tfrac12(\cos q_+-\cos q_-)$ which is finite at $d=\infty$. 
The two-dimensional analogue is for instance $\bq=(\pi,0)$, the nematic wavevector where the s-wave and 
d-wave envelopes would couple through the bubbles and could possibly trigger stripe-like order.
Away from these wavevectors the $s$ and $d$ sectors decouple. In particular, for a coupled cluster built from $s$ envelopes only,
the mixed bubble connecting an external d-wave pairing field to the cluster pairs is proportional to $r^s_{\bq}$ and vanishes at
$\bq=\bm0$: the uniform d-wave response then has no vertex correction and cannot become unstable. A d-wave instability
requires taking the $\eta_\bk$ field into the coupled cluster itself, which we now consider.

\subsection{Two-envelope coupled cluster ansatz}
\label{S-sec:dwaveCC}
We first clarify what form of envelope can lead to d-wave pairing. Let us step back and reconsider the
ansatz of the main text (with an index $s$ to emphasize the s-wave gap symmetry):
\begin{equation}
\left|\Psi\right> = \exp(-T^\dagger)\left|F\right> = \exp\Bigg(-\sum_j
\psi_{j\uparrow s+}^\dagger\psi_{j\downarrow s+}^\dagger
\psi_{j\downarrow s-}^\dagger\psi_{j\uparrow s-}^\dagger
\Bigg)\left|F\right>.\label{S-eq:state}
\end{equation}
Each term is the product of a particle pair (index $+$), which creates a Cooper pair above the Fermi
level, and of a hole pair (index $-$), which removes a Cooper pair below the Fermi level.
The pairing field carried by the particle pair is
\begin{equation}
\psi^\dagger_{j\uparrow s+}\psi^\dagger_{j\downarrow s+}
=N^{-1}\sum_{\bk\bk'}\theta(\en_\bk)\theta(\en_{\bk'})F(\en_\bk)F(\en_{\bk'})\,e^{-i(\bk+\bk')\cdot\bm r_j}
\,c^\dagger_{\bk\uparrow}c^\dagger_{\bk'\downarrow}.
\end{equation}
For a Cooper pair of zero total momentum, $\bk'=-\bk$, this gives the following pairing field,
$N^{-1}\sum_{\bk}\theta(\en_\bk)F(\en_\bk)^2 \,c^\dagger_{\bk\uparrow}c^\dagger_{-\bk\downarrow}$,
whose amplitude $F(\en_\bk)^2\geq0$ is s-wave on each side of the Fermi surface.
The extended s-wave character arises because the four-fermion terms of the coupled cluster operator associate
the particle pair with the hole pair with a relative minus sign: this is the ``repulsive'' pair transfer across
the Fermi surface of Sec.~\ref{S-sec:channels}, which favors a gap with opposite signs on the two sides.
With a second envelope $F_d(\en_{\bk},\eta_{\bk})\propto\eta_{\bk}$ that depends on the d-wave form
factor $\eta_\bk$, the same construction would again square the envelope,
$F_d(\en_\bk,\eta_\bk)^2\propto\eta_\bk^2\geq0$, which is an anisotropic s-wave pair and not a
d-wave pair. The pairing field must therefore combine a single s-wave fermion with a single d-wave fermion.
We thus define two sets of envelope fermions, as in Sec.~\ref{S-sec:split}:
\begin{equation}
\psi^\dagger_{j\sigma \alpha+}=\frac{1}{\sqrt N}\sum_{\bk}\theta(\en_\bk)F_\alpha(\bk)\,e^{-i\bk\cdot\bm r_j}c^\dagger_{\bk\sigma},\qquad
\psi^\dagger_{j\sigma \alpha-}=\frac{1}{\sqrt N}\sum_{\bk}\theta(-\en_\bk)F_\alpha(\bk)\,e^{i\bk\cdot\bm r_j}c_{\bk\sigma},
\label{S-eq:generalenvelope}
\end{equation}
with $F_s(\bk)=F_s(\en_\bk)$ and $F_d(\bk)=F_d(\en_\bk,\eta_\bk)\propto\eta_\bk$ for the flavors $\alpha=s,d$.
In the spin-singlet combination
\begin{equation}
A_j=\psi^\dagger_{j\uparrow s+}\psi^\dagger_{j\downarrow d+}+\psi^\dagger_{j\uparrow d+}\psi^\dagger_{j\downarrow s+},
\label{S-eq:Aj}
\end{equation}
the component of zero total momentum reads, using $\en_{-\bk}=\en_\bk$ and $\eta_{-\bk}=\eta_\bk$,
\begin{equation}
2N^{-1}\sum_\bk\theta(\en_\bk)F_s(\en_\bk)F_d(\en_\bk,\eta_\bk)\,c^\dagger_{\bk\uparrow}c^\dagger_{-\bk\downarrow},
\end{equation}
whose amplitude now changes sign with $\eta_\bk$. The corresponding hole pair is
$B_j=\psi^\dagger_{j\downarrow d-}\psi^\dagger_{j\uparrow s-}+\psi^\dagger_{j\downarrow s-}\psi^\dagger_{j\uparrow d-}$, 
so that d-wave pairing will be generated by the new cluster operator $A_j B_j$. We will see now
that this cluster operator does not possess the right symmetry for a Hubbard model.

\paragraph{Pseudospin of the envelope fermions.}
At half filling on a bipartite lattice, the Hubbard model has the symmetry
SO(4)$\,\simeq$SU(2)$_{\rm spin}\times$SU(2)$_{\rm pseudo}$, generated by the total spin and by the pseudospin $\mathbf J=(J^x,J^y,J^z)$,
with $J^\pm=J^x\pm iJ^y$ given by:
\begin{equation}
J^+=\sum_\bk c^\dagger_{\bk+\bpi\up}c^\dagger_{-\bk\dn},\qquad J^-=(J^+)^\dagger,\qquad
J^z=\frac12\sum_{\bk\sigma}\big(c^\dagger_{\bk\sigma}c_{\bk\sigma}-\tfrac12\big).
\label{S-eq:Jdef}
\end{equation}
We aim to construct the d-wave cluster operator so that the coupled cluster state has
this symmetry. From Eq.~(\ref{S-eq:Jdef}), $[J^-,c^\dagger_{\bk\up}]=c_{\bpi-\bk,\dn}$, $[J^-,c^\dagger_{\bk\dn}]=-c_{\bpi-\bk,\up}$, and $J^-$
commutes with the annihilation operators. Inserting these relations in Eq.~(\ref{S-eq:generalenvelope}) and relabelling $\bk\to\bpi-\bk$, with
$\en_{\bpi-\bk}=-\en_\bk$ and $\eta_{\bpi-\bk}=-\eta_\bk$, gives
\begin{equation}
[J^-,\psi^\dagger_{j\up f+}]=\varsigma_f\,e^{-i\bpi\cdot\br_j}\psi^\dagger_{j\dn f-},\qquad
[J^-,\psi^\dagger_{j\dn f+}]=-\varsigma_f\,e^{-i\bpi\cdot\br_j}\psi^\dagger_{j\up f-},\qquad
[J^-,\psi^\dagger_{j\sigma f-}]=0,
\label{S-eq:Jminus}
\end{equation}
with $\varsigma_s=+1$ and $\varsigma_d=-1$, since $F_s$ depends on $|\en_\bk|$ only while $F_d\propto\eta_\bk$ changes sign. In the same way,
$[J^+,\psi^\dagger_{j\dn f-}]=\varsigma_f\,e^{i\bpi\cdot\br_j}\psi^\dagger_{j\up f+}$,
$[J^+,\psi^\dagger_{j\up f-}]=-\varsigma_f\,e^{i\bpi\cdot\br_j}\psi^\dagger_{j\dn f+}$, $[J^+,\psi^\dagger_{j\sigma f+}]=0$, and
$[J^z,\psi^\dagger_{j\sigma f\pm}]=\pm\frac12\psi^\dagger_{j\sigma f\pm}$. The pseudospin thus pairs a particle with the hole that carries the
same spin, as in the discussion of the SU(4) symmetry in the pre-formed pair picture of Sec.~\ref{S-sec:preformed}.

\paragraph{The pseudospin-completed d-wave cluster.}
The s-wave quartet $T^\dagger_{s,j}=\psi^\dagger_{j\uparrow s+}\psi^\dagger_{j\downarrow s+}\psi^\dagger_{j\downarrow s-}\psi^\dagger_{j\uparrow s-}$
is pseudospin-invariant: $J^\pm$ maps each of its four modes onto another one of its modes, so that every term of
$[J^\pm,T^\dagger_{s,j}]$ contains a repeated mode and vanishes. However, the product $A_jB_j$, which
we introduced above to generate d-wave correlations, is not pseudospin invariant. Eq.~(\ref{S-eq:Jminus}) gives
\begin{equation}
[J^-,A_j]=e^{-i\bpi\cdot\br_j}P^0_j,\qquad [J^-,P^0_j]=2e^{-i\bpi\cdot\br_j}B_j,\qquad [J^-,B_j]=0,
\label{S-eq:triplet}
\end{equation}
and $[J^+,B_j]=e^{i\bpi\cdot\br_j}P^0_j$, $[J^+,P^0_j]=2e^{i\bpi\cdot\br_j}A_j$, $[J^+,A_j]=0$, where
\begin{equation}
P^0_j=\sum_\sigma\big(\psi^\dagger_{j\sigma s+}\psi^\dagger_{j\sigma d-}+\psi^\dagger_{j\sigma s-}\psi^\dagger_{j\sigma d+}\big)
\label{S-eq:P0}
\end{equation}
is an envelope-mixed, spin-singlet, electron-hole pair. $(A_j,P^0_j,B_j)$ is therefore a pseudospin triplet, whose pseudospin scalar is
\begin{equation}
T'^\dagger_{d,j}=A_jB_j-\tfrac14\big(P^0_j\big)^2 .
\label{S-eq:Tdprime}
\end{equation}
Since the pairs commute, Eq.~(\ref{S-eq:triplet}) gives $[J^-,A_jB_j]=e^{-i\bpi\cdot\br_j}P^0_jB_j$ and
$[J^-,(P^0_j)^2]=4e^{-i\bpi\cdot\br_j}P^0_jB_j$, so that $[J^-,T'^\dagger_{d,j}]=0$; likewise $[J^+,T'^\dagger_{d,j}]=0$, and $T'^\dagger_{d,j}$
is charge neutral. The coefficient $-\frac14$ is fixed by this requirement. We thus propose the two-envelope coupled cluster ansatz
\begin{equation}
\ket\Psi=\exp\Big[-\sum_j\big(g_s\,T^\dagger_{s,j}+g_d\,T'^\dagger_{d,j}\big)\Big]\ket F ,\qquad g_s,g_d=\pm1,
\label{S-eq:twoenvCC}
\end{equation}
in which the signs of the two cluster operators are chosen independently. The state of Fig.~3 of the main text has $g_s=+1$ and
$g_d=-1$: the s-wave quartet enters with the sign of Eq.~(\ref{S-eq:state}), which makes the state repulsive (its double occupancy is below the
uncorrelated value, see Sec.~\ref{S-sec:doping}), and the d-wave cluster enters with the opposite sign.

\paragraph{SO(4) symmetry.}
Let $S^a_\pm=\frac12\sum_{\bk}\theta(\pm\en_\bk)\,c^\dagger_{\bk\sigma}\hat\tau^a_{\sigma\sigma'}c_{\bk\sigma'}$ be the spin of the electrons above ($+$) and
below ($-$) the Fermi level, and $S^a=S^a_++S^a_-$ the total spin. The particle fields are built from $c^\dagger_{\bk\sigma}$ with $\en_\bk>0$ and
spin-independent envelopes, so that $[S^z_+,\psi^\dagger_{j\sigma f+}]=\pm\frac12\psi^\dagger_{j\sigma f+}$ for $\sigma=\uparrow,\downarrow$,
$[S^+_+,\psi^\dagger_{j\downarrow f+}]=\psi^\dagger_{j\uparrow f+}$ and $[S^+_+,\psi^\dagger_{j\uparrow f+}]=0$, while the hole fields carry opposite spin quantum
numbers ($[S^+_-,\psi^\dagger_{j\uparrow f-}]=-\psi^\dagger_{j\downarrow f-}$, \dots). The singlet pairs $A_j$, $B_j$ and $T^\dagger_{s,j}$ commute
with $S^a_+$ and $S^a_-$ separately, while the electron-hole pairs of $P^0_j$, $\psi^\dagger_{j\sigma f+}\psi^\dagger_{j\sigma f'-}$, commute only with the total spin
$S^a$ (once summed over $\sigma$). Together with $S^a|F\rangle=0$, $J^a\ket F=0$ at half filling (each term of $J^+$ creates an electron
below the Fermi level, where all states are occupied in $\ket F$, and each term of $J^-$ removes an electron above it), $[S^a,\Hz]=0$, and
$[J^\pm,\Hz]=0$ because $\en_{\bk+\bpi}=-\en_{-\bk}$, this shows that the state~(\ref{S-eq:twoenvCC}) and its parent Hamiltonian are invariant
under SU(2)$_{\rm spin}\times$SU(2)$_{\rm pseudo}$, the symmetry of the half-filled Hubbard model, for the four choices of signs.
For reference, the simpler cluster $T^\dagger_{d,j}=A_jB_j$ without the $(P^0_j)^2$ term is instead invariant under SU(2)$_+\times$SU(2)$_-$, the
separate spin rotations of the particles and of the holes, but not under pseudospin rotations.
We now compute the observables of the state~(\ref{S-eq:twoenvCC}). Sec.~\ref{S-sec:te-cavity} sets up
the cavity construction, Sec.~\ref{S-sec:te-bubbles} computes the lattice bubbles,
Sec.~\ref{S-sec:te-vertices} computes the irreducible vertices, and Sec.~\ref{S-sec:te-response} derives all structure factors 
from a single linear-response formula and evaluates them at particle-hole symmetry, before the extension to finite doping in Sec.~\ref{S-sec:doping}.

\subsection{Two-envelope cavity solution}
\label{S-sec:te-cavity}
\paragraph{Locality.}
The locality of the self-energies follows from the same large~$d$ power counting as in DMFT (see
also the discussion in Sec. III.B of Ref.~\cite{CCLargeD} in the context of the coupled cluster state).
This relies on the scaling of the bare envelope-fermion propagators:
\begin{equation}
G^{(0)}_{\alpha\beta}(\bm r_i-\bm r_j)=\frac1N\sum_\bk\theta(\rho\en_\bk)F_\alpha(\bk)F_\beta(\bk)e^{i\rho\bk\cdot(\bm r_i-\bm r_j)}
\end{equation}
with the flavors $\alpha=s,d$. The envelope $F_s(\bk)$ is a function of $\en_\bk$, and
$F_d(\bk)$ a function of $\en_\bk$ and $\eta_\bk$.
Both variables are linear in $c_a\equiv\cos k_a$ with coefficients $O(d^{-1/2})$: $\en_\bk=-(2t^*/\sqrt d)\sum_ac_a$ and $\eta_\bk=d^{-1/2}\sum_as_ac_a$.
Writing $G^{(0)}_{\alpha\beta}(\bm r)=N^{-1}\sum_\bk e^{i\bk\cdot\bm r}G^{(0)}_{\alpha\beta}(\en_\bk,\eta_\bk)$ and
expanding $G^{(0)}_{\alpha\beta}(\en_\bk,\eta_\bk)$ in products of the $c_a$, a product contributes to the component at $\bm r$ only if it
contains at least $|r_a|$ factors $c_a$ in each direction, since $\sum_\bk e^{ik_ar_a}\cos^mk_a=0$ for $m<|r_a|$.
At Manhattan distance $\ell=\sum_a|r_a|$, the leading term thus carries $\ell$ coefficients $O(d^{-1/2})$ in directions fixed by $\bm r$,
so that $G^{(0)}_{\alpha\beta}(\bm r)=O(d^{-\ell/2})$ for all flavors, exactly as in DMFT.
The signs $s_a$ in $\eta_\bk$ can only produce additional cancellations, in particular
$G^{(0)}_{sd}(\bm0)=0$ by d-wave odd $\eta$-parity ($\eta_\bk \to - \eta_\bk$).
With these two ingredients the skeleton power counting is unchanged: a non-local self-energy
$\Sigma_{ij}$ at distance $\ell$ needs at least three lines between $i$ and $j$ and is
$O(d^{-3\ell/2})$; its contribution to a local quantity, summed over the $O(d^\ell)$ sites at that
distance and closed by one more line, is $O(d^{-\ell})$ and vanishes at $d=\infty$. The same
counting makes the irreducible two-particle vertex local, and d-wave odd $\eta$-parity makes the local $s$--$d$
components of the self-energy vanish, so that the two-envelope problem closes with two flavor-diagonal Weiss
fields $\Gs$ and $\Gd$.

\paragraph{Cluster configurations.}
The local problem has 16 Grassmann numbers $(\phi_m$, $\bp_m$) for the eight modes $m=(\sigma\alpha\rho)$ 
(2 spins $\times$ 2 flavors $\times$ 2 particle/hole indices), 
ordered canonically as: $\up s+,\dn s+,\dn s-,\up s-,\up d+,\dn d+,\dn d-,\up d-$. For a set $\mathcal Q$ of modes
(a configuration), we define the elementary cluster operator 
$\bar T_{\mathcal Q} =\prod_{m\in\mathcal Q} \bp_m$ as the product of
four $\bp_m$ in canonical order, and its conjugate $T_{\mathcal Q}$, 
as the product of the $\phi_m$ in the reverse order. 
In Grassmann form ($\psi^\dagger_{j\sigma\alpha\rho}\to\bp_{j\sigma\alpha\rho}$, 
$\psi_{j\sigma\alpha\rho}\to\phi_{j\sigma\alpha\rho}$), thus the s-wave quartet is $\bar T_s=\bar
T_{\mathcal Q_s}$, with $\mathcal Q_s=\{\up s+,\dn s+,\dn s-,\up s-\}$ the set of the
four $s$ modes. Similarly, the completed d-wave cluster~(\ref{S-eq:Tdprime}) is a sum over eight configurations, 
each made of two $s$ and two $d$ modes, that we write:
\begin{equation}
\bar T'_d=\sum_{\mathcal Q}c_{\mathcal Q}\,\bar T_{\mathcal Q},
\end{equation}
with the coefficients of Table~\ref{S-tab:te-config}; $T_s$ and $T'_d$ are the same expressions with
$\bar T_{\mathcal Q}\to T_{\mathcal Q}$. The four products of $A_j$ and $B_j$ give the first two
rows of the table. $(P^0_j)^2$ is twice the sum of the six products of two of its four terms, each
with weight
$2\times(-\frac14)=-\frac12$: they give the last two rows and add to the second row. 
The coefficients include the signs of the reordering into canonical order.
\begin{table}[h]
\centering\small
\begin{tabular}{llc}
\hline
configurations $\mathcal Q$ & origin & $c_{\mathcal Q}$ \\
\hline
$[\up s+\,\up s-\,|\,\dn d+\,\dn d-]$,\ \ $[\dn s+\,\dn s-\,|\,\up d+\,\up d-]$ & $A_jB_j$ & 1\\
$[\up s+\,\dn s-\,|\,\dn d+\,\up d-]$,\ \ $[\dn s+\,\up s-\,|\,\up d+\,\dn d-]$ & $A_jB_j$ and $(P^0_j)^2$ & $-\frac32$ \\
$[\up s+\,\up s-\,|\,\up d+\,\up d-]$,\ \ $[\dn s+\,\dn s-\,|\,\dn d+\,\dn d-]$ & $(P^0_j)^2$, one spin & -$\frac12$\\
$[\up s+\,\dn s+\,|\,\dn d-\,\up d-]$,\ \ $[\dn s-\,\up s-\,|\,\up d+\,\dn d+]$ & $(P^0_j)^2$, $s$ and $d$ with opposite $\rho$ & $-\frac12$ \\
\hline
\end{tabular}
\caption{Configurations and weights $c_{\mathcal Q}$ of the completed d-wave cluster, 
$\bar T'_d=\sum_{\mathcal Q}c_{\mathcal Q}\bar T_{\mathcal Q}$, with the modes of each configuration
in canonical order. The two configurations of a row are complementary.}
\label{S-tab:te-config}
\end{table}

In order to compute expectation values of the coupled-cluster state in the cavity approach, we need
to evaluate the exponential of the local cluster operators, expanded in Taylor series. 
This can be performed by leveraging several properties of Grassmann numbers.
First and obviously, any product of elementary cluster operators vanishes as soon as two of them share a mode, 
since $\bp_m^2=0$. Let us define the full set of all eight modes:
\begin{equation}
\mathcal Q_{sd}=\{\up s+,\dn s+,\dn s-,\up s-,\up d+,\dn d+,\dn d-,\up d-\}
\end{equation}
Two properties deriving from Table~\ref{S-tab:te-config} will be used throughout.

(i) \emph{Closure.} The complement $\mathcal Q_{sd}\setminus\mathcal Q$ of each configuration (the
four modes that $\mathcal Q$ does not contain) is again a configuration of $\bar T'_d$, given in the
same row of Table~\ref{S-tab:te-config}, and it has the same coefficient, $c_{\mathcal
Q_{sd}\setminus\mathcal Q}=c_{\mathcal Q}$. In the square $(\bar T'_d)^2=\sum_{\mathcal Q,\mathcal
Q'}c_{\mathcal Q}c_{\mathcal Q'}\bar T_{\mathcal Q}\bar T_{\mathcal Q'}$, two configurations of four
modes each contribute only if they are disjoint, i.e.\ complementary, and for the eight
configurations of Table~\ref{S-tab:te-config} the reordering gives no sign, $\bar T_{\mathcal Q}\bar T_{\mathcal
Q_{sd}\setminus\mathcal Q}=\bar T_{\mathcal Q_{sd}}$. Hence
\begin{equation}
(\bar T'_d)^2=\sum_{\mathcal Q}c_{\mathcal Q}\,c_{\mathcal Q_{sd}\setminus\mathcal Q}\,
\bar T_{\mathcal Q_{sd}}=\sum_{\mathcal Q}c_{\mathcal Q}^2\,\bar T_{\mathcal Q_{sd}}
=\tfrac{15}2\,\bar T_{\mathcal Q_{sd}},\qquad 
\sum_{\mathcal Q}c_{\mathcal Q}^2=2\big(1+\tfrac94+\tfrac14+\tfrac14\big)=\tfrac{15}2 .
\label{S-eq:Tdprime2}
\end{equation}

(ii) \emph{Truncation.} $T_s$ contains the four $s$ modes and every configuration of $T'_d$ contains
two of them, so that $T_sT'_d=0$; for the same reason $(T_s)^2=0$, and $(T'_d)^3=0$, since three
disjoint configurations would require twelve modes. The exponential of the clusters thus stops at
$\frac12(T'_d)^2$, and the local weight is a finite sum over $11\times11$ configurations:
\begin{equation}
e^{-g_s(T_s+\bar T_s)-g_d(T'_d+\bar T'_d)}=\Big(\sum_{\mathcal Q}\omega_{\mathcal Q}\,T_{\mathcal Q}\Big)\Big(\sum_{\mathcal Q'}\omega_{\mathcal Q'}\,\bar T_{\mathcal Q'}\Big),\qquad
\begin{aligned}&\omega_\varnothing=1,\quad \omega_{\mathcal Q_s}=-g_s,\\ &\omega_{\mathcal Q}=-g_d\,c_{\mathcal Q},\quad \omega_{\mathcal Q_{sd}}=\tfrac{15}4,\end{aligned}
\label{S-eq:te-configs}
\end{equation}
where $T_\varnothing= 1$, and
${\mathcal Q}$ sums over $\varnothing$, $\mathcal Q_s$, 
$\mathcal Q_{sd}$, and the eight configurations of Table~\ref{S-tab:te-config} with weights $\omega_{\mathcal Q} = -g_d c_{\mathcal Q}$. 
We obtained $\omega_{\mathcal Q_{sd}}=\frac12\cdot\frac{15}2$ from Eq.~(\ref{S-eq:Tdprime2}) for
$\frac12(T'_d)^2$ (using $g_d^2=1$).

\paragraph{Gaussian representation.}
We write $\xi_\bk=\en_\bk-\mu$, with chemical potential $\mu$, not necessarily at particle-hole
symmetry here. The particle/hole index of a momentum is 
$\rho_\bk={\rm sgn}\,\xi_\bk$, and $b_{\bk\sigma}=c_{\bk\sigma}$ for $\xi_\bk>0$,
$b_{\bk\sigma}=c^\dagger_{\bk\sigma}$ for $\xi_\bk<0$, so that $\ket F$ is the vacuum of the $b$'s
and the envelope fields $\psi^\dagger_{j\sigma\alpha\rho}$ of Eq.~(\ref{S-eq:generalenvelope}) are
linear combinations of the $b^\dagger_{\bk\sigma}$. In the norm $\langle\Psi|\Psi\rangle=\bra F
e^{-\sum_j\mathcal T_j}e^{-\sum_j\mathcal T^\dagger_j}\ket F$, with $\mathcal
T^\dagger_j=g_sT^\dagger_{s,j}+g_dT'^\dagger_{d,j}$, all annihilation operators stand to the left of
all creation operators. Wick's theorem in the Fermi sea therefore turns the norm into a Gaussian
Grassmann average over the local fields, with the covariance of $\ket F$:
\begin{align}
\langle\Psi|\Psi\rangle&=\Big\langle e^{-\sum_j(\mathcal T_j+\bar{\mathcal T}_j)}\Big\rangle_0,\nonumber\\
\langle\phi_{j\sigma\alpha\rho}\bp_{j'\sigma'\beta\rho'}\rangle_0&=\bra F\psi_{j\sigma\alpha\rho}\psi^\dagger_{j'\sigma'\beta\rho'}\ket F
=\delta_{\sigma\sigma'}\delta_{\rho\rho'}\,G^{(0)}_{\alpha\beta}(\br_j-\br_{j'}),
\label{S-eq:te-norm}
\end{align}
where $\mathcal T_j$ and $\bar{\mathcal T}_j$ are the Grassmann forms of the clusters and $\hat G^{(0)}$
is the bare propagator, with particle/hole index $\rho$. At each momentum both flavors are built from the single operator
$b_{\bk\sigma}$, so that $\hat G^{(0)}(\bk)$ is the rank-one matrix of elements $F_\alpha(\bk)F_\beta(\bk)$ in flavor space and has no inverse: the Gaussian
measure~(\ref{S-eq:te-norm}) cannot be written as $e^{-\bp[\hat G^{(0)}]^{-1}\phi}$, but this is not needed. Wick's theorem only involves the
covariance $\hat G^{(0)}$, and all Dyson equations below are used in the form $\hat G(\bk)=\hat G^{(0)}(\bk)+\hat G^{(0)}(\bk)\hat\Sigma\hat G(\bk)$, which requires no inverse of
$\hat G^{(0)}(\bk)$. The cluster weight $\mathcal T_j+\bar{\mathcal T}_j$ is the only non-Gaussian factor; it is local and depends on the fields $\phi$
alone. As in DMFT, the locality of the static self-energy (see the locality paragraph above) then reduces the theory to a local problem for these
fields, with a Gaussian Weiss measure.

\paragraph{Lattice propagators.}
The self-energy of the envelope fermions is local, flavor-diagonal by d-wave parity, diagonal in
spin and particle/hole index by spin and charge conservation. It depends on flavor and particle/hole index, $\Sigma_{\alpha\rho}$, 
but $\Sigma_{\alpha+}=\Sigma_{\alpha-}\equiv\Sigma_\alpha$ at particle-hole symmetry.
At a given momentum, all envelope
fields are built from the same operator $b_{\bk\sigma}$, which is itself the field with the flat
envelope $F_0(\bk)=1$. The bare propagator of the fields
$(b_{\bk\sigma},\phi_{\bk\sigma s},\phi_{\bk\sigma d})$ is therefore the rank-one matrix
$F_\alpha(\bk)F_\beta(\bk)$, with $\alpha,\beta\in\{0,s,d\}$. The self-energy acts on the $s$ and $d$
fields only, and the Dyson series is geometric. A momentum $\bk$ sees the self-energies of its own particle/hole index, $\rho_\bk={\rm sgn}\,\xi_\bk$.
Since $\Sigma_{\alpha\rho}<0$ (see below), we obtain the static lattice propagators:
\begin{equation}
G_{\alpha\beta}(\bk)=\langle\phi_{\bk\sigma\alpha}\bp_{\bk\sigma\beta}\rangle
=\frac{F_\alpha(\bk) F_\beta(\bk)}{\mathcal D_\bk},\qquad
\langle b_{\bk\sigma}\bp_{\bk\sigma\alpha}\rangle=\frac{F_\alpha(\bk)}{\mathcal D_\bk},\qquad
\langle b_{\bk\sigma}\bar b_{\bk\sigma}\rangle=\frac1{\mathcal D_\bk}=1-n_\bk,
\label{S-eq:Gab2}
\end{equation}
with $\mathcal D_\bk=1+|\Sigma_{s\rho_\bk}|F_s(\bk)^2+|\Sigma_{d\rho_\bk}|F_d(\bk)^2$, 
which depends on the particle/hole index only through $\rho_\bk$.
At particle-hole symmetry, $\mathcal D_\bk=1+|\Sigma_s|F_s^2+|\Sigma_d|F_d^2$.
Here, $n_\bk$ is the occupation of the mode $b_{\bk\sigma}$, which
splits into flavor occupations:
\begin{equation}
n_\bk=n_s(\bk)+n_d(\bk),\qquad n_\alpha(\bk)=\frac{|\Sigma_{\alpha\rho_\bk}|F_\alpha(\bk)^2}{\mathcal D_\bk},\qquad
\mathcal D_\bk=1+f_{s\rho_\bk}(|\xi_\bk|)^2+f_{d\rho_\bk}(|\xi_\bk|)^2\eta_\bk^2,
\label{S-eq:odds}
\end{equation}
where we defined the rescaled envelopes $f_{s\rho}(|\xi_\bk|)^2=|\Sigma_{s\rho}|F_s(\bk)^2$ 
and $f_{d\rho}(|\xi_\bk|)^2\eta_\bk^2=|\Sigma_{d\rho}|F_d(\bk)^2$, for $\rho_\bk=\rho$.
The coupled cluster state is fully determined by the choice of these two envelopes (and also
by the signs $g_s$ and $g_d$ in front of the cluster operators). In the main text, we will
focus on a simple exponential shape of the rescaled envelopes:
\begin{equation}
f_s(\bk) = r_s e^{-|\en_\bk|/2T^*_s},\qquad
f_d(\bk) = r_d e^{-|\en_\bk|/2T^*_d},
\label{S-eq:pt}
\end{equation}
with only four independent parameters, the effective (pseudogap) temperatures $T^*_s$ and $T^*_d$,
and the amplitudes $r_s$ and $r_d$.
The momentum distribution depends both on $\en_\bk$ and $\eta_\bk$, which is a more versatile
parametrization than the sole dependence in $\en_\bk$ of the single envelope coupled cluster 
(and of single-site DMFT).
With the signed amplitudes $\nu_\alpha(\bk)={\rm sgn}[F_\alpha(\bk)]\sqrt{n_\alpha(\bk)}$ and 
$\mu_\alpha(\bk)={\rm sgn}[F_\alpha(\bk)]\sqrt{n_\alpha(\bk)[1-n(\bk)]}$, the lattice propagators read:
\begin{equation}
G_{\alpha\beta}(\bk)=\frac{\nu_\alpha(\bk)\nu_\beta(\bk)}{\sqrt{|\Sigma_{\alpha\rho_\bk}\Sigma_{\beta\rho_\bk}|}},\qquad
\langle b_{\bk\sigma}\bp_{\bk\sigma\alpha}\rangle=\frac{\mu_\alpha(\bk)}{\sqrt{|\Sigma_{\alpha\rho_\bk}|}} .
\label{S-eq:te-factorized}
\end{equation}
The second expression is the mixed propagator, which connects the physical field to the cluster field.

\paragraph{Local observables.}
At $d=\infty$, the cavity construction reduces the theory to a single site, with the weight~(\ref{S-eq:te-configs}) 
and the Gaussian measure $\langle\phi_m\bp_{m'}\rangle_W=\mathcal G_m\delta_{mm'}$, where the Weiss field 
$\mathcal G_m=\mathcal G_{\alpha\rho}$ depends on the flavor and particle/hole index of the mode $m$ (assuming spin symmetry is obeyed). 
The nested contraction gives $\langle
T_{\mathcal Q}\bar T_{\mathcal Q'}\rangle_W=\delta_{\mathcal Q\mathcal Q'}\mathcal G^{\mathcal Q}$,
with $\mathcal G^{\mathcal Q}=\prod_{m\in\mathcal Q}\mathcal G_m$.
For any product $O$ of local fields,
\begin{equation}
\langle O\rangle_{\rm loc}=\frac1{\mathcal Z}\sum_{\mathcal Q,\mathcal Q'}\omega_{\mathcal Q}\,\omega_{\mathcal Q'}\,\langle O\,T_{\mathcal Q}\bar T_{\mathcal Q'}\rangle_W ,
\label{S-eq:te-rulelocal}
\end{equation}
and a Gaussian average is non-zero only if every mode appears exactly once as $\phi$ and once as $\bp$. This is the only rule needed below; the signs
follow from the reordering into canonical order.

\paragraph{Normalization.}
The norm of the coupled cluster state is obtained by setting $O=1$, so that only $\mathcal
Q=\mathcal Q'$ contributes, and thus $\mathcal Z=\sum_{\mathcal Q}(\omega_{\mathcal Q})^2\mathcal
G^{\mathcal Q}$. We allow four Weiss fields
$\mathcal G_{s\pm}$, $\mathcal G_{d\pm}$, as needed at finite doping, and define the short-hands:
\begin{equation}
x_0=\mathcal G_{s+}\mathcal G_{s-},\qquad x_+=\mathcal G_{s-}\mathcal G_{d+},\qquad 
x_-=\mathcal G_{s+}\mathcal G_{d-}.
\label{S-eq:apm}
\end{equation}
Since $\mathcal G^{\mathcal Q_s}=x_0^2$ and $\mathcal G^{\mathcal Q_{sd}}=x_+^2x_-^2$, we readily get
from the amplitudes of Table~\ref{S-tab:te-config}:
\begin{equation}
\mathcal Z=1+x_0^2+7\,x_+x_-+\tfrac14\big(x_+^2+x_-^2\big)+\big(\tfrac{15}4\big)^2x_+^2x_-^2=x_0^2+\big(1+\tfrac{15}4x_+x_-\big)^2+\tfrac14(x_+-x_-)^2 .
\label{S-eq:Zdoped}
\end{equation}
The result does not depend on the signs ($g_s$,$g_d$) of the cluster operators, which enter squared. 
\paragraph{Propagators and self-energies.}
For $O=\phi_m\bp_m$, the mode $m=(\sigma\alpha\rho)$ must be absent from $\mathcal Q$ and $\mathcal Q'$, so that
$G^{\rm loc}_{\alpha\rho}=\langle\phi_m\bp_m\rangle_{\rm loc}=\mathcal G_{\alpha\rho}\mathcal
Z_{\alpha\rho}/\mathcal Z$, with $\mathcal Z_{\alpha\rho}$ the weight of the configurations 
in which the mode $m$ is absent (we do not write the index $\sigma$ due to spin symmetry):
\begin{align}
\mathcal Z_{s+}&=1+\tfrac14x_+^2+\tfrac72x_+x_-,& \mathcal Z_{s-}&=1+\tfrac14x_-^2+\tfrac72x_+x_-,\nonumber\\
\mathcal Z_{d+}&=1+x_0^2+\tfrac14x_-^2+\tfrac72x_+x_-,& \mathcal Z_{d-}&=1+x_0^2+\tfrac14x_+^2+\tfrac72x_+x_-.
\label{S-eq:te-Zi}
\end{align}
The self-energies are $\Sigma_{\alpha\rho}=\mathcal G_{\alpha\rho}^{-1}-1/G^{\rm
loc}_{\alpha\rho}=-\mathcal G_{\alpha\rho}^{-1}(\mathcal Z-\mathcal Z_{\alpha\rho})/\mathcal
Z_{\alpha\rho}<0$, which we can rewrite as 
the occupation probability of the mode:
\begin{equation}
|\Sigma_{\alpha\rho}|\,G^{\rm loc}_{\alpha\rho}=1-\frac{\mathcal Z_{\alpha\rho}}{\mathcal Z}.
\label{S-eq:te-z}
\end{equation}
At particle-hole symmetry, $\mathcal G_{\alpha\pm}=\mathcal G_\alpha$, so that $x_0=\Gs^2$, $x_\pm=\Gs\Gd$, and with
$x\equiv\Gs^2\Gd^2$, we get the explicit expressions for the static propagators and
self-energies:
\begin{align}
\mathcal Z&=\Gs^4+\big(1+\tfrac{15}{4}x\big)^2,\qquad G^{\rm loc}_s=\frac{\Gs\big(1+\frac{15}{4}x\big)}{\mathcal Z},\qquad G^{\rm loc}_d=\frac{\Gd\big(1+\Gs^4+\frac{15}{4}x\big)}{\mathcal Z},\\
\Sigma_s&=-\frac{\Gs^4+\frac{15}{4}x\big(1+\frac{15}{4}x\big)}{\Gs\big(1+\frac{15}{4}x\big)},\qquad\Sigma_d=-\frac{\frac{15}{4}x\big(1+\frac{15}{4}x\big)}{\Gd\big(1+\Gs^4+\frac{15}{4}x\big)}.
\label{S-eq:Sigma2}
\end{align}
These static local propagators and self-energies are independent of the signs ($g_s$,$g_d$) in the
coupled-cluster ansatz.
For $\Gd=0$, one recovers $\mathcal Z=1+\Gs^4$ and $\Sigma_s=-\Gs^3$, the single-envelope result of
Sec.~\ref{S-sec:structurefactors}.

\paragraph{Self-consistency.}
From Ref.~\cite{CCLargeD}, the static local propagator of the impurity problem must equal the local component of 
the static lattice propagator~(\ref{S-eq:Gab2}),
$G^{\rm loc}_{\alpha\rho}=N^{-1}\sum_\bk\theta(\rho\xi_\bk)G_{\alpha\alpha}(\bk)$. Multiplying by $|\Sigma_{\alpha\rho}|$, 
and using Eq.~(\ref{S-eq:te-z}), this reads
\begin{equation}
1-\frac{\mathcal Z_{\alpha\rho}}{\mathcal Z}
=\frac1N\sum_\bk\theta(\rho\xi_\bk)\,n_\alpha(\bk)
\equiv \overline{n_\alpha}_{\rho} ,\qquad
\alpha=s,d,\quad\rho=\pm,
\label{S-eq:selfdoped}
\end{equation}
i.e.\ the local occupation of each mode equals the average lattice occupation of its flavor and particle/hole index. 
To solve the self-consistency condition, we use Eq.~(\ref{S-eq:Sigma2}) for the cavity self-energies
$\Sigma_{\alpha\rho}$ and Eq.~(\ref{S-eq:odds}) for the occupation functions $n_\alpha(\bk)$, which provides 
a closed system of equations for the Weiss fields $\mathcal G_{\alpha\rho}$, 
once the reduced envelopes are set in Eq.~(\ref{S-eq:odds}). The self-consistency equations
are independent of the signs ($g_s$,$g_d$) in the coupled-cluster state.
We note that a solution must obey
\begin{equation}
\overline{n_s}_{+}+\overline{n_d}_{+}=\overline{n_s}_{-}+\overline{n_d}_{-},
\label{S-eq:numbercons}
\end{equation}
by conservation of the particle number in the coupled cluster wave function: 
the number of electrons excited above the Fermi level equals the number of holes below it. 
At half-filling, it just holds automatically by particle-hole symmetry, as
$\overline{n_\alpha}_{+}=\overline{n_\alpha}_{-}\equiv\overline{n_\alpha}$.
In the large dimension limit, we compute the momentum averages (here for $\rho=+$) as:
\begin{equation}
\overline {n_\alpha}=\frac1N\sum_{\bk}\theta(\en_\bk)n_\alpha(\en_\bk,\eta_\bk)
=\iint_{\en>0}d\en\,d\eta\,\rho_s(\en)\rho_d(\eta)\,n_\alpha(\en,\eta),
\label{S-eq:BZavg}
\end{equation}
using the result of Sec.~\ref{S-sec:dwaveenv} that $\en_\bk$ and $\eta_\bk$ are independent, with
probability densities~(\ref{S-eq:rhosd}). Inverting Eq.~(\ref{S-eq:Sigma2}), we find the Weiss fields
in terms of the average occupations, which is an equivalent way to formulate the self-consistency:
\begin{equation}
\Gs^4=\frac{\big(\overline{n_s}-\overline{n_d}\big)\big(1-\overline{n_s}+\overline{n_d}\big)}{\big(1-\overline{n_s}\big)^2},\qquad
\Gd^2=\frac{4}{15\,\Gs^2}
\frac{\overline{n_d}}{1-\overline{n_s}}.
\label{S-eq:Weiss2}
\end{equation}
This shows that a solution does not exist if $\overline{n_s}<\overline{n_d}$, which defines the excluded region 
of the phase diagrams.
This reflects a built-in property of the two-envelope state. While $s$-flavour excitations can be
made without accompanying $d$-flavour ones, the excitation of a $d$-flavour particle-hole pair is
always accompanied by an $s$-flavour pair that is excited at the same time. Thus there are always at
least as many $s$-particle-hole pairs as there are $d$-ones.

\subsection{Two-envelope bubbles}\label{S-sec:te-bubbles}
\paragraph{Order parameters.}
We aim to compute the structure factors associated to the most prominent instabilities.
At half filling, the density waves become unstable at the nesting vector $\bq=\bpi$, and pairing at $\bq=\bm0$. We thus consider the 
set of order parameters
\begin{equation}
O_{\bpi}=\sum_{\bk\sigma}\epsilon_\sigma\,g(\bk)\,c^\dagger_{\bk+\bpi\,\sigma}c_{\bk\sigma},\qquad
\Delta_{\bm0}=\sum_\bk g(\bk)\,c_{-\bk\dn}c_{\bk\up},
\label{S-eq:te-orders}
\end{equation}
with $\epsilon_\sigma=1$ (charge) or $\epsilon_\sigma=\sigma$ (spin), and a form factor $g(\bk)=p(\en_\bk)$ (s-wave) or $g(\bk)=p(\en_\bk)\,\eta_\bk$
(d-wave). The parity $P=p(-\en)/p(\en)=\pm1$ distinguishes energy-even from energy-odd form factors. This gives the twelve channels of
Table~\ref{S-tab:te-channels}.
\begin{table}[h]
\centering\small
\begin{tabular}{lll}
\hline
channel & $P=+1$ & $P=-1$\\
\hline
charge, s-wave, $\bpi$ & CDW & s-wave charge current\\
spin, s-wave, $\bpi$ & N\'eel & s-wave spin current\\
pairing, s-wave, $\bm0$ & s-wave & s$_\pm$-wave\\
charge, d-wave, $\bpi$ & DDW (orbital currents) & d-wave CDW\\
spin, d-wave, $\bpi$ & d-wave spin current & d-wave SDW\\
pairing, d-wave, $\bm0$ & d-wave & energy-odd d-wave\\
\hline
\end{tabular}
\caption{The order parameters~(\ref{S-eq:te-orders}), classified by their spin structure, form factor and wavevector, and by the parity $P$ of their
form factor under $\en_\bk\to-\en_\bk$.}
\label{S-tab:te-channels}
\end{table}

\paragraph{Cluster pairs and envelope operators.}
As in Sec.~\ref{S-sec:local}, the local two-point correlators are written in terms of pairs of
envelope fields. In the cavity used to compute the local susceptibilities, we can omit the spatial index
of the pairs. With now two cluster envelopes $(s,d)$, an internal pair within the cluster 
carries two envelope indices. We write $P^{\rho\rho'}_{\sigma,\alpha\beta}$ for the normal pairs of the
cluster, given by Eq.~(\ref{S-eq:Pab}), with the envelope $\alpha,\beta$ restricted to the values $(s,d)$
of the s-wave and d-wave envelopes on the legs with particle/hole indices $\rho$ and $\rho'$ respectively
(e.g.\ $P^{+-}_{\sigma,sd}=\bp_{\sigma s+}\bp_{\sigma d-}$). 
The external flavors, such as the physical flat envelope with $\alpha=0$ or 
the form-factor envelope $\alpha=p$ are treated separately, as in Sec.~\ref{S-sec:structurefactors}.
Similarly, the anomalous pairs of the cluster read $\tilde P^{\rho\rho'}_{\alpha\beta}$, given 
by Eq.~(\ref{S-eq:pppairsG}) with now $\alpha,\beta\in(s,d)$. 
Inspired by the treatment of particle/hole index in Sec.~\ref{S-sec:bubbles}, we lump the envelope indices
of the two legs into a single envelope index $e=\alpha\beta$, which takes the four values $ss,dd,sd,ds$.
We define similarly $4\times4$ operators acting on the envelope indices: the
projectors $\hat\Pi^{\rm e}_+={\rm diag}(1,1,0,0)$ and $\hat\Pi^{\rm e}_-={\rm diag}(0,0,1,1)$,
and the exchange operator $\hat X^{\rm e}$ of the flavors of the two legs, 
$\hat X^{\rm e}|\alpha\beta\rangle=|\beta\alpha\rangle$, which, exactly like
Eq.~(\ref{S-eq:projop}), reads in matrix form:
\begin{gather}
\hat X^{\rm e}=\begin{pmatrix}1&0&0&0\\0&1&0&0\\0&0&0&1\\0&0&1&0\end{pmatrix}.\qquad
\label{S-eq:Xe}
\end{gather}
The label ${\rm e}$ (envelope) distinguishes these operators from those with the label ${\rm f}$ (flavor) 
in Sec.~\ref{S-sec:ladders}, which separate the external physical pairs from the cluster pairs. 
The complete set of two-particle matrices acts on the spin, particle/hole and envelope indices, 
giving $2\times4\times4=32$ normal pairs and $4\times4=16$ anomalous pairs, which make up, with the
conjugates of the latter, a total of 64 local cluster pairs. 

\paragraph{Lattice bubbles.}
As in Sec.~\ref{S-sec:bubbles}, the bubbles are obtained as disconnected correlation functions~(\ref{S-eq:signrule})--(\ref{S-eq:signrulepp}), 
now including the $(s,d)$ channels in the envelope indices,
carried along, and from the Fourier transform~(\ref{S-eq:chi0q}). Since the lattice propagators~(\ref{S-eq:Gab2}) are not diagonal in flavor, the
propagator that joins two legs of flavors $\alpha$ and $\alpha'$ is $G_{\alpha\alpha'}(\bk)$, and the cluster and mixed bubbles read:
\begin{align}
[\chi^0_{\mathrm{cluster},\bq}]^{\rho\rho',\rho'\rho}_{\sigma\alpha\beta,\sigma\alpha'\beta'}
&=-\rho\rho'\,A^{\rho\rho'}_{\alpha\beta,\beta'\alpha'}(\bq),&
[\chi^0_{\mathrm{mix},\bq}]^{\rho\rho',\rho'\rho}_{\sigma0,\sigma\alpha'\beta'}
&=-\rho\rho'\,K^{\rho\rho'}_{\beta'\alpha'}(\bq),\nonumber\\
[\tilde\chi^0_{\mathrm{cluster},\bq}]^{\rho\rho',\rho\rho'}_{\alpha\beta,\alpha'\beta'}
&=+\rho\rho'\,A^{\rho\rho'}_{\alpha\beta,\alpha'\beta'}(\bq),&
[\tilde\chi^0_{\mathrm{mix},\bq}]^{\rho\rho',\rho\rho'}_{0p,\alpha'\beta'}
&=+\rho\rho'\,K^{\rho\rho'}_{\alpha'\beta'}(\bq),
\label{S-eq:te-bubbles}
\end{align}
where, at particle-hole symmetry and from the full propagators~(\ref{S-eq:te-factorized}), the cluster
bubbles and the mixing bubbles read:
\begin{eqnarray}
A^{\rho\rho'}_{\alpha\beta,\alpha'\beta'}(\bq)
&=&\frac1N\sum_\bk\theta(\rho\en_\bk)\,\theta(\rho'\en_{\bk+\bq})\,G_{\alpha\alpha'}(\bk)\,G_{\beta\beta'}(\bk+\bq),
\label{S-eq:te-B}\\
K^{\rho\rho'}_{\alpha\beta}(\bq)
&=&\frac1N\sum_\bk\theta(\rho\en_\bk)\,\theta(\rho'\en_{\bk+\bq})\,g(\bk)\,
\frac{\mu_\alpha(\bk)\,\mu_\beta(\bk+\bq)}{\sqrt{|\Sigma_\alpha\Sigma_\beta|}},
\label{S-eq:te-w}
\end{eqnarray}
with $g(\bk)$ the form factor of the order parameter~(\ref{S-eq:te-orders}) ($g=1$ for the density).

\subsection{Two-envelope irreducible vertices}\label{S-sec:te-vertices}
We now compute the local bubbles $\hat\chi^0_{\rm loc}$ and, in the cavity, the local correlators $\hat\chi_{\rm loc}$ of the cluster pairs,
and hence the irreducible vertex $\hat\Gamma=[\hat\chi^0_{\rm loc}]^{-1}-\hat\chi_{\rm loc}^{-1}$, as in Sec.~\ref{S-sec:local}.

\paragraph{Local bubbles.}
By Eq.~(\ref{S-eq:chiloc}), the local bubble is the momentum average of the cluster bubble~(\ref{S-eq:te-bubbles}). The average over $\bq$
factorizes the tensor~(\ref{S-eq:te-B}) into two local propagators:
\begin{equation}
\frac1N\sum_\bq A^{\rho\rho'}_{\alpha\beta,\alpha'\beta'}(\bq)=\Big[\frac1N\sum_\bk\theta(\rho\en_\bk)\,G_{\alpha\alpha'}(\bk)\Big]
\Big[\frac1N\sum_\bk\theta(\rho'\en_\bk)\,G_{\beta\beta'}(\bk)\Big]=\delta_{\alpha\alpha'}\delta_{\beta\beta'}\,G^{\rm loc}_\alpha G^{\rm loc}_\beta,
\label{S-eq:te-Aavg}
\end{equation}
by the self-consistency condition~(\ref{S-eq:selfdoped}), since the momentum average of $G_{sd}(\bk)$
vanishes by d-wave odd $\eta$-parity, and since at half filling the local propagators $G^{\rm loc}_s$ 
and $G^{\rm loc}_d$ of Eq.~(\ref{S-eq:Sigma2}) do not depend on the particle/hole index. Thus the
local bubble can be expressed via the diagonal matrix 
$\hat\chi^{0{\rm e}}={\rm diag}\big((G^{\rm loc}_s)^2,(G^{\rm loc}_d)^2,G^{\rm loc}_sG^{\rm
loc}_d,G^{\rm loc}_sG^{\rm loc}_d\big)$:
\begin{equation}
\hat\chi^0_{\rm loc}=-\hat{\mathbb I}^{\rm s}\otimes\big[\hat X^{\rm ph}\hat\Pi^{\rm ph}_+-\hat X^{\rm ph}\hat\Pi^{\rm ph}_-\big]\otimes\hat X^{\rm e}\hat\chi^{0{\rm e}},\qquad
\hat{\tilde\chi}^0_{\rm loc}=\big[\hat\Pi^{\rm ph}_+-\hat\Pi^{\rm ph}_-\big]\otimes\hat\chi^{0{\rm e}}.
\label{S-eq:te-locbubbles}
\end{equation}
Each local bubble is thus the product of two local propagators, with the signs and the Kronecker deltas of
Eqs.~(\ref{S-eq:signrule})--(\ref{S-eq:signrulepp}) enforced by the projectors $\hat \Pi$ and the exchange
operators $\hat X$.

\paragraph{Local susceptibilities.}
The local correlators $\hat\chi_{\rm loc}$ and $\hat{\tilde\chi}_{\rm loc}$ are defined as in Eq.~(\ref{S-eq:chiconn}), 
now with the envelope indices taking the values $s,d$. They are obtained as expectation values~(\ref{S-eq:te-rulelocal}) in the cavity construction 
by expanding the local action into the weights~(\ref{S-eq:te-configs}). At half filling, they are needed only on the normal pairs of
$\hat\Pi^{\rm ph}_-$ and the anomalous pairs of $\hat\Pi^{\rm ph}_+$ (see Sec.~\ref{S-sec:te-response}). As the
local bubbles~(\ref{S-eq:te-locbubbles}), they are products of operators on the spin, particle/hole and envelope indices:
\begin{align}
\mathcal Z\,\hat\chi_{\rm loc}\hat\Pi^{\rm ph}_-&=\hat{\mathbb I}^{\rm s}\otimes\hat X^{\rm ph}\hat\Pi^{\rm ph}_-\otimes\hat X^{\rm e}\hat\chi_1
+\hat\tau^{\rm s}_x\otimes\hat\Pi^{\rm ph}_-\otimes\hat X^{\rm e}\hat\chi_2
+\hat{\mathbb I}^{\rm s}\otimes\hat\Pi^{\rm ph}_-\otimes\hat X^{\rm e}\hat\chi_3
+\hat\tau^{\rm s}_x\otimes\hat X^{\rm ph}\hat\Pi^{\rm ph}_-\otimes\hat X^{\rm e}\hat\chi_4,\nonumber\\
\mathcal Z\,\hat{\tilde\chi}_{\rm loc}\hat\Pi^{\rm ph}_+&=\hat\Pi^{\rm ph}_+\otimes \hat{\tilde\chi}_1+\hat F^{\rm ph}\hat\Pi^{\rm ph}_+\otimes \hat{\tilde\chi}_2 .
\label{S-eq:te-blocks}
\end{align}
with the pair correlators:
\begin{align}
[\chi_1]_{\alpha\beta,\alpha'\beta'}&=\mathcal Z\,\langle P^{+-}_{\up,\alpha\beta}
P^{+-\dagger}_{\up,\alpha'\beta'}\rangle_c,&[\chi_2]_{\alpha\beta,\alpha'\beta'}&=\mathcal
Z\,\langle P^{+-}_{\up,\alpha\beta} P^{-+\dagger}_{\dn,\alpha'\beta'}\rangle_c,&
[\chi_3]_{\alpha\beta,\alpha'\beta'}&=\mathcal Z\,\langle P^{+-}_{\up,\alpha\beta}
P^{-+\dagger}_{\up,\alpha'\beta'}\rangle_c,\\
[\chi_4]_{\alpha\beta,\alpha'\beta'}&=\mathcal Z\,\langle P^{+-}_{\up,\alpha\beta} P^{+-\dagger}_{\dn,\alpha'\beta'}\rangle_c,
&[\tilde\chi_1]_{\alpha\beta,\alpha'\beta'}&=\mathcal Z\,\langle \tilde P^{++}_{\alpha\beta} \tilde P^{++\dagger}_{\alpha'\beta'}\rangle_c,&[\tilde\chi_2]_{\alpha\beta,\alpha'\beta'}&=\mathcal Z\,\langle \tilde P^{++}_{\alpha\beta} \tilde P^{--\dagger}_{\alpha'\beta'}\rangle_c,
\label{S-eq:te-Mdef}
\end{align}
In the basis $(ss,dd,sd,ds)$ of Eq.~(\ref{S-eq:Xe}), the $4\times4$ envelope matrices are given by the
following expressions:
\begin{align}
\hat\chi_1&=\begin{pmatrix}\Gs^2\big(1+\frac{5x}{4}\big)&g_sg_dx\Gs^2&0&0\\g_sg_dx\Gs^2&\Gd^2\big(1+\Gs^4+\frac{5x}{4}\big)&0&0\\0&0&\Gs\Gd\big(1+\frac{11x}{4}\big)&-\frac32x\Gs\Gd\\0&0&-\frac32x\Gs\Gd&\Gs\Gd\big(1+\frac{11x}{4}\big)\end{pmatrix},\nonumber\\
\hat\chi_2&=-\begin{pmatrix}g_s\Gs^4&g_dx\big(1+\frac{15}{4}x\big)&0&0\\g_dx\big(1+\frac{15}{4}x\big)&\frac{15}{4}g_sx^2&0&0\\0&0&\frac32g_dx\big(1+\frac{15}{4}x\big)&-\frac12g_dx\big(1+\frac{15}{4}x\big)\\0&0&-\frac12g_dx\big(1+\frac{15}{4}x\big)&\frac32g_dx\big(1+\frac{15}{4}x\big)\end{pmatrix},\nonumber\\
\hat\chi_3&=\frac12g_dx\big(1+\frac{15}{4}x\big)\begin{pmatrix}0&1&0&0\\1&0&0&0\\0&0&-1&0\\0&0&0&-1\end{pmatrix},\nonumber\\
\hat\chi_4&=-x\begin{pmatrix}\Gs^2&\frac12g_sg_d\Gs^2&0&0\\\frac12g_sg_d\Gs^2&\Gd^2&0&0\\0&0&-\frac32\Gs\Gd&\frac12\Gs\Gd\\0&0&\frac12\Gs\Gd&-\frac32\Gs\Gd\end{pmatrix},\nonumber\\
\hat{\tilde\chi}_1&=\begin{pmatrix}\Gs^2\big(1+\frac{x}{4}\big)&-\frac12g_sg_dx\Gs^2&0&0\\-\frac12g_sg_dx\Gs^2&\Gd^2\big(1+\Gs^4+\frac{x}{4}\big)&0&0\\0&0&\Gs\Gd\big(1+\frac{13x}{4}\big)&3x\Gs\Gd\\0&0&3x\Gs\Gd&\Gs\Gd\big(1+\frac{13x}{4}\big)\end{pmatrix},\nonumber\\
\hat{\tilde\chi}_2&=\begin{pmatrix}-g_s\Gs^4&\frac12g_dx\big(1+\frac{15}{4}x\big)&0&0\\\frac12g_dx\big(1+\frac{15}{4}x\big)&-\frac{15}{4}g_sx^2&0&0\\0&0&-g_dx\big(1+\frac{15}{4}x\big)&-\frac32g_dx\big(1+\frac{15}{4}x\big)\\0&0&-\frac32g_dx\big(1+\frac{15}{4}x\big)&-g_dx\big(1+\frac{15}{4}x\big)\end{pmatrix},
\label{S-eq:te-Dmat}
\end{align}
with $x=\Gs^2\Gd^2$.
For $\Gd=0$, only $\hat\chi_1=\hat{\tilde\chi}_1=\Gs^2$ and $\hat\chi_2=\hat{\tilde\chi}_2=-g_s\Gs^4$ remain, on the pairs $ss$, and Eq.~(\ref{S-eq:te-blocks}) gives back the
restrictions of Eqs.~(\ref{S-eq:chilocN})--(\ref{S-eq:chilocP}) to $\hat\Pi^{\rm ph}_-$ and $\hat\Pi^{\rm ph}_+$ (for $g_s=1$).

\paragraph{Local vertex.}
The local vertex $\hat\Gamma=[\hat\chi^0_{\rm loc}]^{-1}-\hat\chi_{\rm loc}^{-1}$ on the propagating
pairs follows directly from the local bubbles~(\ref{S-eq:te-locbubbles}) and
correlators~(\ref{S-eq:te-blocks}). Using $\hat X^{\rm ph}\hat\Pi^{\rm ph}_-=\hat F^{\rm
ph}\hat\Pi^{\rm ph}_-$, we find:
\begin{align}
\hat\Gamma\hat\Pi^{\rm ph}_-&=\big(\hat{\mathbb I}^{\rm s}\otimes\hat X^{\rm ph}\hat\Pi^{\rm ph}_-\otimes\hat X^{\rm e}\big)
\Big[\hat{\mathbb I}^{\rm s}\otimes\hat{\mathbb I}^{\rm ph}\otimes(\hat\chi^{0{\rm e}})^{-1}\nonumber\\
&\qquad-\mathcal Z\,\big(\hat{\mathbb I}^{\rm s}\otimes\hat{\mathbb I}^{\rm ph}\otimes\hat\chi_1+\hat\tau^{\rm s}_x\otimes\hat F^{\rm ph}\otimes\hat\chi_2
+\hat{\mathbb I}^{\rm s}\otimes\hat F^{\rm ph}\otimes\hat\chi_3+\hat\tau^{\rm s}_x\otimes\hat{\mathbb I}^{\rm ph}\otimes\hat\chi_4\big)^{-1}\Big],\nonumber\\
\hat{\tilde\Gamma}\hat\Pi^{\rm ph}_+&=\big(\hat\Pi^{\rm ph}_+\otimes\hat{\mathbb I}^{\rm e}\big)\Big[\hat{\mathbb I}^{\rm ph}\otimes(\hat\chi^{0{\rm e}})^{-1}
-\mathcal Z\,\big(\hat{\mathbb I}^{\rm ph}\otimes\hat{\tilde\chi}_1+\hat F^{\rm ph}\otimes\hat{\tilde\chi}_2\big)^{-1}\Big].
\label{S-eq:Gammablocks2}
\end{align}
This is the two-envelope counterpart of Eq.~(\ref{S-eq:Gammaop}), restricted to the pairs that propagate at the ordering wavevectors. For $\Gd=0$,
using $(\hat\tau^{\rm s}_x\otimes\hat F^{\rm ph})^2=\hat{\mathbb I}^{\rm s}\otimes\hat{\mathbb I}^{\rm ph}$, it gives back the restrictions of
Eq.~(\ref{S-eq:Gammaop}) to $\hat\Pi^{\rm ph}_-$ and $\hat\Pi^{\rm ph}_+$ (for $g_s=1$).

\subsection{Two-envelope structure factors at half-filling}\label{S-sec:te-response}
The ladder series of Sec.~\ref{S-sec:ladders} only uses that the vertex acts on the cluster pairs alone, and thus holds for two envelopes, the
cluster pairs carrying in addition the envelope index $e=\alpha\beta$. In the flavor form~(\ref{S-eq:chi0flavor}) of the bubbles of
Sec.~\ref{S-sec:te-bubbles}, the flat bubble $\hat\chi^0_{\mathrm{flat},\bq}$ acts on the spin and particle/hole indices of the $8$ normal external pairs,
the cluster bubble $\hat\chi^0_{\mathrm{cluster},\bq}$ on the spin, particle/hole and envelope indices of the $32$ normal cluster pairs, and the mixed
bubble $\hat\chi^0_{\mathrm{mix},\bq}$ is an $8\times32$ matrix (with tildes, $4$ external and $16$ cluster anomalous pairs). The vertex
$\hat\Pi^{\rm f}_{11}\otimes\hat\Gamma$ of Eq.~(\ref{S-eq:BSfull}) becomes the 5$\times$5 block matrix ${\rm diag}(0,\hat\Gamma)$ in flavor, 
with $\hat\Gamma$ the local vertex~(\ref{S-eq:Gammablocks2}), and the bubbles are now given by
Eq.~(\ref{S-eq:te-bubbles}), so that the Bethe--Salpeter equation keeps a ladder form~(\ref{S-eq:chiladder}):
\begin{equation}
\hat\chi^{\rm ext}_{\bq}=\hat\chi^0_{\mathrm{flat},\bq}+\hat\chi^0_{\mathrm{mix},\bq}\,\hat\Gamma
\big(1-\hat\chi^0_{\mathrm{cluster},\bq}\hat\Gamma\big)^{-1}\hat\chi^{0\,{\rm T}}_{\mathrm{mix},\bq},
\label{S-eq:te-chiladder}
\end{equation}
and the same with tildes for the anomalous component. The ladder diagram of Sec.~\ref{S-sec:ladders}
is unchanged, with the cluster lines $G_{\alpha\beta}$, $\alpha,\beta\in\{s,d\}$, and the mixed
lines $\langle b\,\bp_\alpha\rangle$ of Eq.~(\ref{S-eq:Gab2}). The flat bubble, made of the physical
lines $\langle b\bar b\rangle=1-n_\bk$, gives the disconnected part of the structure factors, i.e.\
Wick's theorem with the physical momentum distribution. This separation is exact in any dimension,
and only the ladder form with a local vertex relies on $d=\infty$.

\paragraph{Bubbles.}
We restrict in what follows the computation to the ordering wavevectors $\bm0$ and $\bm\pi$.
At half filling, particle-hole symmetry and the nesting $\en_{\bk+\bpi}=-\en_\bk$ condition imply
some simplifications in the form of the bubbles, and we find:
\begin{align}
\hat\chi^0_{\mathrm{cluster},\bpi}&=\hat{\mathbb I}^{\rm s}\otimes\hat X^{\rm ph}\hat\Pi^{\rm ph}_-\otimes\hat A^{+-}(\bpi)\,\hat X^{\rm e},&
\hat\chi^0_{\mathrm{mix},\bpi}&=\hat{\mathbb I}^{\rm s}\otimes\hat\rho^{\rm ph}\hat X^{\rm ph}\hat\Pi^{\rm ph}_-\otimes\hat K^{+-}(\bpi)\,\hat X^{\rm e},\nonumber\\
\hat{\tilde\chi}^0_{\mathrm{cluster},\bm0}&=\hat\Pi^{\rm ph}_+\otimes\hat A^{++}(\bm0),&
\hat{\tilde\chi}^0_{\mathrm{mix},\bm0}&=\hat\rho^{\rm ph}\hat\Pi^{\rm ph}_+\otimes\hat K^{++}(\bm0),
\label{S-eq:te-bubblesq}
\end{align}
with $\hat A^{\rho\rho'}(\bq)$ the $4\times4$ envelope matrix of elements
$A^{\rho\rho'}_{\alpha\beta,\alpha'\beta'}(\bq)$, $\hat K^{\rho\rho'}(\bq)$ the $1\times4$ matrix of
elements $K^{\rho\rho'}_{\alpha\beta}(\bq)$, and $\hat\rho^{\rm ph}$ the parity operator of
Eq.~(\ref{S-eq:projop}). 
Since the second leg of a bubble carries $(\en_\bk,\eta_\bk)$ at $\bq=\bm0$ and $(-\en_\bk,-\eta_\bk)$ at $\bq=\bpi$, every
bubble~(\ref{S-eq:te-bubblesq}) is a single average~(\ref{S-eq:BZavg}).
From the rescaling of propagators, Eq.~(\ref{S-eq:te-factorized}), we define rescaled bubbles 
$\hat A^{++}(\bm0)=|\hat\Sigma|^{-1}\hat A^+|\hat\Sigma|^{-1}$, $\hat A^{+-}(\bpi)=|\hat\Sigma|^{-1}\hat A^-|\hat\Sigma|^{-1}$,
$\hat K^{++}(\bm0)=\vec K^{+{\rm T}}_g|\hat\Sigma|^{-1}$ and $\hat K^{+-}(\bpi)=\vec K^{-{\rm
T}}_g|\hat\Sigma|^{-1}$, which read in the envelope basis $(ss,dd,sd,ds)$ of the cluster:
\begin{align}
\hat A^\pm&=\begin{pmatrix}\overline{n_s^2}&\pm\overline{n_sn_d}&0&0\\\pm\overline{n_sn_d}&\overline{n_d^2}&0&0\\0&0&\overline{n_sn_d}&\pm\overline{n_sn_d}\\
0&0&\pm\overline{n_sn_d}&\overline{n_sn_d}\end{pmatrix},\nonumber\\
\vec K^\pm_g&=\big(\overline{g\,n_s(1-n)},\pm\overline{g\,n_d(1-n)},\pm\overline{g\,\mu_s\mu_d},\overline{g\,\mu_s\mu_d}\big)^{\rm T},\nonumber\\
|\hat\Sigma|&={\rm diag}\big(|\Sigma_s|,|\Sigma_d|,|\Sigma_s\Sigma_d|^{1/2},|\Sigma_s\Sigma_d|^{1/2}\big).\label{S-eq:AKreduced}
\end{align}

\begin{figure}[ht]
\includegraphics[width=1.0\textwidth]{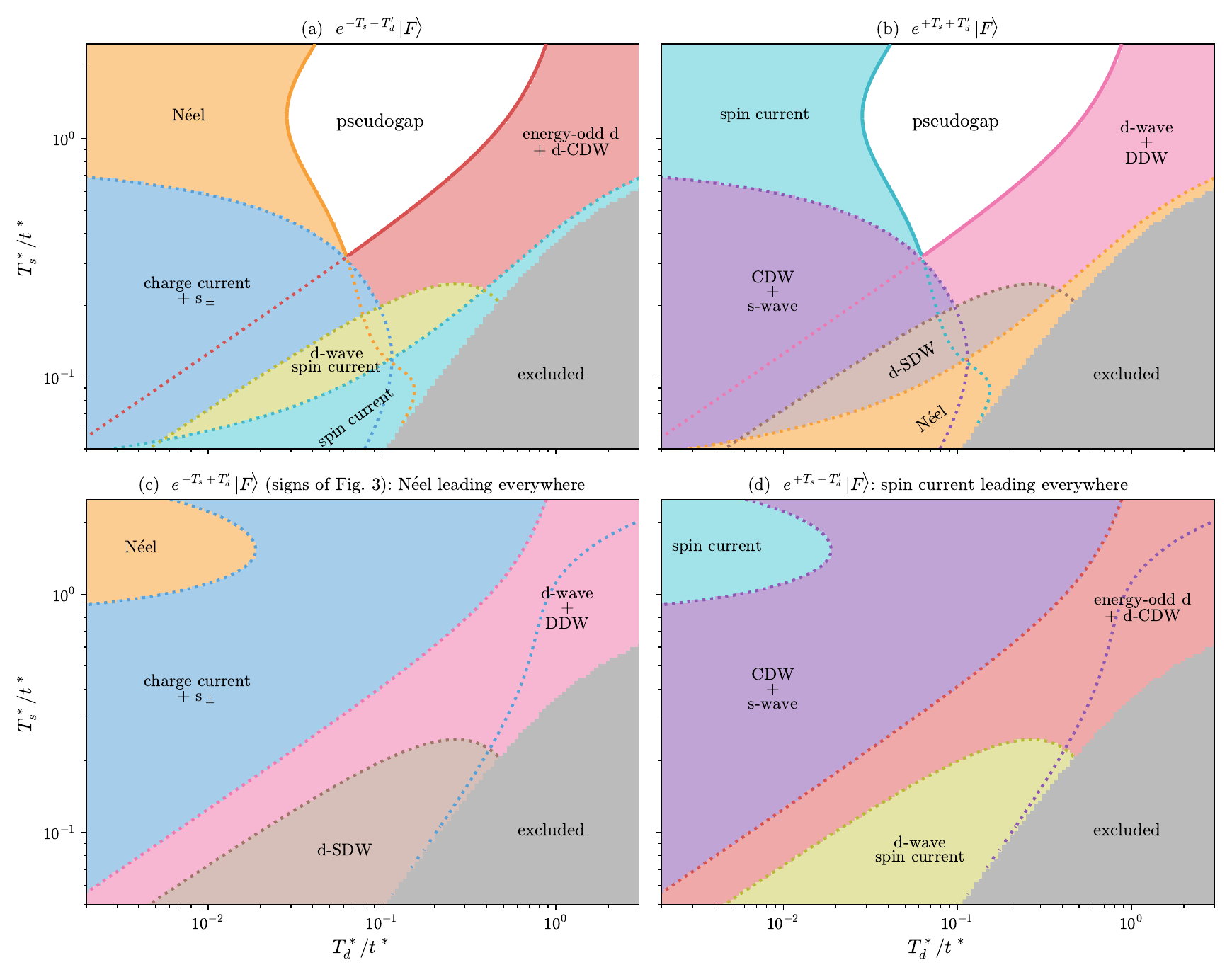}
\caption{Instabilities of the two-envelope state~(\ref{S-eq:twoenvCC}) for the four choices of signs
of the two cluster operators, with the envelopes~(\ref{S-eq:pt}) at $r_s=r_d=1$, as a function of their
effective temperatures $(T_d^*,T_s^*)$. Panel (c) has the signs of the state of Fig.~3 of the main text, which is
shown there at finite doping and reduced s-wave amplitude (Sec.~\ref{S-sec:doping}).
Each region is colored by the leading instability (full lines), and the other unstable regions are overlaid
(dashed lines), and may exhibit coexistence of orders.}
\label{S-fig:so4signs}
\end{figure}

\paragraph{Vertices.}
The factor $\hat\rho^{\rm ph}$ of the mixed bubbles~(\ref{S-eq:te-bubblesq}) selects the eigenvalue
$P$ of $\hat F^{\rm ph}$, and thus of $\hat X^{\rm ph}$ on $\hat\Pi^{\rm ph}_-$, and the projectors
of Eq.~(\ref{S-eq:Strace}) select the eigenvalue $\pm1$ of $\hat\tau^{\rm s}_x$, with $+1$ for the
charge and $-1$ for the spin. With these eigenvalues, the vertex~(\ref{S-eq:Gammablocks2}) becomes
$P\hat X^{\rm e}\hat\Gamma^{\rm e}_\pm$ (resp. $\hat{\tilde\Gamma}^{\rm e}$)
at wavevector $\bpi$ (resp. $\bm0$), with the $4\times4$ envelope matrices
\begin{equation}
\hat\Gamma^{\rm e}_\pm=(\hat\chi^{0{\rm e}})^{-1}-\mathcal Z\big[\hat\chi_1+P\hat\chi_3\pm\big(P\hat\chi_2+\hat\chi_4\big)\big]^{-1},\qquad
\hat{\tilde\Gamma}^{\rm e}=(\hat\chi^{0{\rm e}})^{-1}-\mathcal Z\big[\hat{\tilde\chi}_1+P\hat{\tilde\chi}_2\big]^{-1}.
\label{S-eq:te-Gammachan}
\end{equation}
For $\Gd=0$, they reduce on the pairs $ss$ to the vertices~(\ref{S-eq:Gammacs}).
With $\hat\tau^{\rm e}_z={\rm diag}(1,-1,-1,1)$, the sign of the d-wave envelope on the second leg of a pair, which
carries $(-\en_\bk,-\eta_\bk)$ at $\bpi$, Eq.~(\ref{S-eq:AKreduced}) gives 
$\hat A^-=\hat\tau^{\rm e}_z\hat A^+\hat\tau^{\rm e}_z$ and $\vec K^-_g=\hat\tau^{\rm e}_z\vec K^+_g$, and one can check
from Eq.~(\ref{S-eq:te-Dmat}) that
\begin{equation}
\big(\hat{\tilde\Gamma}^{\rm e}-\hat\tau^{\rm e}_z\hat\Gamma^{\rm e}_+\hat\tau^{\rm e}_z\big)|\hat\Sigma|^{-1}\hat A^+=0,\qquad
\big(\hat{\tilde\Gamma}^{\rm e}-\hat\tau^{\rm e}_z\hat\Gamma^{\rm e}_+\hat\tau^{\rm e}_z\big)|\hat\Sigma|^{-1}\vec K^+_g=0.
\label{S-eq:te-pseudo}
\end{equation}
These identities express the pseudospin symmetry of the particle-hole symmetric state, and imply
that some orders remain degenerate at half filling, e.g.\ the CDW with s-wave
pairing, and the DDW with d-wave pairing (see below and Fig.~\ref{S-fig:so4signs}).

\paragraph{Structure factors.}
The structure factors $S_X=N^{-1}\langle X^\dagger X\rangle$ of the order parameters
$X=O_\bpi,\Delta_{\bm0}$ of Eq.~(\ref{S-eq:te-orders}) are still given by the trace
formulas~(\ref{S-eq:Strace}) with the correlators~(\ref{S-eq:te-chiladder}), with a minus sign for the
anti-Hermitian $O_\bpi$ (the currents), the form factor $g(\bk)$ entering only the mixed
bubbles~(\ref{S-eq:te-w}). With the eigenvalues selected above, the ladder reduces to a $4\times4$
envelope ladder, and the matrices of Eq.~(\ref{S-eq:Strace}), restricted to $\hat\Pi^{\rm ph}_-$ and
$\hat\Pi^{\rm ph}_+$, are $4$ and $2$ times rank-one projectors. In the order of
Table~\ref{S-tab:te-channels}, and for both parities, this gives
\begin{eqnarray}
S_c(\bpi)&=&2S^0_p+4\,\vec K^{-{\rm T}}_p|\hat\Sigma|^{-1}\hat\Gamma^{\rm e}_+
\big[\hat{\mathbb{I}}^{\rm e}-|\hat\Sigma|^{-1}\hat A^-|\hat\Sigma|^{-1}\hat\Gamma^{\rm e}_+\big]^{-1}|\hat\Sigma|^{-1}\vec K^-_p,\nonumber\\
S_s(\bpi)&=&2S^0_p+4\,\vec K^{-{\rm T}}_p|\hat\Sigma|^{-1}\hat\Gamma^{\rm e}_-
\big[\hat{\mathbb{I}}^{\rm e}-|\hat\Sigma|^{-1}\hat A^-|\hat\Sigma|^{-1}\hat\Gamma^{\rm e}_-\big]^{-1}|\hat\Sigma|^{-1}\vec K^-_p,\nonumber\\
S_p(\bm0)&=&S^0_p+2\,\vec K^{+{\rm T}}_p|\hat\Sigma|^{-1}\hat{\tilde\Gamma}^{\rm e}
\big[\hat{\mathbb{I}}^{\rm e}-|\hat\Sigma|^{-1}\hat A^+|\hat\Sigma|^{-1}\hat{\tilde\Gamma}^{\rm e}\big]^{-1}|\hat\Sigma|^{-1}\vec K^+_p,\nonumber\\
S_{Dc}(\bpi)&=&2S^0_{p_d\eta}+4\,\vec K^{-{\rm T}}_{p_d\eta}|\hat\Sigma|^{-1}\hat\Gamma^{\rm e}_+
\big[\hat{\mathbb{I}}^{\rm e}-|\hat\Sigma|^{-1}\hat A^-|\hat\Sigma|^{-1}\hat\Gamma^{\rm e}_+\big]^{-1}|\hat\Sigma|^{-1}\vec K^-_{p_d\eta},\nonumber\\
S_{Ds}(\bpi)&=&2S^0_{p_d\eta}+4\,\vec K^{-{\rm T}}_{p_d\eta}|\hat\Sigma|^{-1}\hat\Gamma^{\rm e}_-
\big[\hat{\mathbb{I}}^{\rm e}-|\hat\Sigma|^{-1}\hat A^-|\hat\Sigma|^{-1}\hat\Gamma^{\rm e}_-\big]^{-1}|\hat\Sigma|^{-1}\vec K^-_{p_d\eta},\nonumber\\
S_{Dp}(\bm0)&=&S^0_{p_d\eta}+2\,\vec K^{+{\rm T}}_{p_d\eta}|\hat\Sigma|^{-1}\hat{\tilde\Gamma}^{\rm e}
\big[\hat{\mathbb{I}}^{\rm e}-|\hat\Sigma|^{-1}\hat A^+|\hat\Sigma|^{-1}\hat{\tilde\Gamma}^{\rm e}\big]^{-1}|\hat\Sigma|^{-1}\vec K^+_{p_d\eta},
\label{S-eq:te-S}
\end{eqnarray}
for the charge ($c$), spin ($s$) and pairing ($p$) order parameters with s-wave ($g(\en)=p(\en)$) and d-wave
($g(\en,\eta)=p_d(\en)\eta$, index $D$) form factors, with the disconnected parts
$S^0_g=\overline{g^2\big[n^2+(1-n)^2\big]}$ given by Wick's theorem, with $n$ at
$(\en_\bk,\eta_\bk)$ and $1-n$ at $(-\en_\bk,-\eta_\bk)$. For $P=+1$, $iO_\bpi$ with $g=p_d\eta$ is
the orbital-current DDW order parameter, with the staggered bond currents of the d-wave form factor.

\paragraph{Instability equations.}
Each response diverges when an eigenvalue $\lambda_X$ of its kernel reaches $1$, i.e.\ when
\begin{equation}
\det\Big[\hat{\mathbb{I}}^{\rm e}-|\hat\Sigma|^{-1}\hat A^-|\hat\Sigma|^{-1}\hat\Gamma^{\rm e}_\pm\Big]=0\quad(\bpi),\qquad
\det\Big[\hat{\mathbb{I}}^{\rm e}-|\hat\Sigma|^{-1}\hat A^+|\hat\Sigma|^{-1}\hat{\tilde\Gamma}^{\rm e}\Big]=0\quad(\bm0).
\label{S-eq:criteria}
\end{equation}
By d-wave odd $\eta$-parity, the $4\times4$ matrices do not connect the pairs $(ss,dd)$ and $(sd,ds)$, which carry $\vec K^\pm_g$ for the
s-wave and d-wave form factors respectively, so that each determinant is the product of an s-wave and a d-wave $2\times2$ determinant. For $P=+1$,
these give the CDW and the orbital-current DDW (upper sign), the N\'eel order and the d-wave spin current (lower sign), and the s-wave and standard
d-wave pairing; for $P=-1$, the s-wave charge current and the d-wave CDW, the s-wave spin current and the d-wave SDW, and the s$_\pm$ and energy-odd
d-wave pairing (Table~\ref{S-tab:te-channels}). The ingredients are the matrices $\hat A^\pm$ and $|\hat\Sigma|$ of Eq.~(\ref{S-eq:AKreduced}), with the
self-energies~(\ref{S-eq:Sigma2}), and the vertices~(\ref{S-eq:te-Gammachan}), all functions of the
Weiss fields~(\ref{S-eq:Weiss2}) through $\Gs$, $\Gd$ and $\mathcal Z$. For the $2\times2$ problems, a flat-envelope field may couple only weakly to the
smaller root, but a generic gap function couples to both, so that the relevant root is the largest one.

\paragraph{Phase diagrams at particle-hole symmetry.}
The SU(2)$\times$SU(2) symmetry of the two-envelope state has consequences for the observed 
instabilities, and one can check from the determinants~(\ref{S-eq:criteria}) that the eigenvalues obey:
\begin{equation}
\lambda_{\rm CDW}=\lambda_{\rm s},\qquad \lambda_{\rm charge\ current}=\lambda_{\rm s_\pm},\qquad
\lambda_{\rm DDW}=\lambda_{\rm d},\qquad \lambda_{\rm d\text{-}CDW}=\lambda_{\rm energy\text{-}odd\ d}.
\label{S-eq:etamultiplets}
\end{equation}
Since the vertices depend on the signs only through $g_sP$ and $g_dP$, changing both signs,
$(g_s,g_d)\to(-g_s,-g_d)$, exchanges the channels $P$ and $-P$: the instabilities of the state
$(g_s,g_d)$ are those of the state $(-g_s,-g_d)$ with CDW$\leftrightarrow$charge current,
s$\leftrightarrow$s$_\pm$, N\'eel$\leftrightarrow$spin current, d$\leftrightarrow$energy-odd d,
DDW$\leftrightarrow$d-CDW, and d-wave spin current$\leftrightarrow$d-SDW. The four sign choices of
$(g_s,g_d)$, associated to the four different phase diagrams of Fig.~\ref{S-fig:so4signs}, imply that
the phase boundaries are the same by the transformation $(g_s,g_d,P)\to (-g_s,-g_d,-P)$, which is
what is indeed observed. These phase diagrams were obtained for the pseudo-thermal envelopes~(\ref{S-eq:pt}) 
at $r_s=r_d=1$. Only the boundaries of the normal state are established transitions, and the coexistence 
or competition of orders inside the unstable regions requires a broken-symmetry cavity construction.

\subsection{Extension to finite doping}
\label{S-sec:doping}
We finally extend the two-envelope state~(\ref{S-eq:twoenvCC}) away from half filling, for a hole
doping $\delta$ (electron density $1-\delta$ per site). This is the setting of Fig.~3 of the main
text. At finite doping, the SU(2)$\times$SU(2) symmetry is broken by the chemical
potential, and reduces to SU(2)$_{\rm spin}\times$U(1)$_{\rm charge}$. Particle-hole symmetry and 
nesting with respect to the Fermi level are lost. Time reversal, d-wave odd $\eta$-parity and 
the equality of the numbers of particles and holes created by the coupled clusters remain. The cavity construction 
of Sec.~\ref{S-sec:te-cavity} and the ladder~(\ref{S-eq:te-chiladder}) were written for a general Fermi
level and hold unchanged. What changes is the reference Fermi sea, the envelopes, which must obey
the particle-number constraint~(\ref{S-eq:numbercons}), and the evaluation of the structure factors,
whose particle/hole sectors now mix.

\paragraph{Reference Fermi sea and envelopes.}
The reference state $\ket F$ is the Fermi sea of density $1-\delta$: its Fermi level $\mu$ is fixed
by the free density of states~(\ref{S-eq:rhosd}), $\int_{-\infty}^\mu
d\en\,\rho_s(\en)=(1-\delta)/2$, which gives $\mu\simeq-\sqrt\pi\,\delta\,t^*$ for small $\delta$.
The particle and hole fields~(\ref{S-eq:generalenvelope}) are now defined with
$\theta(\pm\xi_\bk)$, where $\xi_\bk=\en_\bk-\mu$, and their envelopes are functions of $|\xi_\bk|$
(and of $\eta_\bk$ for the $d$ flavor). The cluster operators are charge neutral, so that the
coupled cluster state has the density of $\ket F$, as required.

\paragraph{Cavity mapping.}
The local problem is that of Sec.~\ref{S-sec:te-cavity} with four Weiss fields $\mathcal
G_{\alpha\pm}$. With Eqs.~(\ref{S-eq:apm})--(\ref{S-eq:te-Zi}), the local propagators $G^{\rm
loc}_{\alpha\rho}=\mathcal G_{\alpha\rho}\mathcal Z_{\alpha\rho}/\mathcal Z$ read explicitly
\begin{align}
G^{\rm loc}_{s\pm}&=\frac{\mathcal G_{s\pm}}{\mathcal Z}\Big(1+\tfrac72\,\mathcal G_{s+}\mathcal G_{s-}\mathcal G_{d+}\mathcal G_{d-}+\tfrac14\,\mathcal G_{s\mp}^2\mathcal G_{d\pm}^2\Big),\nonumber\\
G^{\rm loc}_{d\pm}&=\frac{\mathcal G_{d\pm}}{\mathcal Z}\Big(1+\mathcal G_{s+}^2\mathcal G_{s-}^2+\tfrac72\,\mathcal G_{s+}\mathcal G_{s-}\mathcal G_{d+}\mathcal G_{d-}+\tfrac14\,\mathcal G_{s\pm}^2\mathcal G_{d\mp}^2\Big),\nonumber\\
\mathcal Z&=\mathcal G_{s+}^2\mathcal G_{s-}^2+\Big(1+\tfrac{15}4\,\mathcal G_{s+}\mathcal G_{s-}\mathcal G_{d+}\mathcal G_{d-}\Big)^2+\tfrac14\big(\mathcal G_{s-}\mathcal G_{d+}-\mathcal G_{s+}\mathcal G_{d-}\big)^2,
\label{S-eq:Glocdoped}
\end{align}
independently of the signs $g_s$, $g_d$. 
For $\mathcal G_{\alpha+}=\mathcal
G_{\alpha-}$, Eq.~(\ref{S-eq:Sigma2}) is recovered. Since every configuration contains as many
particle modes as hole modes, the weights $\mathcal Z$ and $\mathcal Z_{\alpha\rho}$ depend on the
Weiss fields only through $x_0$ and $x_\pm$ [Eq.~(\ref{S-eq:apm})], and are unchanged under $\mathcal
G_{\alpha\pm}\to c^{\pm1}\mathcal G_{\alpha\pm}$. We fix this freedom by $\mathcal G_{s+}=\mathcal
G_{s-}$; we checked that all the results are independent of this choice.

\paragraph{Local vertex.}
The local correlators $\hat\chi_{\rm loc}$ of the 64 cluster pairs follow exactly from
Eq.~(\ref{S-eq:te-rulelocal}), as polynomials in the four Weiss fields, and the local bubble
$\hat\chi^0_{\rm loc}$ is, as in Eq.~(\ref{S-eq:te-locbubbles}), the product of the local
propagators~(\ref{S-eq:Glocdoped}) of its two legs. The vertex $\hat\Gamma=[\hat\chi^0_{\rm
loc}]^{-1}-\hat\chi_{\rm loc}^{-1}$ of Eq.~(\ref{S-eq:vertices}) is then computed as a $64\times64$
matrix. The result is not written out here, but follows from formal Grassmann
integration.

\paragraph{Self-consistency and particle-number conservation.}
The self-consistency conditions~(\ref{S-eq:selfdoped}) hold for each flavor and particle/hole index,
and require the particle number conservation~(\ref{S-eq:numbercons}), which envelopes that are the same 
functions of $|\xi_\bk|$ above and below $\mu$ violate, since the density of states is not symmetric around $\mu$. 
We therefore recentre the s-wave envelope by a shift $\delta\mu$, fixed at each point by Eq.~(\ref{S-eq:numbercons})
to ensure the conservation law:
\begin{equation}
f_{s\pm}^2=r_s^2\,e^{\pm\delta\mu/T_s^*}\,e^{-|\xi_\bk|/T_s^*},\qquad f_{d}^2=r_d^2\,e^{-|\xi_\bk|/T_d^*}\ \ \text{for }\rho=\pm,
\label{S-eq:ptdoped}
\end{equation}
with the amplitudes $r_s$ and $r_d$ of Eq.~(\ref{S-eq:pt}), and keep the d-wave envelope centered at $\mu$, 
which is an assumption of the doped theory. For $r_d=0$ and $r_s=1$, $n(\en_\bk)$ is the
pseudo-thermal Fermi function centered at $\mu+\delta\mu$. 

\paragraph{Structure factors.}
The bubbles remain single averages over momentum, with the step functions $\theta(\rho\xi_\bk)\theta(\rho'\xi_{\bk+\bq})$ in Eqs.~(\ref{S-eq:te-B})
and~(\ref{S-eq:te-w}), and the nesting mismatch:
\begin{equation}
\xi_{\bk+\bpi}=-\xi_\bk-2\mu .
\label{S-eq:mismatch}
\end{equation}
The two legs of an electron-hole bubble at $\bpi$ are thus detuned by $2|\mu|\simeq3.5\,\delta\,t^*$, uniformly over the Fermi surface, while the
pairing bubbles at $\bm0$ are not, since $\xi_{-\bk}=\xi_\bk$, which favors superconductivity.
Each family of Table~\ref{S-tab:te-channels} becomes unstable when the largest eigenvalue of its kernel $\hat\chi^0_{\mathrm{cluster},\bq}\hat\Gamma$ 
crosses $1$, as previously, and the phase diagram at doping $\delta=3\%$ is shown in Fig.~3 of the main text 
for the signs of the coupled cluster operators $(g_s,g_d)=(+1,-1)$ of Fig.~\ref{S-fig:so4signs}(c), with $r_s=0.5$ and $r_d=1$.

\paragraph{Double occupancy.}
The double occupancy $D$ is shown as yellow lines in Fig. 3 of the main text, in order to highlight the
onset of local magnetism when $T_s^*/t^*$ becomes large.
It can be computed from the cavity mapping as in Sec.~V.A of Ref.~\cite{CCLargeD}, once the
flat flavor $0$ of the physical fermion is added to it. 
With $n_\sigma=(1-\delta)/2$, the result reads
\begin{equation}
D=n_\sigma^2+\sum_{\rho_1\rho_1'\rho_2\rho_2'}\big\langle P^{\rho_1\rho_1'}_{m\up s}P^{\rho_2\rho_2'}_{m\dn s}\big\rangle_c\,
\prod_{\rho}\frac{\overline{\mu_s}_{\rho}}{\sqrt{|\Sigma_{s\rho}|}\,G^{\rm loc}_{s\rho}},
\label{S-eq:Ddoped}
\end{equation}
where the connected correlators of the pairs~(\ref{S-eq:Pab}) of flavor $s$ follow from
Eq.~(\ref{S-eq:te-rulelocal}), and the product runs over the particle/hole indices $\rho$ of their
four legs, each leg carrying the momentum average of the mixed propagator~(\ref{S-eq:te-factorized})
divided by $G^{\rm loc}_{s\rho}$. In the normal state of Fig.~3 of the main text, $D$ stays below
the uncorrelated value.

\section{Local density of states of the two-envelope state}
\label{S-sec:te-ldos}
We argued in the main text that the d-wave envelope opens a sharp dip in the local density of states
at the small scale $T_d^*$, inside the flat pseudogap background produced by the s-wave envelope at
the large scale $T_s^*$. For simplicity, we establish this result at half filling, for the particle-hole 
symmetric envelopes~(\ref{S-eq:pt}), by extending the exact moments of Sec.~\ref{S-sec:LDOSmoments} to the
two-envelope state~(\ref{S-eq:twoenvCC}). 
As in Sec.~\ref{S-sec:dmft}, we consider the symmetric solution, even if it is unstable at zero
temperature towards the orders of Sec.~\ref{S-sec:te-response}.
While the pseudogap is stable as an extended phase at finite doping, this section confirms the
general physical mechanism of connecting the shape of the envelopes to the expected density of states, 
with a depletion of states at the scales set by the envelope functions.

\paragraph{Parent Hamiltonian.}
The cluster operator $T^\dagger=\sum_jT^\dagger_j$, with $T^\dagger_j=g_sT^\dagger_{s,j}+g_dT'^\dagger_{d,j}$, is again a sum of products
of the creation operators $b^\dagger_{\bk\sigma}$, so that Eqs.~(\ref{S-eq:annihilator})--(\ref{S-eq:split}) hold unchanged: $\ket\Psi$ is the
zero-energy ground state of $H_p=\sum_{\bk\sigma}|\en_\bk|\,a^\dagger_{\bk\sigma}a_{\bk\sigma}\geq0$, with now
\begin{equation}
a_{\bk\sigma}=b_{\bk\sigma}+\sum_{\alpha\rho}\theta(\rho\en_\bk)\,F_\alpha(\bk)\,\tau^\dagger_{\bk\sigma\alpha\rho},\qquad
\tau^\dagger_{\bk\sigma\alpha\rho}=\frac1{\sqrt N}\sum_je^{-i\rho\bk\cdot\br_j}\,\tau^\dagger_{j\sigma\alpha\rho},\qquad
\tau^\dagger_{j\sigma\alpha\rho}=\frac{\partial T^\dagger_j}{\partial\psi^\dagger_{j\sigma\alpha\rho}},
\label{S-eq:te-abk}
\end{equation}
the two-envelope version of Eq.~(\ref{S-eq:abk}). The derivations of Sec.~\ref{S-sec:LDOSmoments} use only this structure and the
large-$d$ power counting, and carry over with flavor indices. They involve the free on-site anticommutators
$\{\psi_{j\sigma\alpha\rho},\psi^\dagger_{j\sigma\beta\rho}\}=\delta_{\alpha\beta}G^{(0)}_\alpha$, with
$G^{(0)}_\alpha\equiv G^{(0)}_{\alpha\alpha}(\bm0)=N^{-1}\sum_\bk\theta(\en_\bk)F_\alpha(\bk)^2$, and the on-site kernels
$\mathcal V_\alpha=N^{-1}\sum_\bk\theta(\en_\bk)\,\en_\bk F_\alpha(\bk)^2$ and $\mathcal V_{2\alpha}=N^{-1}\sum_\bk\theta(\en_\bk)\,\en_\bk^2F_\alpha(\bk)^2$,
all diagonal in flavor by d-wave odd $\eta$-parity, and evaluated with Eq.~(\ref{S-eq:BZavg}).

\paragraph{Exact moments.}
We denote by $A_{n\rho}(\bk)=\int d\omega\,\omega^nA^+(\bk,\omega)$ the moments of the addition spectrum, with $\rho={\rm sgn}\,\en_\bk$, and by
$n_\bk$ the occupation~(\ref{S-eq:odds}) of the mode $b_{\bk\sigma}$. For the coherent branch ($\en_\bk>0$), the
anticommutator~(\ref{S-eq:anticom}) still holds, and the steps leading to Eqs.~(\ref{S-eq:zeromoment})--(\ref{S-eq:Wdef}) give
\begin{equation}
A_{0+}=1-n_\bk,\qquad A_{1+}=\en_\bk,\qquad A_{2+}=\en_\bk^2\big[1+F_s(\bk)^2\,\Omega_s+F_d(\bk)^2\,\Omega_d\big],
\label{S-eq:te-momp}
\end{equation}
where $\Omega_\alpha=\langle\{\tau^\dagger_{o\sigma\alpha+},\tau_{o\sigma\alpha+}\}\rangle$ generalizes Eq.~(\ref{S-eq:Wdef}), the mixed term
vanishing by $\eta$-parity. For the shadow branch ($\en_\bk<0$), $A_{0-}=n_\bk$, and the first moment~(\ref{S-eq:firstmoment_sh})
becomes
\begin{equation}
A_{1-}=F_s(\bk)^2M_s+F_d(\bk)^2M_d,\qquad M_\alpha=\sum_m\mathcal V_{\alpha_m}\big\langle K^\dagger_{\alpha m}K_{\alpha m}\big\rangle,\qquad
K_{\alpha m}=\frac{\partial^2T^\dagger_o}{\partial\psi^\dagger_{o\sigma\alpha-}\,\partial\psi^\dagger_{om}},
\label{S-eq:te-mom1}
\end{equation}
where $m$ runs over the eight local modes, $\alpha_m$ being the flavor of $m$. The local averages follow from
Eq.~(\ref{S-eq:te-rulelocal}), after anti-normal ordering with the free anticommutators as for Eq.~(\ref{S-eq:W}). With $x=\Gs^2\Gd^2$, we get:
\begin{align}
M_s&=\frac3{\mathcal Z}\Big[\mathcal V_s\big(\Gs^2+\tfrac54\Gd^2+5\Gs^4\Gd^2+\tfrac{41}{16}\Gs^2\Gd^4\big)+\mathcal V_d\,\Gs\Gd\big(\tfrac52+\tfrac{23}2x\big)\Big],\nonumber\\
M_d&=\frac3{\mathcal Z}\Big[\mathcal V_s\,\Gs\Gd\big(\tfrac52+\tfrac{23}2x\big)+\mathcal V_d\,\Gs^2\big(\tfrac54+\tfrac{41}{16}x\big)\Big].
\label{S-eq:te-M}
\end{align}
The second moment follows from the decomposition~(\ref{S-eq:T123}), with the same three contributions to $T_2$ as for a single envelope:
the local term; the one-line term, whose site sum now gives $F_\beta(\bk)F_{\beta'}(\bk)-\delta_{\beta\beta'}G^{(0)}_\beta$ when the
anticommutator between different sites contracts hole legs of flavors $\beta$ and $\beta'$ (and $-\delta_{\beta\beta'}G^{(0)}_\beta$ for particle
legs); and the disconnected term, whose site sum gives $a_{2,\alpha\beta}-\delta_{\alpha\beta}\mathcal V_\alpha^2$, with
$a_{2,\alpha\beta}=N^{-1}\sum_\bk\theta(\en_\bk)\,\en_\bk^2F_\alpha(\bk)^2F_\beta(\bk)^2$. The result reads
\begin{equation}
A_{2-}=\sum_\alpha B_\alpha F_\alpha(\bk)^2+\sum_{\alpha\leq\beta}C_{\alpha\beta}F_\alpha(\bk)^2F_\beta(\bk)^2 .
\label{S-eq:te-mom2}
\end{equation}
The coefficients $\Omega_\alpha$, $B_\alpha$ and $C_{\alpha\beta}$ are polynomials in $\Gs$, $\Gd$, $G^{(0)}_\alpha$, $\mathcal V_\alpha$,
$\mathcal V_{2\alpha}$ and $a_{2,\alpha\beta}$, divided by $\mathcal Z$ or $\mathcal Z^2$. They are not written out here, but follow from formal
Grassmann integration, and for $\Gd=0$ they reduce exactly to Eqs.~(\ref{S-eq:W}), (\ref{S-eq:firstmoment_sh}) and~(\ref{S-eq:secondmoment_sh}).
All the moments are independent of the signs $(g_s,g_d)$, so that the four states of Fig.~\ref{S-fig:so4signs} share the same local density
of states within this approach.

\paragraph{Local density of states.}
As in Eq.~(\ref{S-eq:Nmoments}), each branch of each shell $(\en,\eta)$ is replaced by the positive distribution with the same three moments:
\begin{equation}
N(\omega)=\sum_{\rho=\pm}\int_0^\infty d\en\,\rho_s(\en)\int d\eta\,\rho_d(\eta)\,A_{0\rho}\,
\frac{|\omega|^{\kappa_\rho-1}\,e^{-|\omega|/\theta_\rho}}{\Gamma[\kappa_\rho]\,\theta_\rho^{\kappa_\rho}},
\label{S-eq:te-N}
\end{equation}
with $\kappa_\rho$ and $\theta_\rho$ given by Eq.~(\ref{S-eq:Nmoments}) in terms of the moments $A_{n\rho}$ of the shell, i.e.\ of
Eqs.~(\ref{S-eq:te-momp})--(\ref{S-eq:te-mom2}) at $|\en_\bk|=\en$ and $\eta_\bk=\eta$.

\begin{figure}[ht]
\centering\includegraphics[width=0.95\textwidth]{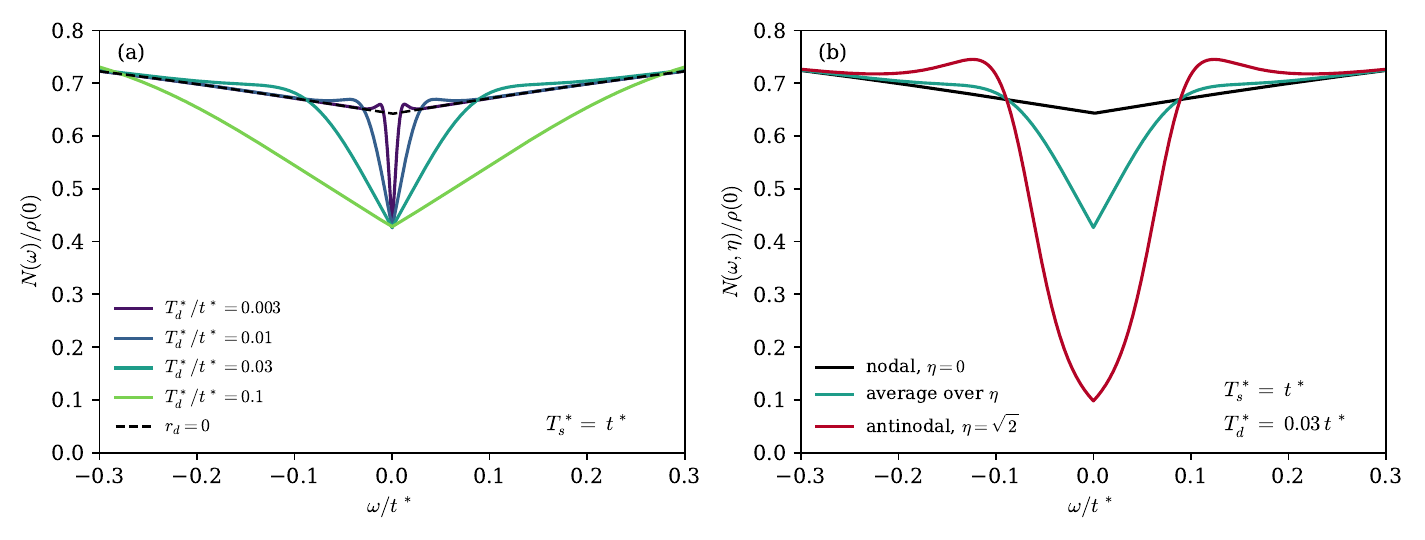}
\caption{Left: Local density of states of the two-envelope state at half filling (symmetric solution), Eq.~(\ref{S-eq:te-N}), with the
exact moments~(\ref{S-eq:te-momp})--(\ref{S-eq:te-mom2}), for $r_s=0.5$, $r_d=1$, $T_s^*=t^*$ and four values of $T_d^*$. The d-wave
envelope opens a dip below $\omega\simeq3T_d^*$ in the flat background of the single-envelope state ($r_d=0$, dashed).
Adding a small doping $\delta$ does not change fundamentally the structure of the LDOS curve, while
is stabilizes the pseudogap phase w.r.t. to the various orders.
Right: Partial density of states $N(\omega,\eta)$ for a fixed value $\eta_\bk=\eta$ of the d-wave envelope, at the nodal
direction $\eta=0$ and antinodal direction $\eta=\sqrt{2}$, compared to the full average over $\eta$
(namely the local density of states of the left panel). State depletion is mostly effective at the
antinodes.}
\label{S-fig:te-ldos}
\end{figure}

For $T_d^*\ll T_s^*$ and $|\omega|\ll T_s^*$, two exact properties fix the low-energy spectrum. First, since
$F_\alpha(\bk)^2=\mathcal D_\bk\,n_\alpha(\bk)/|\Sigma_\alpha|$, the centroid of the shadow branch is
\begin{equation}
\frac{A_{1-}}{A_{0-}}=\frac{\mathcal D_\bk}{n_\bk}\Big[n_s(\bk)\frac{M_s}{|\Sigma_s|}+n_d(\bk)\frac{M_d}{|\Sigma_d|}\Big],
\label{S-eq:te-Eshadow}
\end{equation}
which generalizes Eq.~(\ref{S-eq:Eshadow}). When $T_d^*\ll T_s^*$, $x=\frac4{15}\overline{n_d}/(1-\overline{n_s})\propto T_d^*$ is small, and
Eqs.~(\ref{S-eq:Sigma2}) and~(\ref{S-eq:te-M}) give $M_s/|\Sigma_s|\to3\mathcal V_s/[\Gs(1+\Gs^4)]$, as for a single envelope, and
$M_d/|\Sigma_d|\to2\mathcal V_s/\Gs+\mathcal V_d/\Gd$, with $\mathcal V_d/\Gd=O(T_d^*)$. Both are of the order of the s-wave scale: the
spectral weight $n_d(\bk)$, which the d-wave envelope removes from the coherent branch near the Fermi level, is transferred to
energies of order $T_s^*$, and not to the edges of the dip. Second, for $|\en_\bk|\ll T_s^*$, $f_s^2\simeq r_s^2$ and
$\rho_s(\en_\bk)\simeq\rho(0)$, so that the coherent branch carries the weight $1-n_\bk=1/\mathcal D_\bk$ at the energy
$E_\bk=\en_\bk/(1-n_\bk)=\en_\bk\mathcal D_\bk$, with $\mathcal D_\bk=1+r_s^2+r_d^2\eta_\bk^2e^{-|\en_\bk|/T_d^*}$. Neglecting the width of this
branch, the local density of states is a scaling function of $\omega/T_d^*$:
\begin{equation}
\frac{N(\omega)}{\rho(0)}\simeq\Upsilon\Big(\frac{|\omega|}{T_d^*}\Big),\qquad
\Upsilon(w)=\int d\eta\,\rho_d(\eta)\int_0^\infty dt\,\frac{\delta\big(w-t\,[1+r_s^2+r_d^2\eta^2e^{-t}]\big)}{1+r_s^2+r_d^2\eta^2e^{-t}},
\label{S-eq:te-Upsilon}
\end{equation}
up to corrections of order $T_d^*/T_s^*$ and $|\omega|/T_s^*$. It interpolates between the flat
background value $\Upsilon(\infty)=(1+r_s^2)^{-2}$
of the single envelope, which is the pinned value $\frac14$ of Sec.~\ref{S-sec:dmft} for $r_s=1$, and the floor
\begin{equation}
\Upsilon(0)=\int d\eta\,\frac{\rho_d(\eta)}{(1+r_s^2+r_d^2\eta^2)^2}=\frac{\mathcal R(u)}{(1+r_s^2)^2},\qquad
\mathcal R(u)=u-\sqrt\pi\,e^u\,{\rm erfc}(\sqrt u)\,\big(u^{3/2}-\tfrac12u^{1/2}\big),
\label{S-eq:te-floor}
\end{equation}
with $u\equiv\frac{1+r_s^2}{r_d^2}$,
obtained by differentiating $\int d\eta\,\rho_d(\eta)/(a+b\eta^2)=\sqrt{\pi/ab}\;e^{a/b}\,{\rm erfc}\sqrt{a/b}$ with respect to $a$. 
The left panel of Fig.~\ref{S-fig:te-ldos} shows the LDOS $N(\omega)$ for decreasing $T_d^*/t^*$ values 
at fixed $T_s^*=t^*$, corresponding to the stable pseudogap phase of the phase diagram Fig.~3 of the
main text. At scales $\omega\gg t^*$, the background from $T_s^*$ is nearly flat, and depletion is
fully controlled by the small pseudogap scale $T_d^*$. The right panel of Fig.~\ref{S-fig:te-ldos} 
describes the density of states keeping the d-wave envelope $\eta_\bk=\eta$ fixed, demonstrating
that the nodal direction is immune to pseudogap opening, and highlighting the capacity of the
two-envelope coupled cluster at describing momentum selection. While the computation here is done at
half-filling, we find no drastic change by adding a small doping: the general mechanism of pseudogap
opening is indeed purely encoded by the envelope functions.

\section{Pre-formed pairs picture}
\label{S-sec:preformed}

\subsection{Condensation at the ordering transition}\label{S-sec:condensation}

We aim to provide a physical picture of the coupled-cluster states in terms of pre-formed
pairs, focusing for simplicity on the single-envelope ansatz. We will show that the instability
condition Eq.~(\ref{S-eq:onset}) can be rederived from a simple argument involving pair condensation,
in the limit of dilute pairs.
We start by noting the quartet operator $T^\dagger_j = P^\dagger_j H^\dagger_j$ can be written as a product of two pair operators,
$P^\dagger_j = \psi^\dagger_{j\up+}\psi^\dagger_{j\dn+}$, which creates an on-site pair of particles above
the Fermi level, and $H^\dagger_j = \psi^\dagger_{j\dn-}\psi^\dagger_{j\up-}$, which creates an on-site pair of
holes below it (on-site here means a set of envelopes, which are individually non-local in terms of Wannier orbitals). 
Being products of even numbers of creation operators, all the $P^\dagger_j$ and $H^\dagger_j$
commute. For commuting operators $A$ and $B$ one has the Gaussian identity:
\begin{equation}
e^{-AB} = \int \frac{d^2\varphi}{\pi}\, e^{-|\varphi|^2}\, e^{\varphi A - \bar\varphi B},
\label{S-eq:HS}
\end{equation}
where $\varphi$ is a complex number (not a Grassmann variable), $\bar\varphi$ its complex conjugate, $|\varphi|^2=\varphi\bar\varphi$ and
$d^2\varphi=d\,{\rm Re}\,\varphi\;d\,{\rm Im}\,\varphi$,
as is seen by expanding the second exponential and using
$\int \frac{d^2\varphi}{\pi} e^{-|\varphi|^2}\varphi^m\bar\varphi^n = n!\,\delta_{mn}$.
Applying \eqref{S-eq:HS} at every site, the single-envelope coupled cluster state Eq.~(\ref{S-eq:start}) becomes:
\begin{equation}
\ket{\Psi} = \int \prod_j \frac{d^2\varphi_j}{\pi}\, e^{-\sum_j|\varphi_j|^2}\,\ket{\varphi},
\qquad
\ket{\varphi} = \exp\Big[\sum_j\big(\varphi_j P^\dagger_j - \bar\varphi_j H^\dagger_j\big)\Big]\ket{F}.
\label{S-eq:Psi_phi}
\end{equation}
Each $\ket{\varphi}$ is the exponential of a quadratic form in creation operators acting on $\ket{F}$, i.e.\ a
state of the BCS type, with a static pair field $\varphi_j$ that varies from site to site, and
that is sampled over all possible values. For a uniform field 
$\varphi_j=\varphi$, it reduces to the familiar product form:
\begin{equation*}
\ket{\varphi} = \prod_{\varepsilon_\kk>0}\big(1+\varphi F_\kk^2\, c^\dagger_{\kk\up}c^\dagger_{-\kk\dn}\big)
\prod_{\varepsilon_\kk<0}\big(1-\bar\varphi F_\kk^2\, c_{-\kk\dn}c_{\kk\up}\big)\ket{F},
\end{equation*}
in which the pair amplitude changes sign across the Fermi surface. The state \eqref{S-eq:Psi_phi} is thus a
superposition of paired states of $s_\pm$ type, in which the pair fields on different sites are, as far as
the Gaussian weight is concerned, independent and of order one. This makes precise the notion that the
cluster state contains pre-formed pairs without phase coherence.
Whether phase coherence nevertheless develops is decided by the overlaps between the states $\ket{\varphi}$.
The norm of the quantum state reads:
\begin{equation}
\braket{\Psi}{\Psi} = \int \mathcal{D}\varphi\,\mathcal{D}\varphi'\; e^{-\sum_j\left(|\varphi_j|^2+|\varphi'_j|^2\right)}
\braket{\varphi'}{\varphi}
= \int \mathcal{D}\varphi\,\mathcal{D}\varphi'\; e^{-\sum_j\left(|\varphi_j|^2+|\varphi'_j|^2\right) 
+ \log[ \braket{\varphi'}{\varphi}]},
\label{S-eq:norm}
\end{equation}
where $\mathcal D\varphi=\prod_j d^2\varphi_j/\pi$, and likewise for $\mathcal D\varphi'$,
and we view it as the partition function of a classical statistical model for the fields $\varphi$ and
$\varphi'$. Note that $\ket{\varphi}$ is not normalized. If $\braket{\varphi'}{\varphi}$ increases rapidly enough around
$\varphi=\varphi'=0$ along some mode of the fields, then the Gaussian suppression is overwhelmed, and the mode
develops a nonzero average, i.e.\ the superposition in \eqref{S-eq:Psi_phi} is no longer dominated by terms near
$\varphi=0$. This corresponds then to the onset of long-range order.

Since particle and hole operators act in different sectors, the overlap $\braket{\varphi'}{\varphi}$ factorizes 
into a particle and a hole part, each of which is the standard determinant for the overlap of two pair states, e.g.\
$\det(1+\Phi'^\dagger\Phi)$ with
$\Phi_{\kk\kk'} = F_\kk F_{\kk'}\,V^{-1}\sum_j\varphi_j\, e^{-i(\kk+\kk')\cdot\rr_j}$ for the particles. For the holes, the amplitudes carry $-\bar\varphi_j$
and the phase $e^{+i(\kk+\kk')\cdot\rr_j}$; at half filling, relabelling the hole states as $\kk+\bpi$, with $\kk$ above the Fermi level and the same
envelope, turns them into $\Phi^*$, since $e^{2i\bpi\cdot\rr_j}=1$. The hole determinant is therefore the complex conjugate of the particle one, and
$\braket{\varphi'}{\varphi}=|\det(1+\Phi'^\dagger\Phi)|^2\geq0$: the weight of Eq.~\eqref{S-eq:norm}
is non-negative, as required for a classical statistical model.
Expanding the logarithm of the determinants to lowest order gives the quadratic action
\begin{equation}
S_2 = \sum_j\big(|\varphi_j|^2+|\varphi'_j|^2\big) - \sum_{j,m}\Pi(\rr_j-\rr_m)\big(\bar\varphi'_j\varphi_m+\varphi'_j\bar\varphi_m\big),
\qquad \Pi(\rr_j-\rr_m) = [G_0]^2_{j+,m+},
\label{S-eq:S2}
\end{equation}
where
$[G_0]_{j+,m+} = \bra{F}\psi_{j\sigma+}\psi^\dagger_{m\sigma+}\ket{F} = V^{-1}\sum_{\varepsilon_\kk>0}F_\kk^2\,
e^{i\kk\cdot(\rr_j-\rr_m)}$ is the envelope propagator.
The kernel has a simple meaning: a pair created at site $m$ can be removed at site $j$ provided both of its
fermions propagate from $m$ to $j$, which brings in the square of the propagator. The hole sector contributes
the same kernel, because $[G_0]^2_{j-,m-} = [G_0]^2_{j+,m+}$. In \eqref{S-eq:S2}, $\Pi(\br)$ plays the role of an
exchange coupling between pair fields on different sites, and the local term that of a temperature.
Eq.~\eqref{S-eq:S2} is the leading term of an expansion in the density of pairs, in which the pairs behave as
free bosons. The terms of higher order in the fields that we have dropped account for the facts that two pairs
cannot occupy the same site and that the two fermions of a pair may separate. Their effect is smaller by a
factor of the order of the pair density, so that \eqref{S-eq:S2} cannot be used to compute the norm beyond
leading order, but it suffices to locate the instability of the symmetric state when the pairs are dilute.

In Fourier space the modes $\varphi'_\qq = \pm\varphi_\qq$ diagonalize \eqref{S-eq:S2}, with eigenvalues
$1\mp \Pi(\qq)$, where
\begin{equation*}
\Pi(\qq) = \sum_\rr e^{-i\qq\cdot\rr}\Pi(\rr) = \frac{1}{V}\sum_\kk \theta(\varepsilon_\kk)\,\theta(\varepsilon_{\qq-\kk})\,
F_\kk^2 F_{\qq-\kk}^2 .
\end{equation*}
Since $\Pi(\rr)\ge 0$, the largest value is attained at $\qq=0$, where the two fermions of the pair have opposite
momenta and hence the same energy:
\begin{equation}
\Pi(0) = \frac{1}{V}\sum_{\varepsilon_\kk>0}F_\kk^4 = \int_0^\infty d\varepsilon\,\rho(\varepsilon)F(\varepsilon)^4
\equiv a_0 .
\label{S-eq:a_0}
\end{equation}
This is the moment $a_0$ already met in the mean-field analysis of Sec.~\ref{S-sec:mf}.
At a generic wavevector the situation is different. In large dimensions the energies $\varepsilon_\kk$ and
$\varepsilon_{\qq-\kk}$ of the two fermions are then statistically independent as $\kk$ runs over the Brillouin
zone, so that the sum factorizes,
$\Pi(\qq)\to\big[\int_0^\infty d\varepsilon\,\rho(\varepsilon)F(\varepsilon)^2\big]^2$. This is the square of the
same-site value of the envelope propagator, $[G_0]_{j+,j+} = \int_0^\infty d\varepsilon\,\rho F^2$, and by the
Cauchy--Schwarz inequality it is at most $a_0/2$. Pairs of generic total momentum therefore couple the sites much
more weakly than pairs of zero total momentum, and it is the uniform mode that matters. As long as $a_0<1$ all
modes are massive, the correlations of the pair field are short-ranged, and the phases are disordered: this is
the symmetric state. When $a_0\to1$ the uniform mode becomes soft, and for
\begin{equation}
a_0 > 1
\label{S-eq:Igt1}
\end{equation}
the Gaussian integral over it no longer converges. The quadratic theory then fails and the higher-order terms
of the overlap must be kept.
For uniform fields this can be done exactly, since
$\braket{\varphi}{\varphi} = \prod_{\varepsilon_\kk>0}\big(1+|\varphi|^2F_\kk^4\big)^2$. With $\varphi'=\varphi$ the action per
site is
\begin{equation}
s(|\varphi|^2) = 2|\varphi|^2 - 2\int_0^\infty
d\varepsilon\,\rho(\varepsilon)\,\ln\!\big[1+|\varphi|^2F(\varepsilon)^4\big],
\label{S-eq:s}
\end{equation}
putting it as a classical O(2) effective theory in large dimension, leading to
classical critical exponents $\nu=\gamma=1$ (above the upper critical dimension).
Because the action is extensive, the norm is dominated by the minimum of $s(|\varphi|^2)$ in the thermodynamic limit. The
condition $ds/d|\varphi|^2=0$ has the form of a gap equation,
\begin{equation}
\int_0^\infty d\varepsilon\,\rho(\varepsilon)\,\frac{F(\varepsilon)^4}{1+|\varphi_0|^2F(\varepsilon)^4} = 1,
\label{S-eq:gap}
\end{equation}
and possesses a solution $\varphi_0\neq0$ precisely when \eqref{S-eq:Igt1} holds, with
$|\varphi_0|^2\simeq (a_0-1)/\int_0^\infty d\varepsilon\,\rho F^8$ near threshold. The minimum is degenerate with
respect to the phase of $\varphi$.

\begin{figure}[h]
\centering\includegraphics[width=0.6\textwidth]{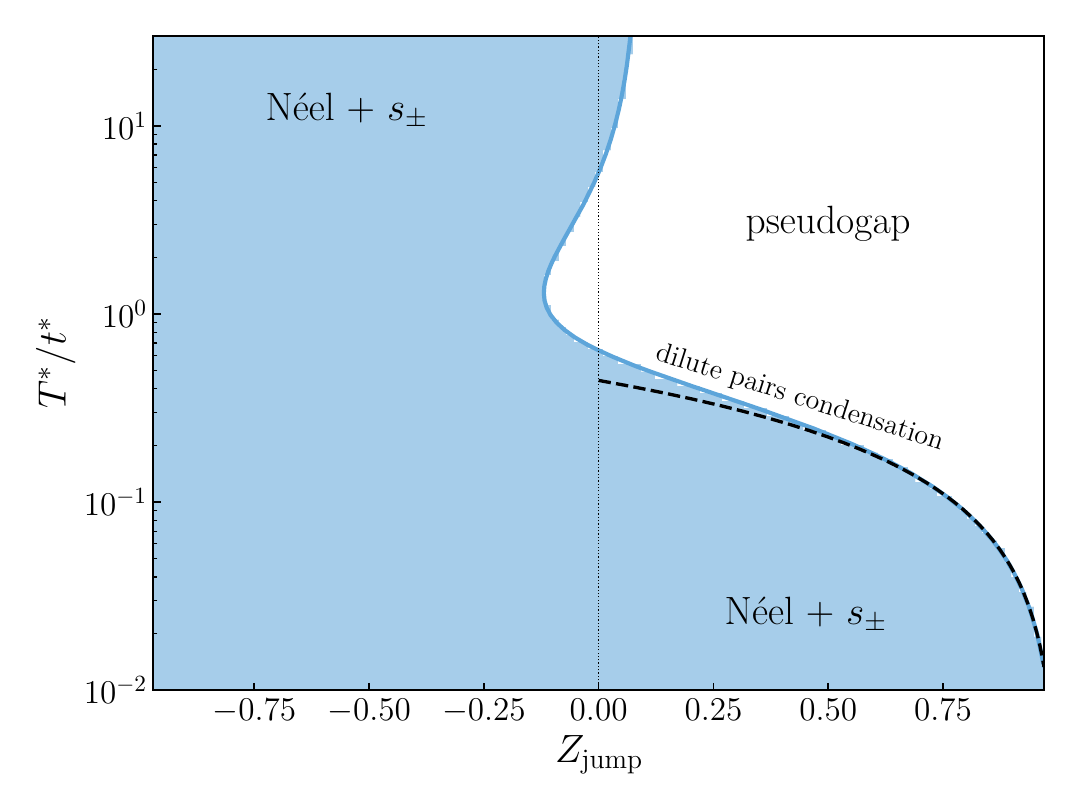}
\caption{Complete phase diagram of the single-envelope ansatz as a function of the momentum
distribution jump $Z_{\rm jump}$ and the pseudogap temperature $T^*$. The Néel and s$_\pm$ orders are degenerate due to
SO(6)$\simeq$SU(4) symmetry. The analytical prediction Eq.~(\ref{S-eq:Tc}), in dashed line, matches 
well the transition boundary in the limit of dilute pairs $Z_{\rm jump}\to1$.}
\label{S-fig:phase}
\end{figure}

The pair density, which needs to be small for Eq.~\eqref{S-eq:a_0} to apply, is set by the integrated weight of the
square of the reduced envelope $f$. Near the corner $(Z_{\rm jump},T^*)=(1,0)$ of the phase diagram, the pair density is
small and Eq.~\eqref{S-eq:a_0} can be used to derive the phase boundary analytically. To do so, we need the relation
between the bare envelope $F$, which enters Eq.~\eqref{S-eq:a_0}, and the reduced envelope
$f(\varepsilon) = a\,e^{-|\varepsilon|/2T^*}$, with $Z_{\rm jump}=(1-a^2)/(1+a^2)$, in terms of which the phase diagram is
drawn. In infinite dimensions $f = \mathcal{G}_0^{3/2}F$, with $\mathcal{G}_0^4 = c/(1-c)$, where
$c=\int_0^\infty d\varepsilon\,\rho\, f^2/(1+f^2)$ is the pair density. Hence $F$ has the same width $T^*$ as
$f$, and
\begin{equation}
a_0 = \frac{1}{\mathcal{G}_0^6}\int_0^\infty d\varepsilon\,\rho(\varepsilon)f(\varepsilon)^4 .
\label{S-eq:I_f}
\end{equation}
For $T^*\ll t^*$ the density of states can be replaced by $\rho_0=\rho(0)$ over the width of the envelope. This
gives $\int_0^\infty d\varepsilon\,\rho f^4 = \tfrac12\rho_0a^4T^*$ and $c = \rho_0T^*\ln(1+a^2)$, up to
corrections of relative order $(T^*/t^*)^2$. Moreover $c\ll1$, so that
$\mathcal{G}_0^6 = c^{3/2}[1+O(c)]$, and
\begin{equation}
a_0 = \frac{\rho_0a^4T^*/2}{\big[\rho_0T^*\ln(1+a^2)\big]^{3/2}}
\simeq \frac{a}{2\sqrt{\rho_0T^*}}\Big(1+\frac34a^2\Big).
\label{S-eq:I_small}
\end{equation}
At leading order, the condition $a_0=1$ together with $a^2\simeq(1-Z_{\rm jump})/2$ gives
\begin{equation}
T^*_c \simeq \frac{a^2}{4\rho_0} = \frac{1-Z_{\rm jump}}{8\rho_0} = \frac{\sqrt\pi}{4}(1-Z_{\rm jump})\,t^*,
\label{S-eq:Tc}
\end{equation}
where $\rho_0 = 1/(2\sqrt\pi\,t^*)$ for the Gaussian density of states. This is exactly the linear approach of the
phase boundary to the corner in the full infinite-dimensional calculation, see Fig.~\ref{S-fig:phase}. 
There the instability occurs at $\lambda=1$, with
\begin{equation*}
\lambda = \gamma(\mathcal{G}_0)\int_0^\infty d\varepsilon\,\rho(\varepsilon)\,
\frac{F(\varepsilon)^4}{\big[1+\mathcal{G}_0^3F(\varepsilon)^2\big]^2},
\qquad
\gamma(\mathcal{G}_0) = \frac{(1+\mathcal{G}_0^4)(1+\mathcal{G}_0^2+\mathcal{G}_0^4)}{1+\mathcal{G}_0^2},
\end{equation*}
which reduces to $a_0$ when the pairs are dilute. The pair-condensation argument therefore accounts fully for the
shape of the phase boundary near the corner: the pairs condense once the amplitude $a$ of the envelope exceeds
$2\sqrt{\rho_0T^*}$.

\subsection{The SU(4)$\simeq$SO(6) symmetry in terms of pre-formed pairs}\label{S-sec:su4pairs}

The coupled cluster state possesses a larger symmetry than is apparent from its construction. The two particles
created by $P^\dagger_j$ form a spin singlet, and so do the two holes created by $H^\dagger_j$, so that
$T^\dagger_j$, and hence $\ket\Psi$, is invariant under spin rotations. In the same way one may view the
particle-hole index $\rho=\pm$ as a pseudospin. Here one has to keep in mind that a hole carries the opposite
spin of the electron that was removed: the hole created by $\psi^\dagger_{j\dn-}$, which removes a spin-down
electron, carries spin up. The pseudospin partners are therefore a particle and a hole of the same spin, for
instance $c^\dagger_{\kk\up}$ and $c_{\bpi-\kk,\dn}$ for $\varepsilon_\kk>0$. On the hypercubic lattice at half
filling, where $\varepsilon_{\kk+\bpi}=-\varepsilon_\kk$ and the envelope depends on $\kk$ only through
$|\varepsilon_\kk|$, a particle state and its partner hole state enter the envelope fermions with the same
weight, and $\ket\Psi$ is also invariant under pseudospin rotations. Spin and pseudospin rotations together form
the group SU(2)$\times$SU(2), which is locally equivalent to SO(4). The invariance group is in fact larger still.
Since $T^\dagger_j$ contains each of the four combinations of spin and particle-hole index exactly once, it is
unchanged by any unitary transformation among them with unit determinant, and $\ket F$, which contains no
excitations, is unchanged as well. The full symmetry group is therefore SU(4), which is locally equivalent to
SO(6). It contains the spin and pseudospin rotations as a subgroup, together with transformations that mix spin
and particle-hole indices.

The minima of Eq.~\eqref{S-eq:gap} identify condensate states $\ket{\varphi_0e^{i\theta}}$ that belong to the family
of states dominating $\ket\Psi$. They do not exhaust this family: since $\ket\Psi$ is invariant under the SU(4)
rotations $U(g)$, every state $U(g)\ket{\varphi_0}$ enters with the same weight. For instance, a mean-field
spin-density wave with staggered magnetization along the $z$-direction can be obtained from $\ket{\varphi_0}$, with
$\varphi_0$ uniform and real, by the following transformation, which leaves $\ket\Psi$ invariant:
\begin{equation}
U = \exp\Big[\frac\pi2\sum_{\varepsilon_\kk>0}\big(c_{\bpi-\kk,\up}c_{\kk\dn} - c^\dagger_{\kk\dn}c^\dagger_{\bpi-\kk,\up}\big)\Big].
\label{S-eq:U}
\end{equation}
The generator creates or annihilates an opposite-spin pair of total momentum $\bpi$, with the down-spin electron
above and the up-spin electron below the Fermi level. For $\varepsilon_\kk>0$, $U$ acts on the electron
operators as
\begin{equation*}
U c^\dagger_{\kk\dn}U^\dagger = c_{\bpi-\kk,\up}, \qquad U c_{\bpi-\kk,\up}U^\dagger = -c^\dagger_{\kk\dn},
\end{equation*}
and leaves the up-spin electrons above and the down-spin electrons below the Fermi level unchanged. In terms of
the envelope fermions,
\begin{equation*}
U\psi^\dagger_{j\dn+}U^\dagger = (-1)^{\rr_j}\psi^\dagger_{j\up-}, \qquad
U\psi^\dagger_{j\up-}U^\dagger = -(-1)^{\rr_j}\psi^\dagger_{j\dn+},
\end{equation*}
with $\psi^\dagger_{j\up+}$ and $\psi^\dagger_{j\dn-}$ unchanged. Substituting into
$T^\dagger_j = \psi^\dagger_{j\up+}\psi^\dagger_{j\dn+}\psi^\dagger_{j\dn-}\psi^\dagger_{j\up-}$ and restoring the
original order of the operators shows that $UT^\dagger_jU^\dagger = T^\dagger_j$. Moreover, both terms of the
generator annihilate $\ket F$, since $c_{\kk\dn}$ removes an electron from an empty state and
$c^\dagger_{\bpi-\kk,\up}$ creates one in an occupied state, so that $U\ket F=\ket F$ and hence
$U\ket\Psi=\ket\Psi$. Applied to the pair operators, the same substitution gives
\begin{equation}
U\big(P^\dagger_j - H^\dagger_j\big)U^\dagger
= (-1)^{\rr_j}\big(\psi^\dagger_{j\up+}\psi^\dagger_{j\up-} - \psi^\dagger_{j\dn+}\psi^\dagger_{j\dn-}\big),
\label{S-eq:UPH}
\end{equation}
so that the uniform pair condensate is mapped onto
\begin{align}
U\ket{\varphi_0} &= \exp\Big[\varphi_0\sum_{\varepsilon_\kk>0}F_\kk^2\big(c^\dagger_{\kk\up}c_{\kk+\bpi,\up}
- c^\dagger_{\kk\dn}c_{\kk+\bpi,\dn}\big)\Big]\ket F \nonumber\\
&= \prod_{\varepsilon_\kk>0}\big(1+\varphi_0F_\kk^2\,c^\dagger_{\kk\up}c_{\kk+\bpi,\up}\big)
\big(1-\varphi_0F_\kk^2\,c^\dagger_{\kk\dn}c_{\kk+\bpi,\dn}\big)\ket F .
\label{S-eq:SDW}
\end{align}
This is a Slater determinant, in which each occupied orbital $\kk+\bpi$ below the Fermi level is mixed with its
nested partner $\kk$ above it, with amplitude $+\varphi_0F_\kk^2$ for spin up and $-\varphi_0F_\kk^2$ for spin down.
It conserves particle number and therefore has no pairing order, while its staggered magnetization,
$m_z(\bpi) = \sum_{\kk\sigma}\sigma\,c^\dagger_{\kk+\bpi,\sigma}c_{\kk\sigma}$, has the expectation value
\begin{equation*}
\frac{\langle m_z(\bpi)\rangle}{V} = 4\varphi_0\int_0^\infty d\varepsilon\,\rho(\varepsilon)\,
\frac{F(\varepsilon)^2}{1+\varphi_0^2F(\varepsilon)^4}.
\end{equation*}

A pseudospin rotation instead turns the pair condensate into a spin-singlet particle-hole condensate. Consider
\begin{equation}
U' = \exp\Big[\frac{i\pi}{4}\sum_{\varepsilon_\kk>0}\big(c^\dagger_{\kk\up}c^\dagger_{\bpi-\kk,\dn}
- c^\dagger_{\kk\dn}c^\dagger_{\bpi-\kk,\up} + c_{\bpi-\kk,\dn}c_{\kk\up} - c_{\bpi-\kk,\up}c_{\kk\dn}\big)\Big],
\label{S-eq:Uprime}
\end{equation}
whose generator creates and annihilates spin-singlet pairs of total momentum $\bpi$, with one electron above and
one below the Fermi level. For $\varepsilon_\kk>0$ it acts as
\begin{equation*}
U'c^\dagger_{\kk\up}U'^\dagger = \tfrac{1}{\sqrt2}\big(c^\dagger_{\kk\up}+i\,c_{\bpi-\kk,\dn}\big), \qquad
U'c^\dagger_{\kk\dn}U'^\dagger = \tfrac{1}{\sqrt2}\big(c^\dagger_{\kk\dn}-i\,c_{\bpi-\kk,\up}\big),
\end{equation*}
so that each particle is mixed with the hole of the same spin, as befits a pseudospin rotation. In terms of the
envelope fermions,
\begin{equation*}
U'\psi^\dagger_{j\up\pm}U'^\dagger = \tfrac{1}{\sqrt2}\big(\psi^\dagger_{j\up\pm}\pm i(-1)^{\rr_j}\psi^\dagger_{j\dn\mp}\big),
\qquad
U'\psi^\dagger_{j\dn\pm}U'^\dagger = \tfrac{1}{\sqrt2}\big(\psi^\dagger_{j\dn\pm}\mp i(-1)^{\rr_j}\psi^\dagger_{j\up\mp}\big).
\end{equation*}
This is a unitary transformation of the four envelope fermions on each site with unit determinant, so that
$T^\dagger_j$ is unchanged. As before, all terms of the generator annihilate $\ket F$, and hence
$U'\ket\Psi=\ket\Psi$. For the pair operators one finds
\begin{equation}
U'\big(P^\dagger_j - H^\dagger_j\big)U'^\dagger
= -i(-1)^{\rr_j}\big(\psi^\dagger_{j\up+}\psi^\dagger_{j\up-} + \psi^\dagger_{j\dn+}\psi^\dagger_{j\dn-}\big),
\label{S-eq:UprimePH}
\end{equation}
and therefore
\begin{equation}
U'\ket{\varphi_0} = \exp\Big[-i\varphi_0\sum_{\varepsilon_\kk>0}F_\kk^2\sum_\sigma c^\dagger_{\kk\sigma}c_{\kk+\bpi,\sigma}\Big]\ket F
= \prod_{\varepsilon_\kk>0}\prod_\sigma\big(1-i\varphi_0F_\kk^2\,c^\dagger_{\kk\sigma}c_{\kk+\bpi,\sigma}\big)\ket F .
\label{S-eq:PH}
\end{equation}
This is again a Slater determinant, in which each occupied orbital $\kk+\bpi$ is mixed with its partner $\kk$,
now with the imaginary amplitude $-i\varphi_0F_\kk^2$ for both spin directions. It is a spin singlet, so it carries
no magnetization, and it conserves particle number, so it has no pairing order. Because the mixing amplitude is
imaginary, the ordinary charge-density wave $\sum_{\kk\sigma}c^\dagger_{\kk+\bpi,\sigma}c_{\kk\sigma}$ also
vanishes. The order instead resides in the Hermitian operator
$O(\bpi) = i\sum_{\kk\sigma}\mathrm{sgn}(\varepsilon_\kk)\,c^\dagger_{\kk+\bpi,\sigma}c_{\kk\sigma}$, whose form
factor changes sign across the Fermi surface, and whose expectation value is
\begin{equation*}
\frac{\langle O(\bpi)\rangle}{V} = 4\varphi_0\int_0^\infty d\varepsilon\,\rho(\varepsilon)\,
\frac{F(\varepsilon)^2}{1+\varphi_0^2F(\varepsilon)^4}.
\end{equation*}

More generally, a condensate $U(g)\ket{\varphi_0}$ obtained by a generic SU(4) rotation combines all the orders
discussed above: $s_\pm$ pairing, staggered magnetization, and the spin-singlet particle-hole order. Their
amplitudes are the components of a six-component vector of fixed length, so that one order can grow only at the
expense of the others. The states obtained by different rotations are macroscopically distinct, and since
$\ket\Psi$ weights them all equally, spontaneous symmetry breaking is equally likely to select any one of them.
Within the cluster state, pure N\'eel order, pure $s_\pm$ superconductivity, pure spin-singlet particle-hole
order, and any combination of them are therefore degenerate. This degeneracy is a consequence of the SU(4)
symmetry of the ansatz, and is not expected to survive in a physical system. Any perturbation that breaks SU(4)
down to the symmetries of a realistic Hamiltonian will favour some directions in the SU(4) manifold over others.
Examples are deviations from perfect nesting, doping away from half filling, and the Hubbard interaction itself,
which is invariant under spin and pseudospin rotations but not under the full SU(4).
The two-envelope state of Sec.~\ref{S-sec:twoenv} is an explicit example: its d-wave cluster is constructed to keep
exactly the spin and pseudospin rotations, so that the six-component vector splits into a spin triplet (N\'eel order)
and a pseudospin triplet ($s_\pm$ pairing and the spin-singlet particle-hole order), which are no longer degenerate. The ordered region of the
phase diagram, in which all these orders are degenerate, will then break up into a more complex phase diagram. 
It will contain regions in which the ground state hosts one or another of the orders, or a coexistence of some of
them, separated by phase transitions.

\end{document}